\documentclass[aps,prb,reprint,longbibliography]{revtex4-2}

\usepackage{amsmath,amssymb,bm}
\usepackage{physics}
\usepackage{slashed}
\usepackage{dsfont}

\usepackage{graphicx}
\usepackage[caption=false]{subfig}

\usepackage{array}
\usepackage{colortbl}

\usepackage{xcolor}
\usepackage{soul}

\usepackage[version=4]{mhchem}

\definecolor{darkblue}{rgb}{0,0,0.4}
\definecolor{darkred}{rgb}{0.5,0,0}
\definecolor{BlueViolet}{RGB}{138,43,226}
\definecolor{SkyBlue}{RGB}{30,144,255}
\definecolor{DarkGreen}{RGB}{0,100,0}

\usepackage[
colorlinks=true,
linkcolor=darkblue,
citecolor=blue,
urlcolor=darkred
]{hyperref}

\newcommand{\be}{\begin{equation}}
	\newcommand{\ee}{\end{equation}}

\begin{document}
\raggedbottom	
\title{ Dynamics of Conventional vs Spin-Flux  Skyrmions Driven by Spin-Transfer Torque}	
\author{Sandip Bera and Sajeev John}
\affiliation{Department of Physics, University of Toronto, 60 St. George Street, Toronto, Ontario, Canada M5S 1A7}

\begin{abstract}		
We investigate the spin-transfer torque  due to an applied current acting on conventional and  recently described spin-flux skyrmions within an $s$-$d$ exchange model. The additional spatial gradient of the azimuthal angle in a spin-flux skyrmion gives rise to a singular $\mathrm{SU}(2)$ gauge connection with consequential gauge flux. A spatially homogeneous  applied spin current with fixed in-plane  spin polarization in the laboratory frame produces a vortex-like spatial torque profile for the spin-flux skyrmion, a feature absent in conventional skyrmions. By numerically solving the Landau-Lifshitz-Gilbert equation in the high-current regime, we find that the conventional skyrmion moves with substantial deformation of its real-space structure, whereas the spin-flux skyrmion moves with the applied spin current but retains  more of its characteristic profile. In the weak-current regime, the Thiele analysis shows that the spin-flux skyrmion acquires a finite translational velocity under an in-plane-polarized spin current, whereas the conventional skyrmion is motionless. While the analytical rigid-body limit predicts a vanishing translational velocity of the spin-flux skyrmion under an out-of-plane-polarized spin current, numerical calculations reveal finite motion for both skyrmion textures. The analytical results further predict a skyrmion Hall angle independent of the skyrmion radius for the adopted radial profile.
\end{abstract}
\maketitle
%	\tableofcontents
%\newpage

\section{Introduction}

The current-induced motion of magnetic textures in ferromagnetic systems  is of fundamental interest  for spintronics, with potential applications in information storage, logic, and racetrack memory devices \cite{Fert2013,Parkin2008,Sampaio2013,Zhang2015}.  In these systems, spin-polarized conduction electrons driven by an  applied electric field interact with local magnetic moment textures by transferring angular momentum. This interaction  can be described within a   semiclassical framework in which conduction electrons are treated quantum mechanically, while the local magnetic moment texture is  described classically \cite{Zhang2004,Tatara2008}. This exchange of angular momentum  is described as a non-equilibrium torque,  referred to  as  spin-transfer torque (STT)~\cite{Slonczewski1996,Berger1996,Shibata2006,Tatara2004}. This current-induced torque can drive the dynamics and translational movement of magnetic textures, including skyrmions~\cite{Sampaio2013,Iwasaki2013,Iwasaki2013_2}. In addition to STT, the magnetization dynamics is driven by exchange interactions among the local magnetic moments and damping effects: These govern local moment precession and relaxation toward equilibrium. These processes are described in a mean-field theory by the Landau-Lifshitz-Gilbert (LLG) equation\cite{Landau1935,Gilbert2004} in which precession of each moment is associated with an effective magnetic field due to local  interactions.  The effective magnetic field receives contributions from symmetric exchange between local moments, the Dzyaloshinskii-Moriya interaction (DMI), magnetocrystalline anisotropy, and the applied external magnetic field ~\cite{Bogdanov1989,sandip2020,Bera2024}. Microscopically, the exchange and DMI energy scales depend on the material and can be of the order of tens of meV and a few meV, respectively, in ultrathin magnetic films~\cite{Heinze2011,Romming2015,Malottki2017}. These interactions establish the relevant energy scales governing the stability of skyrmion textures relative to competing magnetic phases~\cite{Leonov2016,Nandy2016,sandip2019,Sorn2019,Hayami2022,Cheng2023,Hayami2024}.

A spin-flux skyrmion~\cite{Bera2026} is a topologically distinct magnetic texture that can share the same real-space magnetization profile as a conventional skyrmion, while differing in its underlying quantum mechanical composition involving two-valued electronic wavefunctions \cite{Nathan1951,Sajeev1993,Sajeev1995Golubentsev,Sajeev1995}. In particular,  electrons making up the local moment structure of the spin-flux skyrmion undergo a $2\pi$ rotation in their internal coordinates frame as they encircle the skyrmion core. This  distinction  is expressed in  the path traced by the local rotation matrices in the group manifold of $\mathrm{SO}(3)$ that form the classical local moment structure from the underlying ferromagnetic background as the skyrmion is encircled in coordinate space. In the doubly connected $\mathrm{SO}(3)$ rotation matrix manifold, represented as a solid ball of radius $\pi$, this path crosses the surface of the ball. This describes the $2\pi$  internal rotation of the electrons and results in  a nontrivial spinor phase of $e^{i\,\pi}$ upon encircling the texture. Within the corresponding $\mathrm{SU}(2)$ gauge-field description, this appears as a spatial  phase  vortex in the azimuthal angle that is absent in  a conventional skyrmion. While the  emergent magnetic field of a conventional skyrmion is predominantly  out-of-plane, a spin-flux skyrmion possesses a consequential  in-plane emergent magnetic field component. For a finite density of spin-flux skyrmions, this component can produce a finite spatially averaged emergent field and couples directly to the in-plane spin polarization of the conduction electrons, providing a distinct mechanism for modifying their transverse response~\cite{Bera2026}. These features indicate that the spin-flux structure can lead to electron and spin-transport responses that are qualitatively different from those of conventional skyrmions. In the present work, we investigate how the novel gauge structure of the spin-flux skyrmion is reflected in the current-induced spin-transfer torque and, consequently, in the dynamics of the skyrmion itself.

\begin{figure}
	\begin{center}
			\includegraphics[scale=0.33]{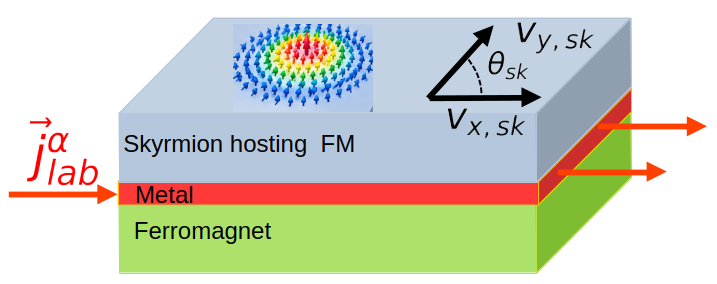}		
	\end{center}
\caption{Schematic illustration of a trilayer spin-valve heterostructure used to realize a spatially homogeneous in-plane spin current within a skyrmion-hosting layer. An externally applied in-plane electric field drives a longitudinal charge current through the metallic stack. The lower pinned ferromagnetic (FM) layer acts as a spin polarizer whose fixed magnetization sets a spatially uniform spin-polarization orientation $\hat{\bm{\sigma}}$ independent of the upper skyrmion texture. A thin nonmagnetic metallic spacer separates the pinned FM polarizer from the upper skyrmion-hosting FM layer, suppressing direct interlayer exchange coupling while permitting spin-polarized electrons to  couple to the top layer. Driven by the resulting spin-transfer torque, the skyrmion moves with velocity $\bm{v}_{\mathrm{sk}}$ at a skyrmion Hall angle $\theta_{\mathrm{sk}}$, defined by the ratio of its transverse to longitudinal velocity components.}
\label{fig:homogeneous_stt_setups}
\end{figure}

The current-induced dynamics of conventional  magnetic skyrmions has been extensively investigated within the standard $s$-$d$ exchange model, which describes the coupling between itinerant (atomic s-level) conduction electrons and localized (atomic d-orbital) magnetic moments forming the background magnetization~\cite{Bazaliy1998,Zhang2004,Tatara2004,Hayami2021}. In this work, we delineate the  distinctions in current-driven dynamics of conventional and spin-flux skyrmions in the presence of a spatially homogeneous spin current. This provides a  framework for isolating and comparing the spin-transfer torque responses associated with their distinct gauge structures. To realize such a homogeneous spin-current regime in a skyrmion-hosting system, we consider a trilayer heterostructure consisting of an upper skyrmion-hosting ferromagnetic (FM) layer separated from a lower pinned FM polarizer by a thin nonmagnetic metallic spacer, as illustrated in Fig.~\ref{fig:homogeneous_stt_setups}. An externally applied in-plane electric field drives a spin-polarized current whose  flow direction is controlled by the external  electric field, while its spin-polarization vector is uniformly fixed by the  magnetization of the lower FM layer. The central metallic spacer suppresses direct interlayer exchange coupling between the two magnetic layers while allowing spin-polarized electrons to couple into the upper skyrmion-hosting layer, thereby establishing the homogeneous spin-current regime analyzed throughout this work.

In this article, we explicitly derive and compare the gauge connections to conduction electrons associated with conventional and spin-flux skyrmions. Unlike earlier work [Bazaliy et al.~\cite{Bazaliy1998}], we do not restrict our analysis to the limit of very  large Hund's coupling between  the local moments and the itinerant electron spin.  We demonstrate that the azimuthal vortex in the gauge connection of the spin-flux skyrmion alters its emergent magnetic flux distribution, sharply distinguishing  the spin-flux skyrmion dynamics from its conventional counterpart. To investigate the microscopic origin of this unconventional dynamics, we employ a the Landau-Lifshitz mean-field picture of an effective magnetic field \cite{Landau1935,Brown1963,Bazaliy1998}  to derive the forces and torques acting on the magnetic textures. We evaluate the resulting in-plane torques generated by an externally imposed, spatially homogeneous spin current for both spin-flux and conventional skyrmions. Utilizing these torque expressions, we numerically solve the LLG equation to track the evolution of the equilibrium spin textures across different current-amplitude regimes. This allows us to quantify current-induced motion and deformation, as well as to contrast the structural stability of spin-flux and conventional configurations. Additionally, we solve the Thiele equation in the rigid-body limit to compute their steady-state velocities. Our dynamical analysis reveals a distinct polarization-selective coupling: while the conventional skyrmion couples primarily to an out-of-plane polarized spin current, the spin-flux skyrmion responds strongly to  in-plane polarized spin current  and exhibits a suppressed out-of-plane response. In analytical calculations, the effective force acting on the skyrmion is typically evaluated over infinite space by integrating the radial coordinate from $0$ to $\infty$, causing the out-of-plane contribution for the spin-flux skyrmion to vanish. In realistic finite-sized systems (provided the system size exceeds the skyrmion core radius), boundary truncation yields a small, nonzero out-of-plane contribution, which nevertheless remains negligible compared to the dominant in-plane components.

\section{Model Hamiltonian}
We model the transport of itinerant conduction electrons interacting with a spatially non-uniform magnetization texture, $\mathbf{m}(\mathbf{r})$, where $\mathbf{m}$ is a unit vector field representing the local orientation of the classical magnetic moments ($|\mathbf{m}| = 1$), as schematically illustrated in Fig.~\ref{fig:homogeneous_stt_setups}. Within the standard $s$-$d$ exchange model, the interaction between a conduction electron spin $\bm{\sigma} = (\sigma^x, \sigma^y, \sigma^z)$ (represented by the vector of Pauli matrices) and the localized magnetic texture is described by the  exchange Hamiltonian $H_{\text{int}} = -J_{h} \mathbf{m}(\mathbf{r}) \cdot \bm{\sigma}$, where $J_{h}$ denotes the Hund's coupling energy \cite{Nagaosa2010}. 
%=
Consequently, the full laboratory-frame single-particle Hamiltonian for a conduction electron with an effective mass $\mu$ moving in an idealized, non-scattering, continuum is given by:
$	H = \frac{\mathbf{p}^2}{2\mu} \sigma^0 - J_{h} \mathbf{m}(\mathbf{r}) \cdot \bm{\sigma},$
where $\mathbf{p} = -i\hbar\bm{\nabla}$ is the electron momentum operator and $\sigma^0$ is the identity matrix in spin space. 
%====
In a real material, with lattice imperfections, the ballistic  propagation is  randomized into diffusive transport and conduction is described by a drift velocity $v_d$ that is proportional to  an externally applied electric field. However, for the purpose of deriving spin-transfer torque, we consider the simple model of a free electron  with spin operator $\bm{\sigma}$ interacting with a local moment background $\mathbf{m}(\mathbf{r})$ in the continuum limit.   
%================
Since the magnetization $\mathbf{m}(\mathbf{r})$ varies continuously in real space, the spin   quantization axis may be regarded as continuously changing as the electron propagates through the system. To treat  the interaction of the  electron   with the magnetic background, it is highly advantageous to rotate the electron spin frame into a local reference frame where the quantization axis aligns perfectly with the local magnetization vector at every  spatial point. This is achieved by applying a local unitary transformation $U(\mathbf{r}) \in \mathrm{SU}(2)$ that satisfies $U^{\dagger}(\mathbf{r}) (\mathbf{m} \cdot \bm{\sigma}) U(\mathbf{r}) = \sigma^z$. 
%======
We transform the electronic spinor into the local frame via $\psi' = U^{\dagger}\psi$, where $\psi$ is the electronic spinor in the laboratory frame. In this rotated local frame, the transformed Hamiltonian $H' = U^{\dagger} H U$ can be explicitly written as:

\begin{align}
	H' = \frac{1}{2\mu} \left[ \bm{p}^2 + \bm{\mathcal{A}}^2 - 2i\hbar \bm{\mathcal{A}}_i \partial_i - i\hbar (\partial_i \bm{\mathcal{A}}_i) \right] - J_h \sigma^z \label{eq:Hamiltonian_local_U}
\end{align}
%===================
where $\bm{\mathcal{A}}_i = -i\hbar U^\dagger \partial_i U= \sum_{\alpha} A_i^\alpha \sigma^\alpha$ is the  effective non-Abelian $\mathrm{SU}(2)$ gauge potential induced by the magnetic texture. Here, the indices $i$ and $\alpha$ label the spatial coordinates and the Pauli spin matrices, respectively.
%================
 In the locally rotated frame, the first term in Eq.~\eqref{eq:Hamiltonian_local_U} represents the kinetic energy of the electrons, the second term is quadratic in the gauge field, and the fourth term involves the spatial divergence of the gauge field. The final term describes the local exchange interaction between the electron spin and the magnetic texture in the local frame. In the present work, we focus  on the third term that describes interaction between the electronic spin-current and  the local moment orientation. This leads to spin-transfer torque  and  we denote this  by $H_{\mathrm{stt}}= -\frac{i\hbar}{\mu}\bm{\mathcal{A}}_i \partial_i$. 

The exchange coupling $J_h$ plays an important role in determining the spin dynamics of the electron. As discussed by Bazaliy \textit{et al.}~\cite{Bazaliy1998}, in the limit $J_h \rightarrow \infty$, the electron spin becomes strongly aligned with the local magnetization, allowing the electronic dynamics to be described in terms of decoupled spin channels. In contrast, our analysis considers finite $J_h$, retaining the coupling between the spin components of the electronic wave function. Our more general treatment  reveals  contributions of both out-of-plane and in-plane spin components to the spin-transfer torque.  We investigate their effects on current-driven skyrmion dynamics.

The energy contribution associated with $H_{\text{stt}}$ is obtained by evaluating its expectation value over the real-space domain $	E_{\text{stt}} = \int d^2r \, (\psi')^\dagger H_{\text{stt}} \psi'$, where  $H_{\text{stt}}$ is a $2\times 2$ matrix and $\psi'$ is a two component spinor field in the local frame. Physically, $E_{\text{stt}}$ represent  a  coupling energy between conduction electron spin-current and the effective gauge field produced by spatially varying local background.
%=====
The emergent $\mathrm{SU}(2)$ gauge field $\bm{\mathcal{A}}_i$  encodes the spatial variation of the local spin frame. The term $(U^\dagger\partial_iU)\partial_i\psi$ directly couples the electronic motion and spin  to the spatial variation of the magnetic texture.
%========================

The spatial variation of the local spin frame is captured by choosing an appropriate unitary rotation matrix $U(\bm{r})$ that aligns the electron spin-quantization axis with the local magnetization direction $\bm{m}(\bm{r})$, where $\bm{r} = (r\cos\zeta,\, r\sin\zeta)$ denotes the two-dimensional position vector in polar coordinates $(r, \zeta)$. Here, $\theta(\bm{r})$ and $\phi(\bm{r})$ represent the local polar and azimuthal angles of the magnetization, respectively, which parameterize the unit vector $\bm{m}(\bm{r}) = (\sin\theta\cos\phi,\,\sin\theta\sin\phi,\,\cos\theta)$. For a conventional skyrmion, this alignment is achieved via the rotation $U_1(\bm{r}) = \cos\frac{\theta(\bm{r})}{2} - i \sin\frac{\theta(\bm{r})}{2} \left( \sigma^y \cos\phi - \sigma^x \sin\phi \right)$, whereas for a spin-flux skyrmion  $U_2(\bm{r}) = \exp\left(-i\frac{\sigma^z \phi(\bm{r})}{2}\right) \exp\left(-i\frac{\sigma^y \theta(\bm{r})}{2}\right)$ (with $\phi(\bm{r}) = \zeta$)~\cite{Bera2026}. Both $U_1$ and $U_2$ generate the same semiclassical local magnetic moment configuration $\bm{m}(\bm{r})$. However $U_1$ and $U_2$  yield physically distinct emergent gauge fields due to different phase factors  of the electrons constituting the magnetic texture. Substituting these two unitary transformations into the pure-gauge connection $-i U^\dagger\bm{\nabla}U$ yields (see Appendix~\ref{appendix:gauge_connection}):
%=======================
\begin{align}
	U_1^\dagger \partial_i U_1 &= i\left[\frac{(\mathbf{m}+\hat{\mathbf{z}}) \times\partial_i \mathbf{m}}{2(1+m_z)}\right] \cdot \bm\sigma, \label{eq:gauge_u1} \\
	U_2^\dagger\partial_i U_2  &= i\left[\frac{(\mathbf{m}+\hat{\mathbf{z}}) \times \partial_i \mathbf{m}}{2(1+m_z)}\right] \cdot U_c \bm\sigma U_c^\dagger - i\frac{\sigma^z}{2} \partial_i \phi, \label{eq:gauge_u2}
	\end{align}
where $U_c=\exp\left(-i\sigma^z\frac{\pi-\phi}{2}\right)$. The rotated spin operator satisfies
$U_c\sigma^\alpha U_c^\dagger = -\cos\phi\,\sigma^\alpha + \left(1 + \cos\phi\right)\delta_{\alpha z}\sigma^z + \sin\phi\,\epsilon_{z\alpha\beta}\sigma^\beta,
$ with Greek indices running over the spin components $(x,y,z)$.
%===============
Equations~\eqref{eq:gauge_u1} and~\eqref{eq:gauge_u2} explicitly demonstrate that the choice of local spin frame generates structurally distinct matrix-valued gauge fields, even though both transformations align the local quantization axis with the same background magnetization. 
%=======
Both gauge connections $U^\dagger \partial_i U$ contain a factor of $(1+m_z)^{-1}$, whereas the numerator also features a similar term $(1+m_z)$. This means that  even at $\theta=\pi$, the first term containing $(1+m_z)^{-1}$ remains finite. In contrast, the gauge connection associated with $U_2$ has an additional  non-trivial term proportional to $-i\frac{\sigma^z}{2}\partial_i\phi$.
%========================
This additional term depends explicitly on the spatial variation of the azimuthal angle $\phi$, introducing a qualitative difference to the gauge potential. For a cylindrically symmetric N\'eel  skyrmion, where $\phi=\zeta$ represents the real-space polar angle, the gradient simplifies to $\bm{\nabla}\phi=\frac{1}{r}\hat{\mathbf{e}}_{\zeta}$\cite{Bogdanov1989,sandip2019}. Consequently, this contribution takes the form $\bm{\mathcal A}_{\phi}\propto-\frac{\hbar}{2}\sigma^z\frac{1}{r}\hat{\mathbf{e}}_{\zeta}$, which points purely in the azimuthal direction and scales inversely with the radial distance ($1/r$). Spin-flux imparts a distinct, divergent vortex-like structure to the gauge potential around the skyrmion core, related to the $2\pi$ rotation of the local spin frame as the skyrmion is encircled. In  other words, $\oint\bm{\nabla}\phi\cdot d\bm{\ell}=2\pi$. This occurs because electrons constituting the skyrmion texture undergo a $2\pi$ rotation in their internal coordinate system as they encircle the skyrmion core.  This is  fundamentally distinct from ordinary texture-gradient contributions. It is this unique topological winding that is the  microscopic origin of the distinct spin-transfer torque profiles obtained within the  spin-flux skyrmion.

\section{Effective Field and Spin-Transfer Torque}\label{field_stt}
%=======================================================================
 Given the above quantum-mechanical model for  the coupling energy $E_{\text{stt}}$, we now evaluate how this  coupling enables electronic spin-current to apply torque to the local moment background, represented by  a gauge field, to drive skyrmion dynamics. In the LLG mean-field theory, the local moment dynamics is driven by an effective magnetic field produced by the surrounding local moments and various intrinsic magnetic interactions. The interaction energy $E_{\text{stt}}$ directly modulates this effective magnetic field resulting in additional torque on  the local moments. By substituting the explicit gauge connections from Eqs.~\eqref{eq:gauge_u1} and \eqref{eq:gauge_u2} into the expectation value of $H_{\text{stt}}$, the current-induced coupling energies to the conventional $U_1$ and  spin-flux $U_2$ magnetic textures are expressed as (see Appendix \ref{appendix:stt_derivation}):
\begin{align}
	E^{(U_1)}_{\mathrm{stt}}
	&=-\int d^2r\,\Big[
	(R^{x\alpha}\sin\phi-R^{y\alpha}\cos\phi)
	\partial_i\theta
	+\big(R^{x\alpha}m_x
	\nonumber\\
	&\quad+R^{y\alpha}m_y-R^{z\alpha}(1-m_z)\big)
	\partial_i\phi\Big]
	j^{\alpha}_{\mathrm{lab},i},
	\label{eq:energy_u1_ex}\\
	E^{(U_2)}_{\mathrm{stt}}
	&=-\int d^2r\,\Big[
	(R^{z\alpha}\cos\theta-R^{x\alpha}\sin\theta)
	\partial_i\phi\nonumber\\
	&\quad+R^{y\alpha}\partial_i\theta\Big]
	j^{\alpha}_{\mathrm{lab},i}.
	\label{eq:energy_u2_ex}
\end{align}
Here, $j_{\mathrm{lab},i}^{\alpha}(U_k)$, with $k=1,2$, denotes the $\alpha$-polarized spin current density flowing along the $i$-direction in the laboratory frame, expressed in joules per meter ($\mathrm{J/m}$) for a two-dimensional system. The rotation matrix $R^{a\alpha}(U_k)$ is a $3\times3$ matrix associated with the unitary transformation $U_k$ through the relation $U_k^\dagger\sigma^a U_k=R^{a\alpha}(U_k)\sigma^\alpha$ (see Appendix~\ref{appendix_rotationmatrix}). The coupling energy depends on the spin-current polarization through the rotation matrix $R^{a\alpha}$, which relates the local and laboratory spin frames. Its spatial dependence determines the resulting STT distribution. Accordingly, $E_{\text{stt}}$ acts as a current-induced contribution to  effective magnetic field acting on the  local magnetic moments.  The total  effective  magnetic field is governed by  $E_{\text{tot}} = E_{\text{mag}} + E_{\text{stt}}$, where $E_{\text{mag}}$  (see Appendix  \ref{appendix:tau0}) is the standalone  interaction  energy  between magnetic moments due to exchange forces, Dzyaloshinskii-Moriya interactions and other interactions within the local magnetic subsystem.

Using this functional form of the total energy, the effective magnetic field $\bm{h}_{\text{tot}}$ generated by both the intrinsic magnetic interactions and the current-induced coupling is defined in mean-field theory via the functional derivative $\bm{h}_{\text{tot}}(\bm{r}) = -\frac{\delta E_{\text{tot}}}{\delta\bm{m}(\bm{r})}$~\cite{Bazaliy1998}. For the two-dimensional system considered here, the total energy $E_{\mathrm{tot}}$ is expressed in joules ($\mathrm{J}$), the magnetization vector $\bm{m}$ is dimensionless, and the effective field $\bm{h}_{\mathrm{tot}}$ has units of energy per unit area ($\mathrm{J\,m^{-2}}$). The corresponding total torque acting on the local magnetization is given by $\bm{\tau}_{\mathrm{tot}}=-\frac{\gamma}{M_s}\bm{m}\times\bm{h}_{\mathrm{tot}}$, where $\gamma=g\mu_B/\hbar$ is the gyromagnetic ratio associated with the local magnetic moments forming the skyrmion, with units of $\mathrm{T^{-1}\,s^{-1}}$. Here, $\mu_B$ is the Bohr magneton and $g$ is the effective Land\'e $g$-factor, which generally depends on the magnetic material. $M_s$ is the saturation magnetic moment per unit area, expressed in amperes ($\mathrm{A}$). Consequently, $\bm{\tau}_{\mathrm{tot}}$ has units of inverse time ($\mathrm{s^{-1}}$).
%====================
By separating $\bm{h}_{\text{tot}}$ into its constituent parts, the total torque naturally splits into the conservative micromagnetic restoration torque $\bm{\tau}_0$ governed by $E_{\text{mag}}$ and the non-equilibrium spin-transfer torque $\bm{\tau}_{\text{stt}}$ mediated by the conduction current.
%===============
Using the explicit expressions for all energy contributions from Eqs.~\eqref{eq:energy_u1_ex} and \eqref{eq:energy_u2_ex}, we derive the current-induced spin-transfer torque, defined as $\bm{\tau}_{\text{stt}} \equiv \bm{\tau}_{\text{tot}} - \bm{\tau}_0$, for the $U_1$ and $U_2$ skyrmions, respectively (see Appendix \ref{appendix:stt_derivation}):
\begin{align}
	\bm{\tau}_{\text{stt}}^{(U_1)} &= \frac{\gamma}{M_s} \left[ R^{z\alpha} + \left( R^{x\alpha} \cos\phi + R^{y\alpha} \sin\phi \right) \tan\frac{\theta}{2} \right]\nonumber\\& \left( \bm{j}_{\text{lab}}^{\alpha}(U_1) \cdot \bm{\nabla} \right) \bm{m}, \label{eq:torque_u1_initial_com} \\
	\bm{\tau}_{\text{stt}}^{(U_2)} &= \frac{\gamma}{M_s} \left[ R^{z\alpha} + R^{x\alpha} \cot\theta \right] \left( \bm{j}_{\text{lab}}^{\alpha}(U_2) \cdot \bm{\nabla} \right) \bm{m}, \label{eq:torque_u2_initial_com}
\end{align}
where summation over the repeated spin polarization index $\alpha \in \{x,y,z\}$ is implied.
%=====
The intrinsic torque $\bm{\tau}_0=-\frac{\gamma}{M_s}\bm{m}\times\bm{h}_0$ is determined by the intrinsic effective field $\bm{h}_0=-\delta E_{\mathrm{mag}}/\delta\bm{m}$ (see Appendix~\ref{appendix:tau0}):
\begin{align}
	\bm{h}_0 &= J_{ex}\nabla^2\bm{m}
	+D\left[\hat{\bm{z}}(\bm{\nabla}\cdot\bm{m})-\bm{\nabla}m_z\right]
	+B_{\mathrm{ex}}\hat{\bm{z}}\nonumber\\&
	+2K_um_z\hat{\bm{z}},
\end{align}
where $J_{ex}$ is the exchange stiffness expressed again in Joules ($\mathrm{J}$), $D$ is the interfacial Dzyaloshinskii-Moriya interaction constant ($\mathrm{J\,m^{-1}}$) stabilizing N\'eel-type skyrmions, $B_{\mathrm{ex}}=M_sB_{\mathrm{ext}}$ is the Zeeman energy coefficient ($\mathrm{J\,m^{-2}}$) associated with the external magnetic field $B_{\mathrm{ext}}$, expressed in tesla ($\mathrm{T}$), and $K_u$ is the uniaxial magnetic anisotropy constant ($\mathrm{J\,m^{-2}}$), with $K_u>0$ corresponding to easy-axis anisotropy and $K_u<0$ to easy-plane anisotropy. For an appropriate range of these parameters, stable magnetic skyrmion configurations can be obtained~\cite{sandip2019,Bera2024}. The specific parameter values adopted in our simulations are given in Sec.~\ref{sec:high_current}.

\section{Spin-Transfer Torque For the Homogeneous Applied Spin Current}
We now examine the spin-transfer torque generated by a  spatially homogeneous spin current. This limit provides a useful setting for examining how the torque depends on the spin-polarization direction of the injected current and how this dependence differs between the $U_1$ and $U_2$ skyrmions. Specifically, we consider a spin current flowing along  $x$-direction ($\bm{j}_{\text{lab}}^\alpha = j_{\text{lab},x}^\alpha\hat{\bm{x}}$) and examine three orthogonal spin-polarization directions, $\alpha=x$, $y$, and $z$. To obtain the explicit spatial profile of the torques, we employ a standard cylindrically symmetric skyrmion profile ansatz where $\phi = \zeta$  and the polar profile satisfies $\theta(r) = 2\tan^{-1}(r/\rho)$ \cite{Sajeev1995Golubentsev}, where $\rho$ represents the skyrmion core-radius. The general expression for the STT can be decomposed in the local spherical basis as (see Appendix~\ref{appendix:s_components}):
\begin{align}
	\bm{\tau}_{\text{stt}}^{(U_k)} &= \sum_{\alpha=x,y,z} \frac{\gamma j_{\text{lab},x}^{\alpha}}{M_s} \Big[ S_{\theta,k}^{\alpha}\hat{\bm{e}}_\theta + S_{\phi,k}^{\alpha}\hat{\bm{e}}_\phi \Big], \label{eq:torque_general} 
\end{align}
where $k \in \{1, 2\}$ labels the conventional ($k=1$) and spin-flux ($k=2$) skyrmions, respectively, and $\alpha \in \{x, y, z\}$ denotes the spin-polarization axis in the laboratory frame. The subscripts $\theta$ and $\phi$ denote the scalar torque projections along the normal local spherical basis vectors $\hat{\bm{e}}_\theta$ and $\hat{\bm{e}}_\phi$ perpendicular to $\bm{m}$. Their explicit forms for each spin polarization $\alpha$ are given below:
\begin{widetext}
\begin{align}
	S_{1,\theta}^z &= \frac{2\rho \cos\zeta}{r^2+\rho^2}, & S_{1,\phi}^z &= -\frac{2\rho \sin\zeta}{r^2+\rho^2}, \label{eq:torque_u1_z} \\
	S_{2,\theta}^z &= \frac{2\rho(\rho^2-r^2)}{(r^2+\rho^2)^2}\cos\zeta(1+\cos\zeta), & S_{2,\phi}^z &= -\frac{2\rho(\rho^2-r^2)}{(r^2+\rho^2)^2}\sin\zeta(1+\cos\zeta), \label{eq:torque_u2_z} \\[1.5ex]
	S_{1,\theta}^x &= \frac{2 r \cos^2\zeta}{r^2+\rho^2}, & S_{1,\phi}^x &= -\frac{ r \sin2\zeta}{r^2+\rho^2}, \label{eq:torque_u1_x} \\
	S_{2,\theta}^x &= \left[ \frac{(r^2-\rho^2)^2\cos\zeta - 4r^2\rho^2}{r(r^2+\rho^2)^2} \right] \cos\zeta, & S_{2,\phi}^x &= - \left[ \frac{(r^2-\rho^2)^2\cos\zeta - 4r^2\rho^2}{r(r^2+\rho^2)^2} \right] \sin\zeta, \label{eq:torque_u2_x} \\[1.5ex]
	S_{1,\theta}^y &= \frac{ r \sin2\zeta}{r^2+\rho^2}, & S_{1,\phi}^y &= -\frac{2 r \sin^2\zeta}{r^2+\rho^2}, \label{eq:torque_u1_y} \\
	S_{2,\theta}^y &= - \frac{(\rho^2-r^2)\sin 2\zeta}{2r(r^2+\rho^2)}, & S_{2,\phi}^y &= \frac{(\rho^2-r^2)\sin^2\zeta}{r(r^2+\rho^2)}. \label{eq:torque_u2_y}
\end{align}
\end{widetext}
Physically, the scalar torque components $S_{\theta,k}^{\alpha}$ and $S_{\phi,k}^{\alpha}$ play an important role in governing internal texture distortions. Specifically, $S_{\theta,k}^{\alpha}$ acts along $\hat{\bm{e}}_\theta$ to vary the polar angle $\theta(\bm{r})$, which can promote radial expansion, contraction, or shape deformation of the skyrmion core~\cite{Iwasaki2013,Litzius2017,Chen2022}. Meanwhile, $S_{\phi,k}^{\alpha}$ acts along the azimuthal direction $\hat{\bm{e}}_\phi$ to modify the local in-plane spin orientation $\phi(\bm{r})$, thereby facilitating internal twisting or helicity changes~\cite{Lin2014}. In the following sections, we analyze the spatial profiles of these scalar components in coordinate space.
\begin{figure*}
	\begin{center}
		\subfloat[\label{}]{
			\includegraphics[scale=0.28]{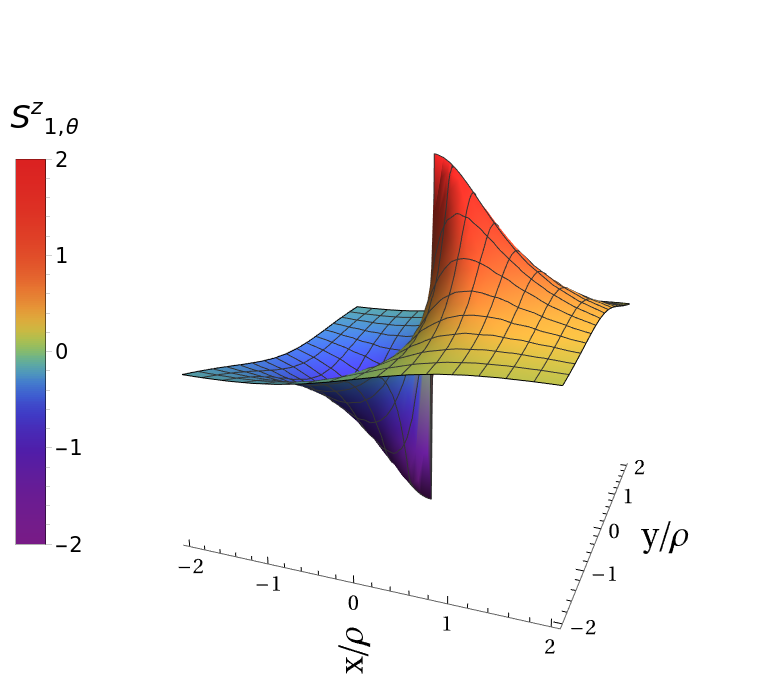}}
		\subfloat[\label{}]{
			\includegraphics[scale=0.28]{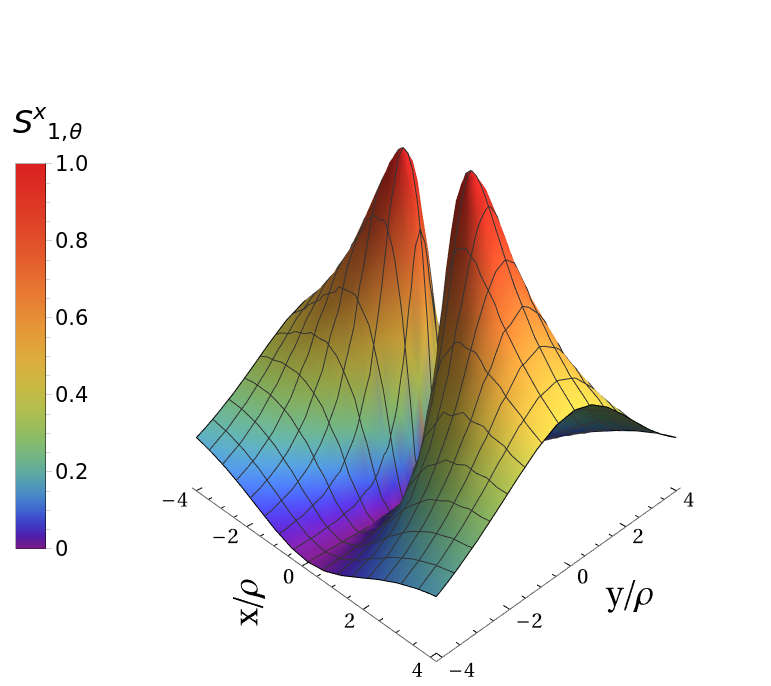}}
		\subfloat[\label{}]{
			\includegraphics[scale=0.28]{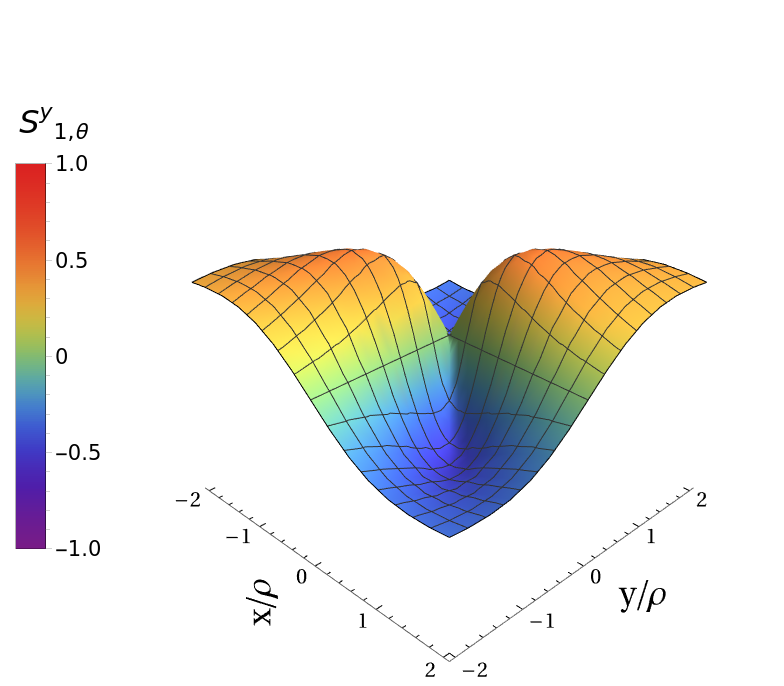}}\\	%============	
		\subfloat[\label{}]{
			\includegraphics[scale=0.28]{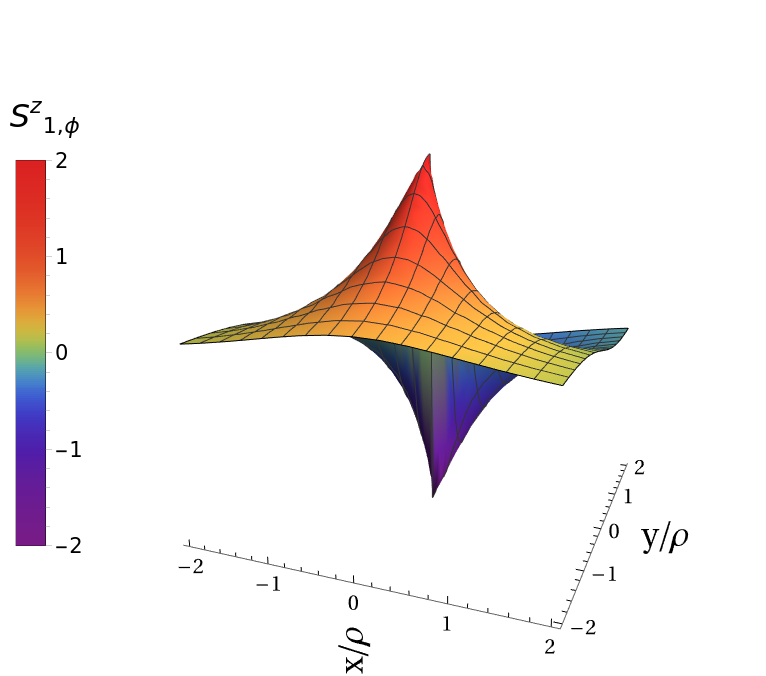}}	
		\subfloat[\label{}]{
			\includegraphics[scale=0.28]{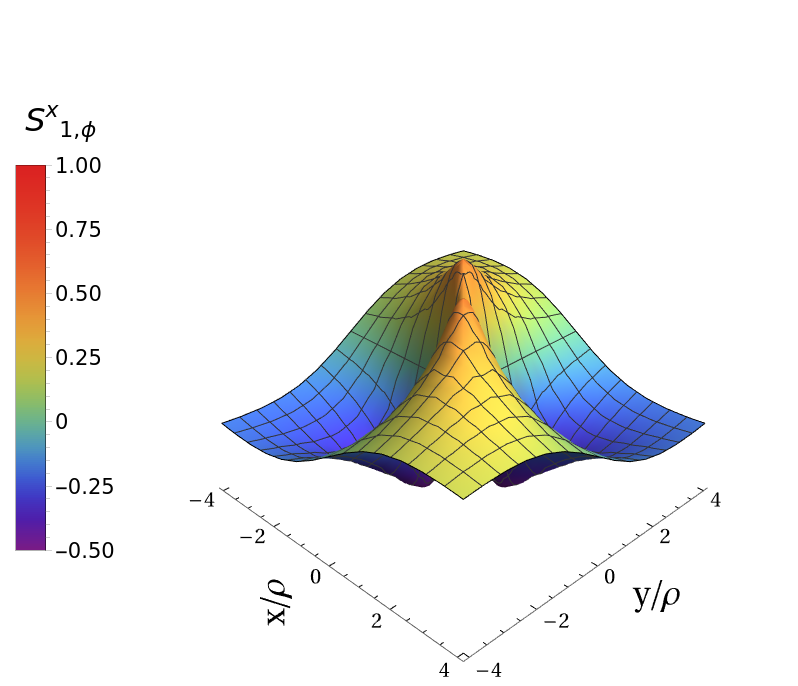}}		
		\subfloat[\label{}]{
			\includegraphics[scale=0.28]{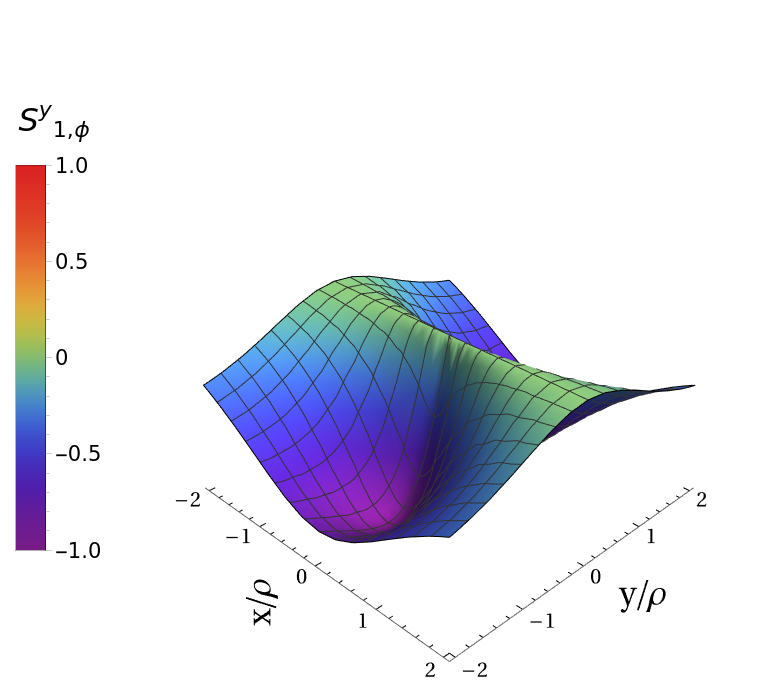}}		
	\end{center}
\caption{Spatial distribution profiles of the scalar torque factors $S_{1,\theta}^\alpha$ (top panels) and $S_{1,\phi}^\alpha$ (bottom panels) for a conventional skyrmion configuration. From left to right, the first, second, and third columns display the respective profiles under $z$-, $x$-, and $y$-polarized spin currents. In each panel, the surface height along the $z$-direction represents the torque amplitude, whose values are indicated by the color bar.}
\label{fig:comprehensive_torque_profiles_u1}
\end{figure*} 
%\twocolumngrid
  
\begin{figure*}
	\begin{center}
		\subfloat[\label{}]{
			\includegraphics[scale=0.28]{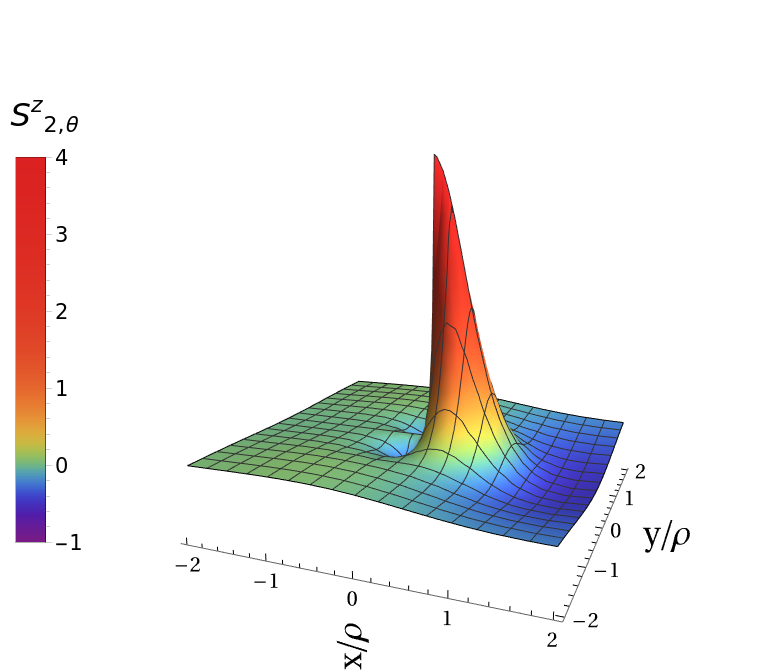}}
		\subfloat[\label{}]{
			\includegraphics[scale=0.28]{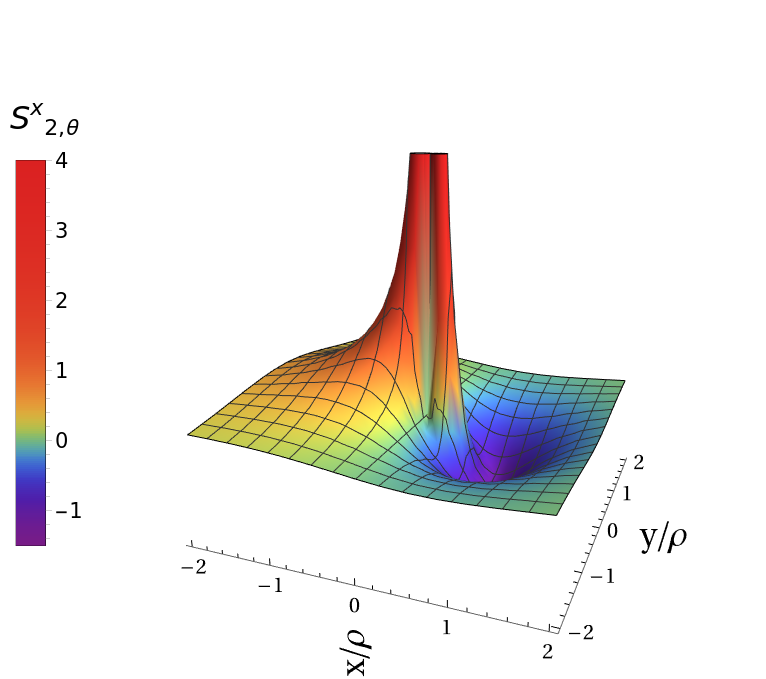}}
		\subfloat[\label{}]{
			\includegraphics[scale=0.28]{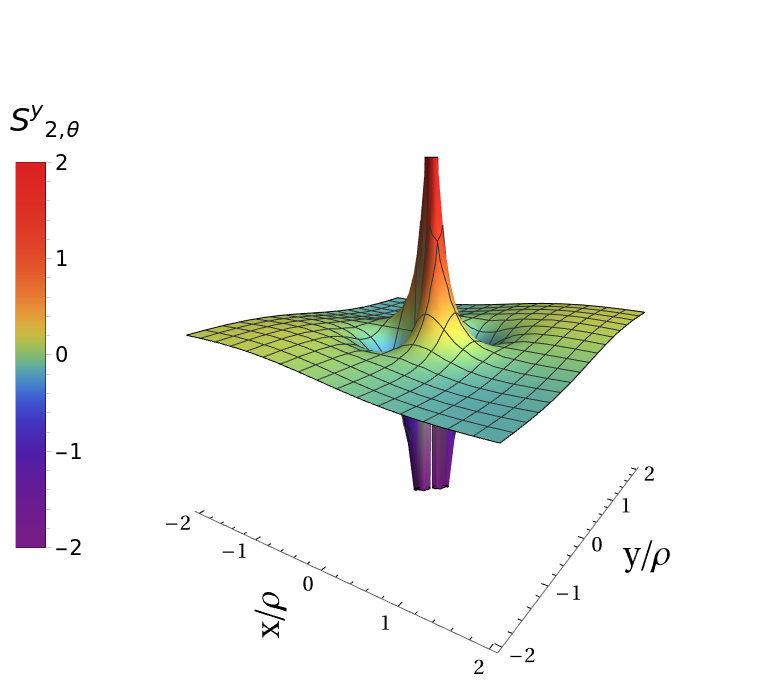}}\\	%============	
		\subfloat[\label{}]{
			\includegraphics[scale=0.28]{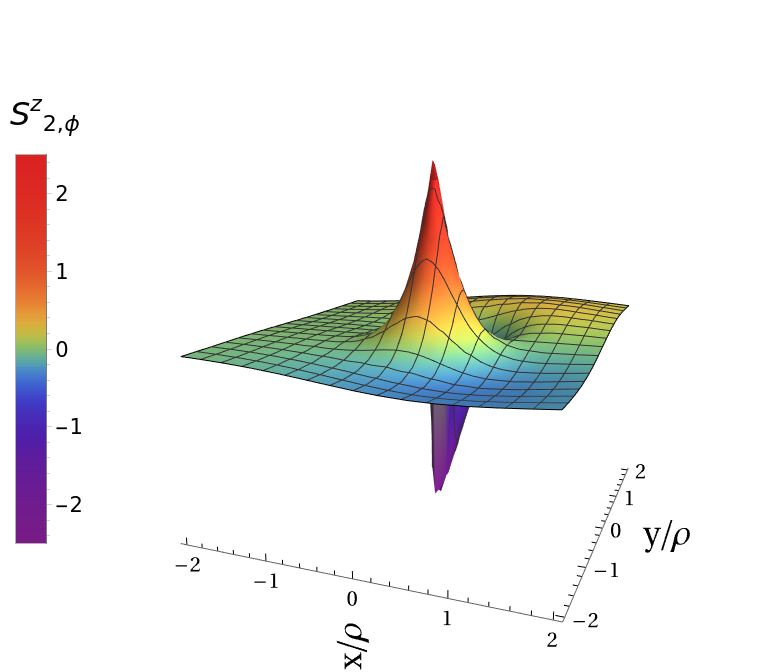}}	
		\subfloat[\label{}]{
			\includegraphics[scale=0.28]{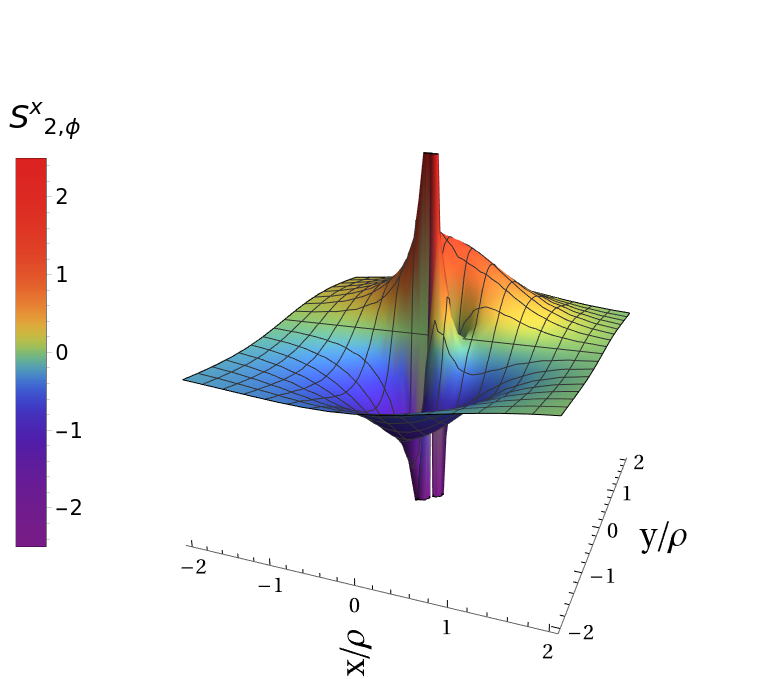}}		
		\subfloat[\label{}]{
			\includegraphics[scale=0.28]{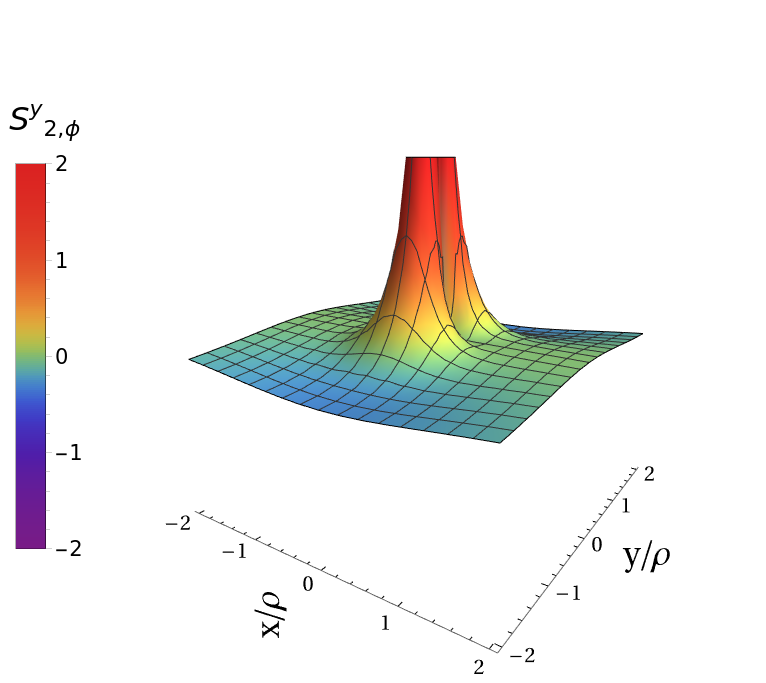}}		
	\end{center}
	\caption{Spatial distribution profiles of the scalar torque factors $S_{2,\theta}^\alpha$ (top panels) and $S_{2,\phi}^\alpha$ (bottom panels) for a spin-flux skyrmion configuration. From left to right, the first, second, and third columns display the respective profiles under $z$-, $x$-, and $y$-polarized spin currents. In each panel, the surface height along the $z$-direction represents the torque amplitude, whose values are indicated by the color bar. For the $x$- and $y$-polarized spin currents, the torque factors exhibit singularities, resulting in clipped white regions at the peaks where the amplitude exceeds the plotted finite range.}	
	\label{fig:comprehensive_torque_profiles_u2}
\end{figure*}

For a purely $z$-polarized spin current, the torque components of the conventional skyrmion exhibit a smooth dipolar profile that decays with increasing radial distance $r$ [Figs.~\ref{fig:comprehensive_torque_profiles_u1}(a) and \ref{fig:comprehensive_torque_profiles_u1}(d)], with the dipolar extrema oriented along the $x$-axis for $S_{1,\theta}^z$ and along the $y$-axis for $S_{1,\phi}^z$. In contrast, for the spin-flux skyrmion, $S_{2,\phi}^z$ displays a significantly sharper dipolar distribution [Fig.~\ref{fig:comprehensive_torque_profiles_u2}(d)], whereas $S_{2,\theta}^z$ exhibits a strongly asymmetric profile with a large amplitude along the positive $x$-direction and a suppressed amplitude along the negative $x$-direction [Fig.~\ref{fig:comprehensive_torque_profiles_u2}(a)]. For both textures under $z$-polarized injection, the torque amplitudes remain concentrated predominantly within the skyrmion core radius.
%===========  
For an $x$-polarized spin current, the conventional skyrmion torque components [Figs.~\ref{fig:comprehensive_torque_profiles_u1}(b) and \ref{fig:comprehensive_torque_profiles_u1}(e)] likewise display regular dipolar structures with extrema localized near the core radius. Conversely, the spin-flux skyrmion exhibits qualitatively distinct behavior [Figs.~\ref{fig:comprehensive_torque_profiles_u2}(b) and \ref{fig:comprehensive_torque_profiles_u2}(e)]. Owing to the $1/r$ contribution to the emergent gauge connection, both components exhibit a singularity as $r\to 0$, which is absent in the conventional skyrmion. While $S_{2,\theta}^x\propto\cos^2\zeta/r$ diverges only toward positive values, with its negative values remaining finite, $S_{2,\phi}^x\propto-\sin(2\zeta)/(2r)$ exhibits both positive and negative divergences, depending on the azimuthal angle $\zeta$. Moreover, as evident from the spatial distributions, these spin-flux torque profiles are strongly asymmetric around the skyrmion center.
  %=================
Finally, for a $y$-polarized spin current, the conventional $U_1$ torque profiles [Figs.~\ref{fig:comprehensive_torque_profiles_u1}(c) and \ref{fig:comprehensive_torque_profiles_u1}(f)] mirror the dipolar behavior of the $x$-polarized case, differing only by a $90^\circ$ azimuthal rotation of the  dipolar pattern. For the spin-flux skyrmion [Figs.~\ref{fig:comprehensive_torque_profiles_u2}(c) and \ref{fig:comprehensive_torque_profiles_u2}(f)], the singular behavior swaps between the two spherical components relative to the $x$-polarized case: $S_{2,\theta}^y$ displays both positive and negative divergent peaks near the core center, whereas $S_{2,\phi}^y$ exhibits purely positive divergent values.

%\onecolumngrid
%\twocolumngrid

\section{Magnetization Dynamics and the Thiele Formalism}\label{sec:thiele_formalism}

Having established the explicit forms of the total torque acting on the localized magnetization, $\bm{\tau}_{\text{tot}}^{(U_k)}=\bm{\tau}_0+\bm{\tau}_{\text{stt}}^{(U_k)}$, we construct the full equation of motion for the magnetic subsystem. The temporal evolution of the unit magnetization vector  $\bm{m}(\bm{r}, t)$ is governed by the Landau-Lifshitz-Gilbert  equation, including the current-induced STT \cite{Landau1935,Gilbert2004},
\begin{equation}
	\frac{\partial \bm{m}}{\partial t} = \bm{\tau}_0 + \bm{\tau}_{\text{stt}}^{(U)} + \alpha \left( \bm{m} \times \frac{\partial \bm{m}}{\partial t} \right), \label{eq:LLG_final}
\end{equation}
where $\alpha$ is the dimensionless Gilbert damping constant, given by the ratio of the relaxation coefficient to the precessional coefficient in the equivalent Landau--Lifshitz formulation (see Appendix~\ref{appendix:gilbert_damping}).
%================
In the absence of an external current ($\bm{\tau}_{\text{stt}}^{(U_k)} = 0$), the intrinsic torque $\bm{\tau}_0$ drives the gyromagnetic precession of the local magnetic moments around the intrinsic effective field $\bm{h}_0$, while the Gilbert damping term relaxes the system toward equilibrium by aligning the magnetization with $\bm{h}_0$. In the presence of an applied current, the precession trajectory and relaxation dynamics are modulated by the non-equilibrium, gauge-field-induced STT $\bm{\tau}_{\text{stt}}^{(U_k)}$, depending on the magnitude and polarization direction of the injected spin current.

\subsection{Dynamics of Local Magnetization}
\label{sec:high_current}

\begin{figure*}
	\begin{center}
		\subfloat[\label{}]{
			\includegraphics[scale=0.38]{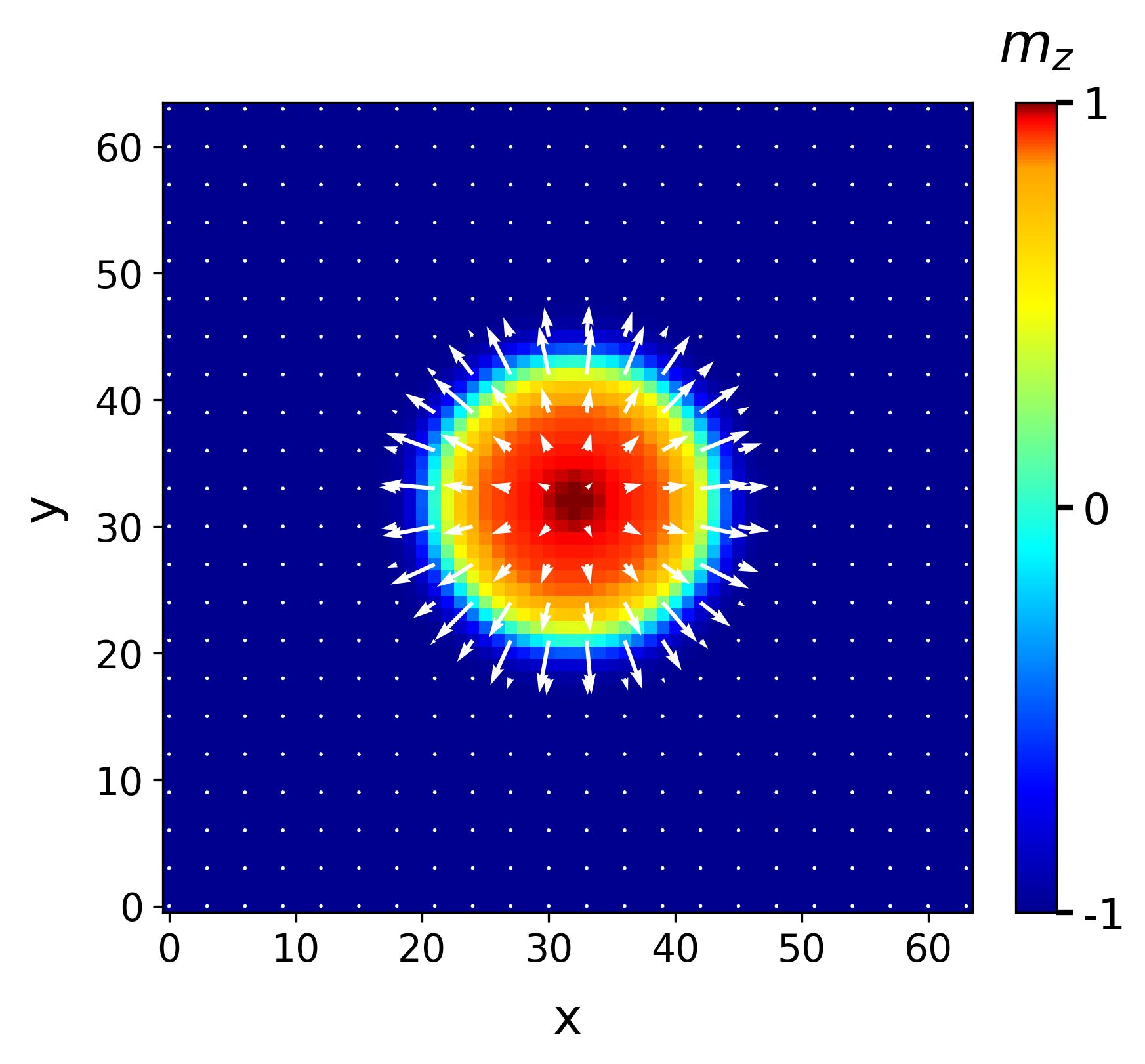}}
		\subfloat[\label{}]{
			\includegraphics[scale=0.38]{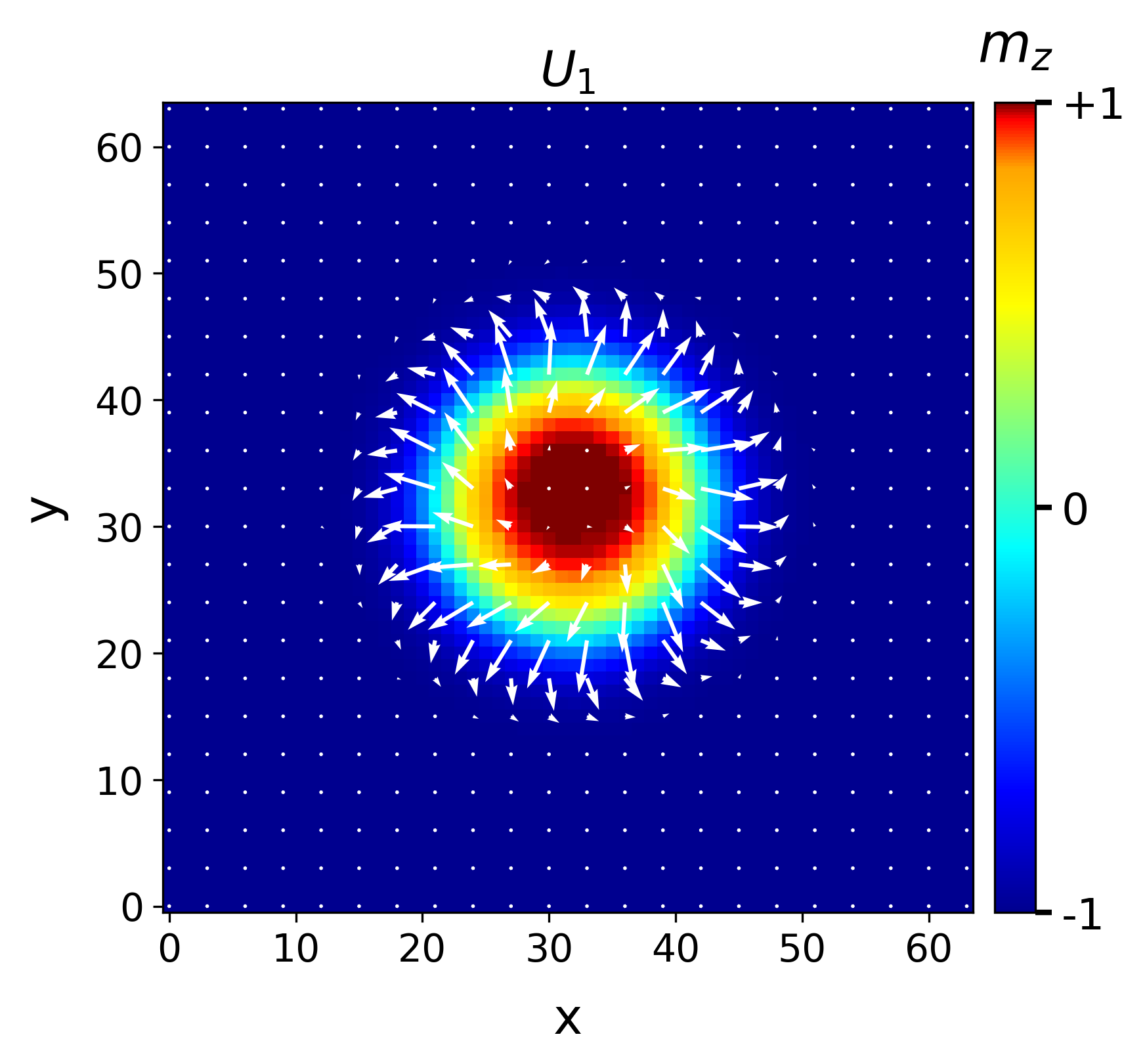}}
		\subfloat[\label{}]{
			\includegraphics[scale=0.38]{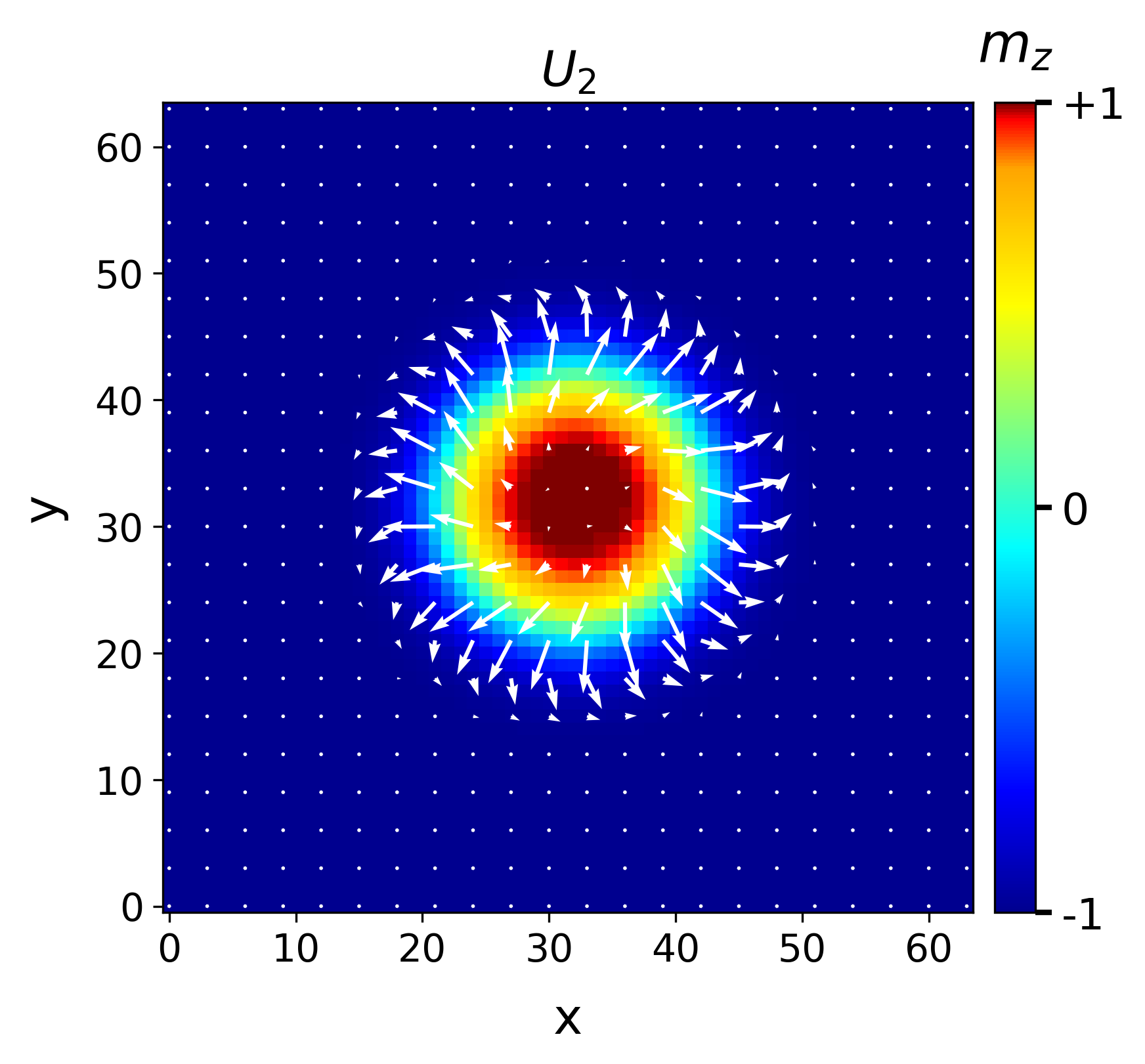}}		
	\end{center}
	\caption{Magnetic textures obtained by numerically solving the LLG equation. Panel (a) shows an isolated Néel-type skyrmion in the absence of an external spin current, with the	out-of-plane magnetization pointing upward at the skyrmion core and downward in the surrounding background. The color scale represents the out-of-plane magnetization component $m_z$, while the white arrows indicate the in-plane spin directions and thus the local azimuthal orientation of the magnetization. Panels (b) and (c) show the corresponding magnetic textures of the $U_1$ and $U_2$ skyrmions, respectively, under a small  spin current $j_{\mathrm{lab},x}=0.1\,J_{ex}/a$ with spin polarization along the $z$-direction.}
	\label{fig:STT_small_1}
\end{figure*}

We numerically solve the continuum Landau-Lifshitz-Gilbert equation, Eq.~\eqref{eq:LLG_final}, to investigate the current-induced dynamics of conventional and spin-flux skyrmions on a $64\times64$ square lattice with periodic boundary conditions. In our simulations, length and time are expressed in units of the lattice spacing $a$ and the characteristic time scale $t_0=M_sa^2/(\gamma J_{ex})$, respectively. The material parameters are chosen within the regime supporting stable isolated skyrmions in chiral magnetic systems in the absence of an applied spin current~\cite{He2022,Nagaosa2013,bera2022theoretical,Fert2017,AlSaidi2023,sandip2019,Bera2024}. The dimensionless parameter values used in the simulations are listed in Table~\ref{tab:numerical_parameters}. Estimates of the corresponding physical parameter values for a representative magnetic system are provided in Appendix~\ref{appendix:physical_parameters}.
\begin{table}
	\centering
	\caption{Dimensionless parameter values used in the numerical simulations.}
	\label{tab:numerical_parameters}
	\begin{tabular}{|l|c|}
		\hline
		Parameter & Value \\ \hline
		$Da/J_{ex}$ & $0.05$ \\
		$K_ua^2/J_{ex}$ & $0.008$ \\
		$B_{\mathrm{ex}}a^2/J_{ex}$ & $0.001$ \\
		$j_{\mathrm{lab},x}a/J_{ex}$ (low) & $0.1$ \\
		$j_{\mathrm{lab},x}a/J_{ex}$ (high) & $1.8$ \\
		$\alpha$ & $0.2$ \\ 
		\hline
	\end{tabular}
\end{table}
%==================
The LLG equation is solved using a fixed time step of $\Delta t=0.005\,t_0$, where the characteristic time scale $t_0$ is of the order of tens of femtoseconds for the representative material parameters considered in Appendix~\ref{appendix:physical_parameters}. We first relax the initial magnetic configuration in the absence of a spin current and then study its evolution under an applied spin current.
%=================
In the first stage, no analytical skyrmion solution or prescribed radial profile $\theta(r)$ is imposed. Instead, we initialize a nonuniform magnetic configuration with $\mathbf{m}=(\cos\zeta,\sin\zeta,2)/\sqrt{5}$ inside the circular region ($r<12a$) and $\mathbf{m}=(0,0,-1)$ outside this region ($r\geq 12a$). This initial configuration serves only as a starting point for the numerical relaxation and does not represent an equilibrium skyrmion. The system is then evolved for $800$ time steps  in the absence of an applied spin current ($\bm{\tau}_{\text{stt}}^{(U_k)}=0$). During this relaxation, the spatial distribution of the magnetization evolves under the competing exchange, Dzyaloshinskii--Moriya, anisotropy, and Zeeman interactions, while Gilbert damping reduces the magnetic energy. The resulting radial profile $\theta(r)$ is therefore determined self-consistently by the numerical solution of the LLG equation.
%=================
The relaxed magnetic configuration, shown in Fig.~\ref{fig:STT_small_1}(a), exhibits an isolated N'eel-type skyrmion with an upward-pointing core magnetization ($m_z=1$) embedded in a downward-pointing ferromagnetic background ($m_z=-1$). Unlike the initial configuration, the relaxed texture exhibits a smooth spatial variation of the magnetization between the core and the surrounding ferromagnetic region.
%====================
In the second stage, this relaxed skyrmion configuration is used as the initial state for investigating current-induced dynamics. A finite spin current is applied, and the LLG equation is integrated for an additional $400$ time steps ($\Delta t_{\mathrm{drive}}=2t_0$) to examine the resulting skyrmion motion and deformation.

To characterize the strength of the applied spin current, we introduce the dimensionless ratio $j_{\mathrm{lab},x}a/J_{ex}$, which measures the relative strength of the characteristic current-induced and exchange torque scales. We first consider a weak spin current with $j_{\mathrm{lab},x}=0.1\,J_{ex}/a$. Figures~\ref{fig:STT_small_1}(b) and \ref{fig:STT_small_1}(c) show the magnetization configurations of the $U_1$ and $U_2$ skyrmions after evolving for $300$ time steps under a weak $z$-polarized spin current, starting from the zero-current configurations relaxed over $800$ time steps. Both textures retain their equilibrium profiles with minor radial and azimuthal deformation. This observation supports the rigid-texture approximation adopted in the collective-coordinate Thiele formalism (Sec.~\ref{section:Thiele}).
%===============
\begin{figure*}
	\begin{center}
		\subfloat[\label{}]{
			\includegraphics[scale=0.38]{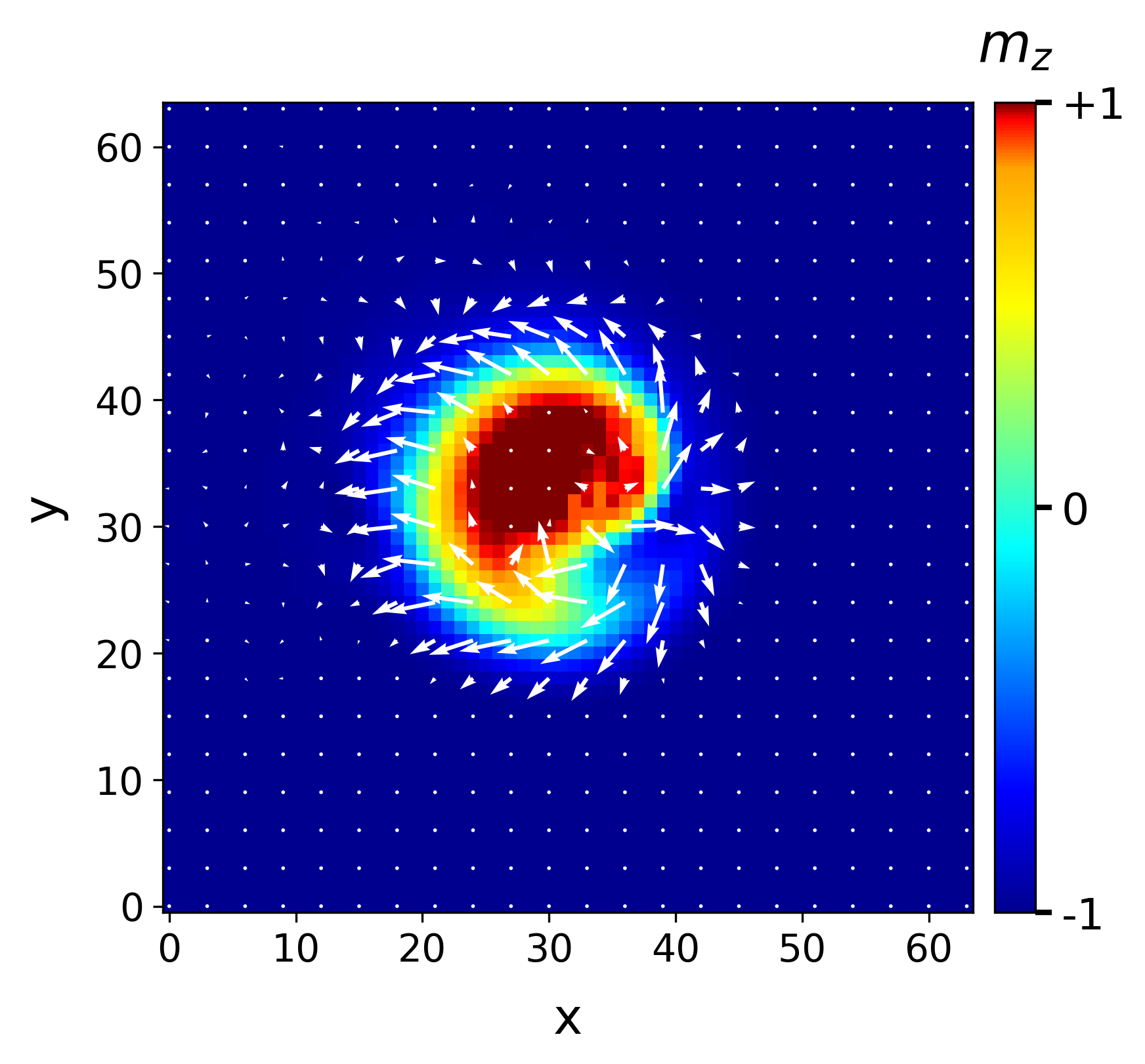}}
		\subfloat[\label{}]{
			\includegraphics[scale=0.38]{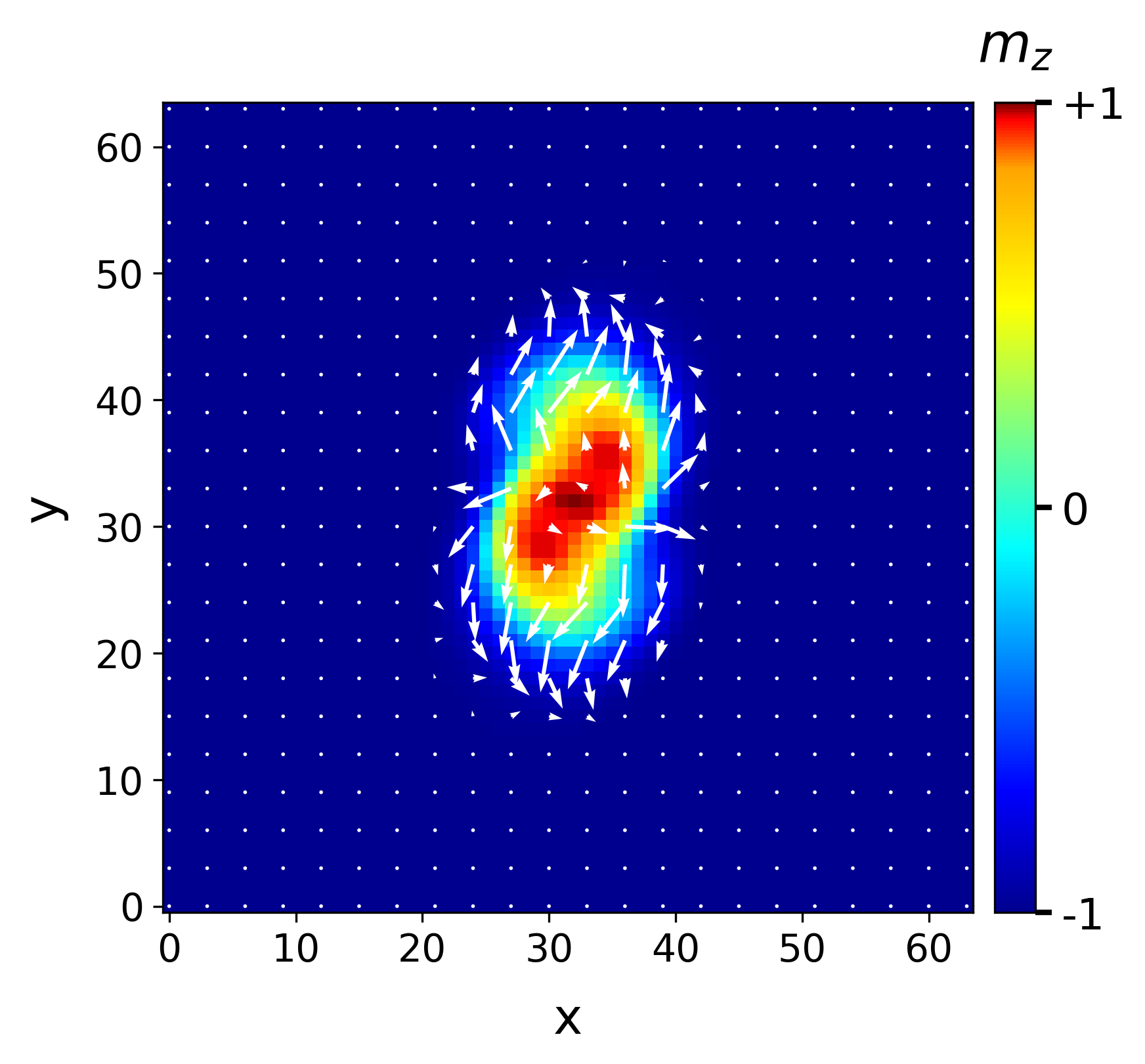}}
		\subfloat[\label{}]{
			\includegraphics[scale=0.38]{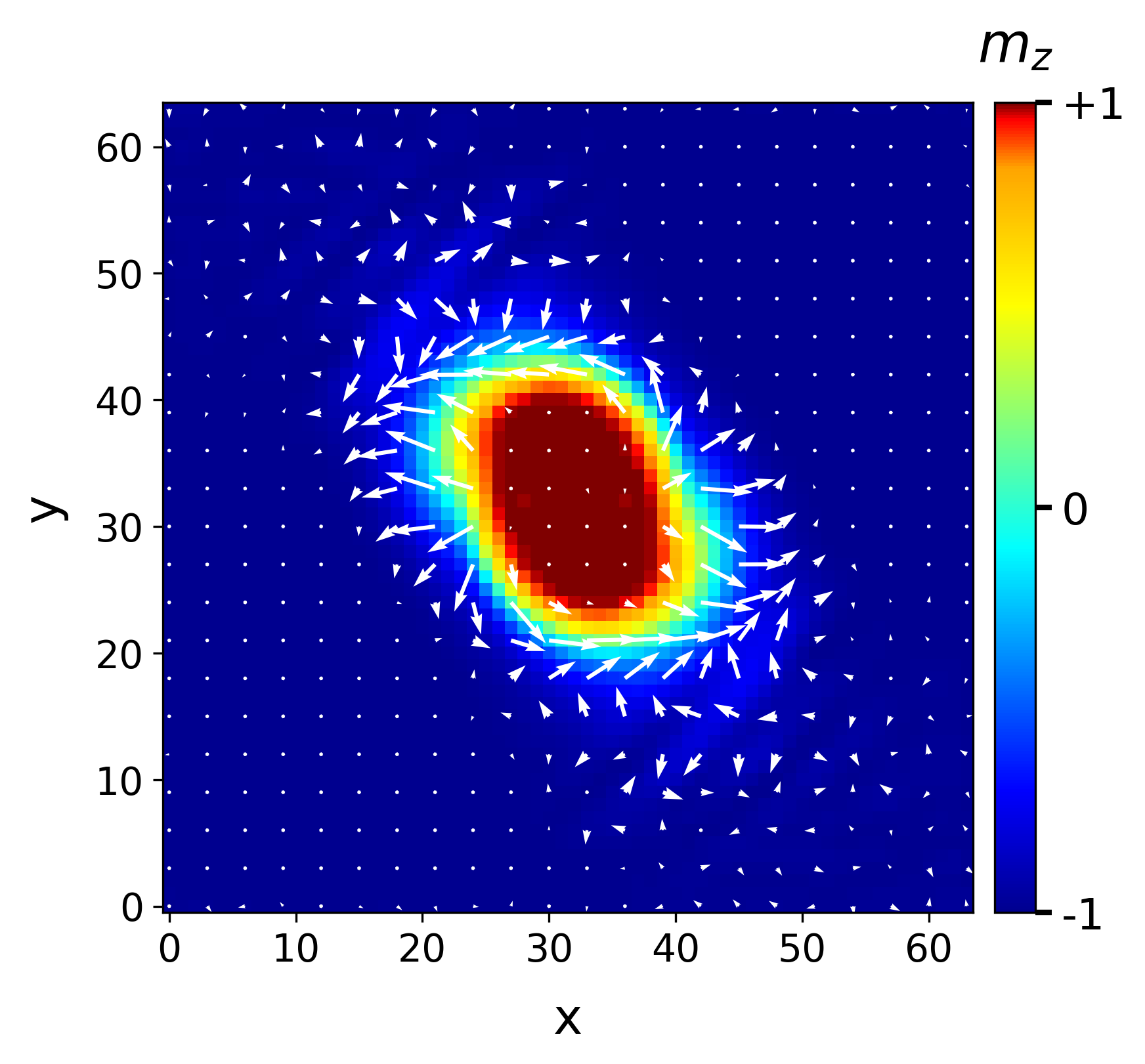}}	
		\\
		\subfloat[\label{}]{
			\includegraphics[scale=0.38]{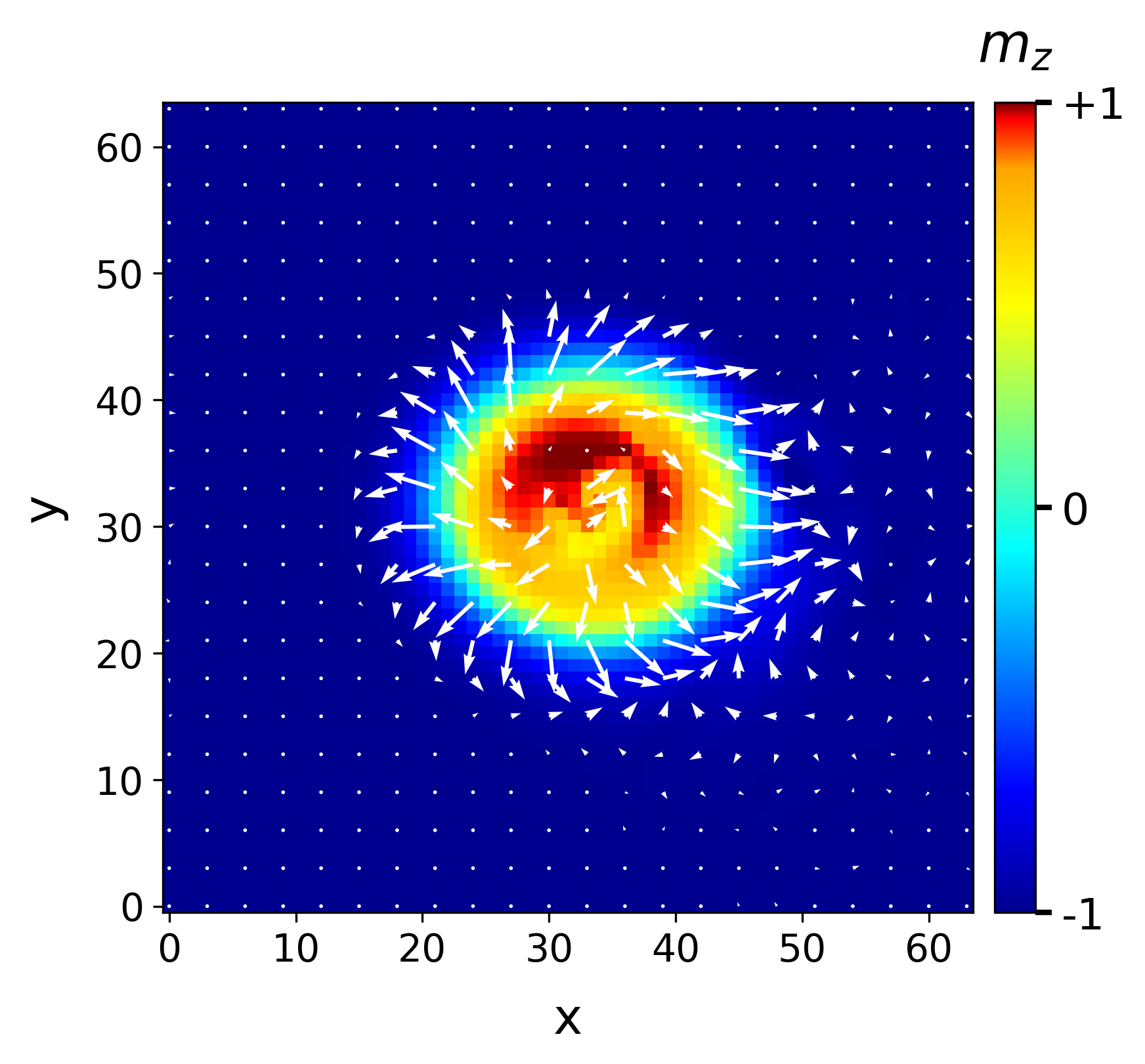}}
		\subfloat[\label{}]{
			\includegraphics[scale=0.38]{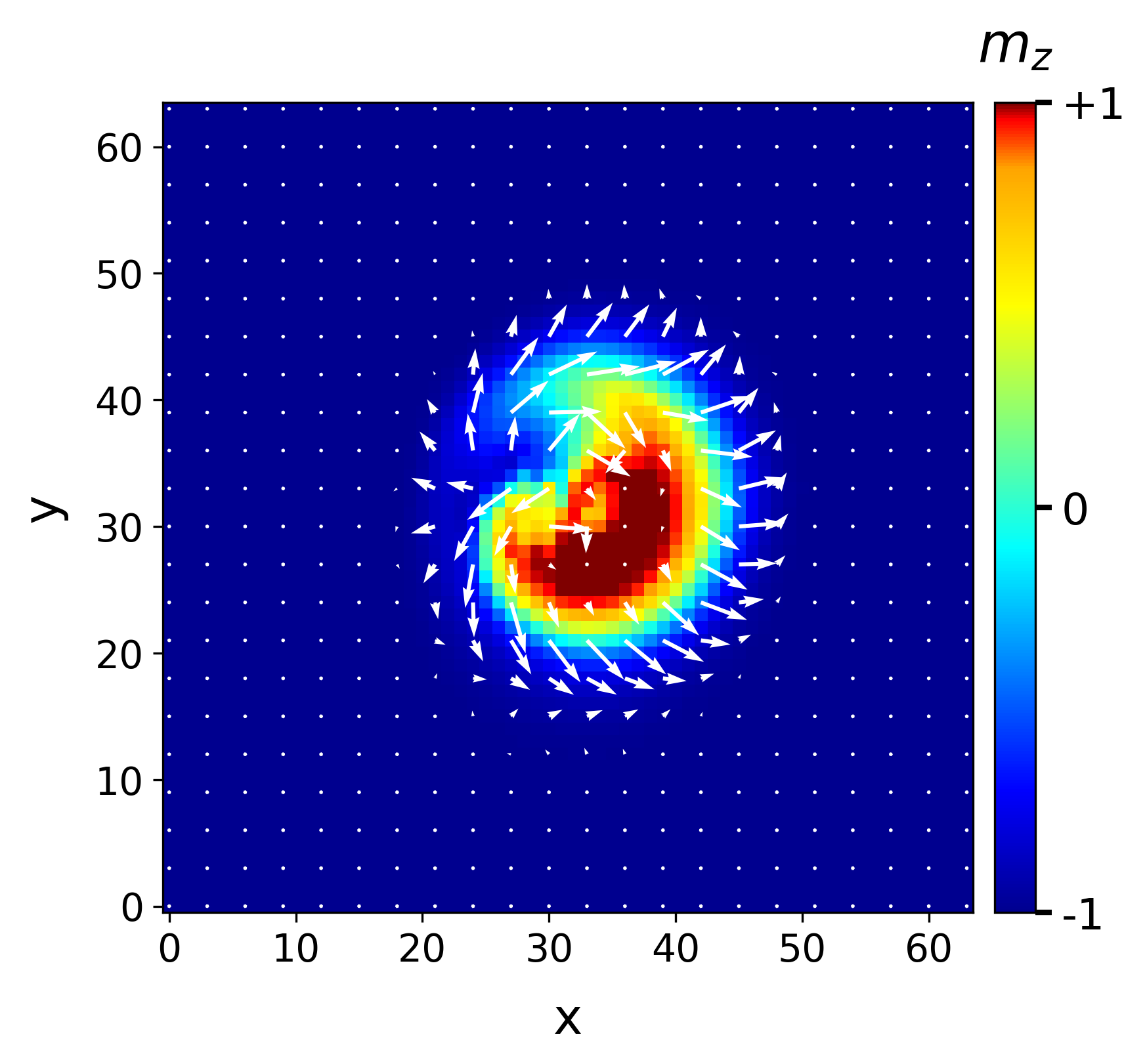}}
		\subfloat[\label{}]{
			\includegraphics[scale=0.38]{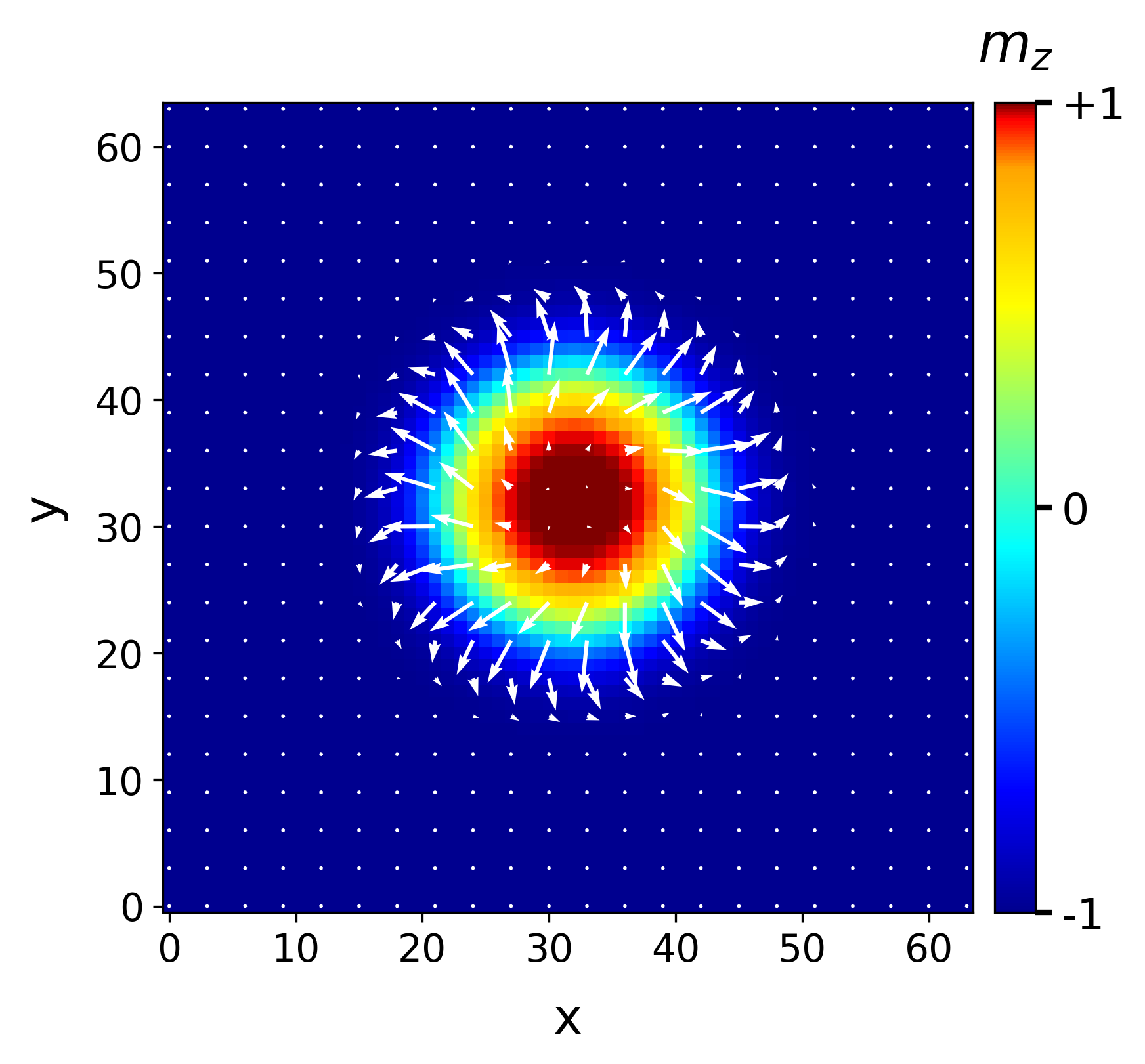}}	
	\end{center}
	\caption{Relaxed local magnetic textures obtained from the LLG equation in the presence of a large spin current, $j_{\mathrm{lab},x}=1.8\,J_{ex}/a$. Panels (a)-(c) show the textures for $z$-, $x$-, and $y$-polarized spin currents, respectively, for the $U_1$ skyrmion, while panels (d)-(f) show the corresponding results for the $U_2$ skyrmion. The color scale represents the out-of-plane magnetization component $m_z$, while the arrows indicate the in-plane spin direction and, hence, the local azimuthal angle.}
	\label{fig:STT_large}
\end{figure*}

We next consider the strong-current regime by increasing the spin current density to $j_{\mathrm{lab},x}=1.8\,J_{ex}/a$, for which the characteristic current-induced torque scale becomes comparable to the exchange torque scale. Figures~\ref{fig:STT_large}(a)-(f) show the resulting magnetization configurations of the $U_1$ skyrmion (top panels) and the $U_2$ skyrmion (bottom panels) for spin currents polarized along the $z$, $x$, and $y$ directions, respectively.   In the general torque expression [Eq.~\eqref{eq:torque_general}], $S_{k,\theta}^\alpha$ and $S_{k,\phi}^\alpha$ describe the torque components along $\hat{e}_\theta$ and $\hat{e}_\phi$, respectively, which drive local changes in the polar angle $\theta$ and the azimuthal angle $\phi$. The deformation of the skyrmion texture depends on the spatial distribution of these torque components.
%==========
For the conventional $U_1$ skyrmion, a $z$-polarized spin current produces an asymmetric redistribution of the out-of-plane magnetization near the skyrmion boundary along the $x$ axis [Fig.~\ref{fig:STT_large}(a)], consistent with the dipolar structure of $S_{1,\theta}^z$ [Fig.~\ref{fig:comprehensive_torque_profiles_u1}(a)]. Under an $x$-polarized spin current, the skyrmion core develops an elliptical profile elongated predominantly along the $y$ direction [Fig.~\ref{fig:STT_large}(b)]. In contrast, a $y$-polarized spin current produces an elliptical deformation along the  diagonal  [Fig.~\ref{fig:STT_large}(c)]. These polarization-dependent deformations are consistent with the real-space distributions of $S_{1,\theta}^x$ and $S_{1,\theta}^y$ shown in Figs.~\ref{fig:comprehensive_torque_profiles_u1}(b) and \ref{fig:comprehensive_torque_profiles_u1}(c), respectively.
%=====
For the spin-flux $U_2$ skyrmion, a $z$-polarized spin current produces an asymmetric redistribution of the out-of-plane magnetization inside the skyrmion core along the $x$ axis [Fig.~\ref{fig:STT_large}(d)], while the outer boundary remains nearly unchanged relative to the zero-current equilibrium state [Fig.~\ref{fig:STT_small_1}(a)]. This behavior is consistent with the spatial distribution of $S_{2,\theta}^z$ [Fig.~\ref{fig:comprehensive_torque_profiles_u2}(a)]. Under an $x$-polarized spin current, the skyrmion exhibits only a slight core distortion along the negative $x$ direction [Fig.~\ref{fig:STT_large}(e)], while its overall circular profile is largely preserved. Similarly, under a $y$-polarized spin current, the skyrmion remains nearly undeformed [Fig.~\ref{fig:STT_large}(f)]. These observations are consistent with the real-space distributions of $S_{2,\theta}^x$ and $S_{2,\theta}^y$ shown in Figs.~\ref{fig:comprehensive_torque_profiles_u2}(b) and \ref{fig:comprehensive_torque_profiles_u2}(c), respectively. Overall, for all three spin-current polarizations considered, the spin-flux skyrmion exhibits weaker shape deformation than the conventional skyrmion under identical current-driving conditions.

\begin{figure*}
	\begin{center}
		\subfloat[\label{}]{
			\includegraphics[scale=0.4]{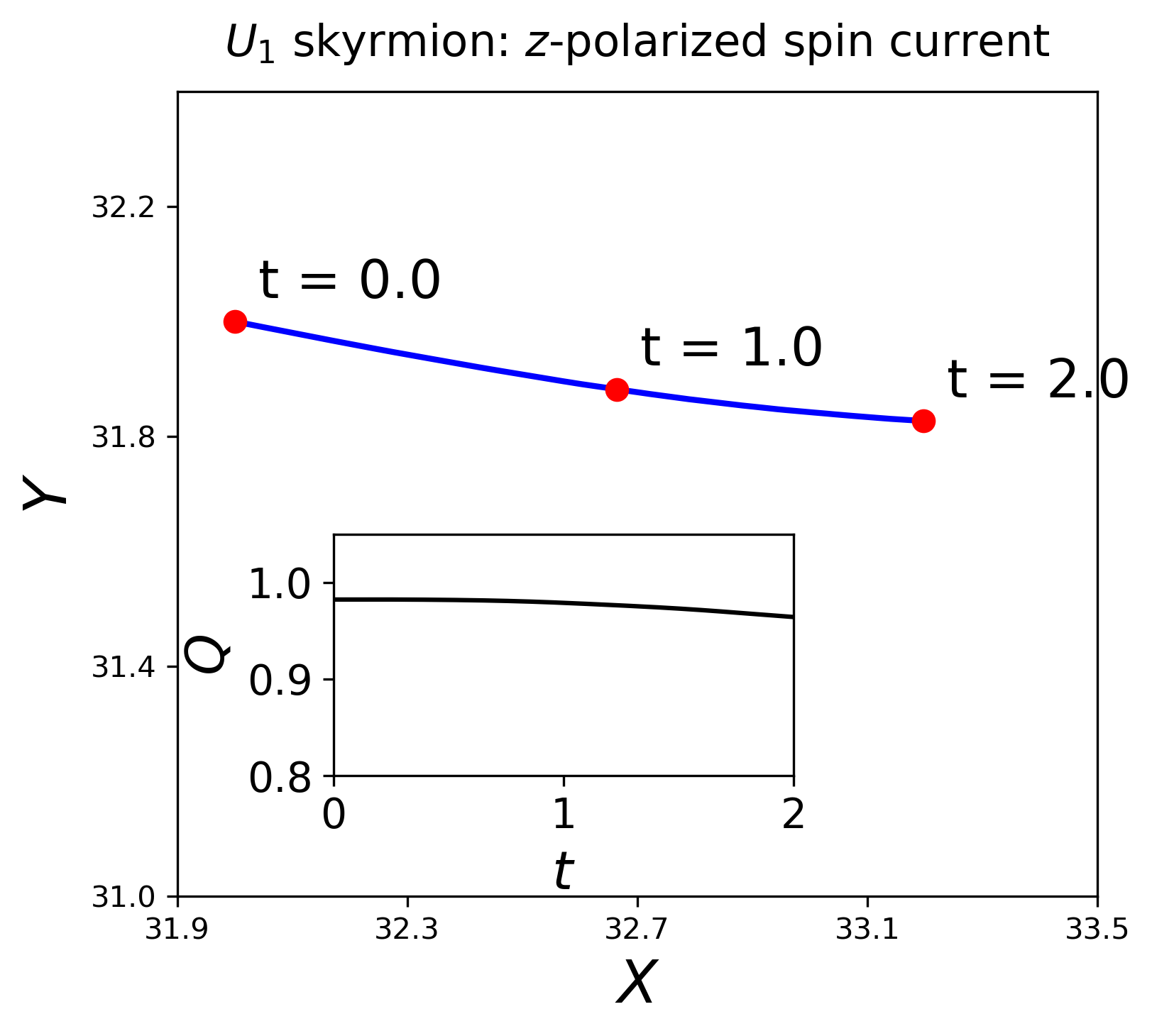}}
		\subfloat[\label{}]{
			\includegraphics[scale=0.4]{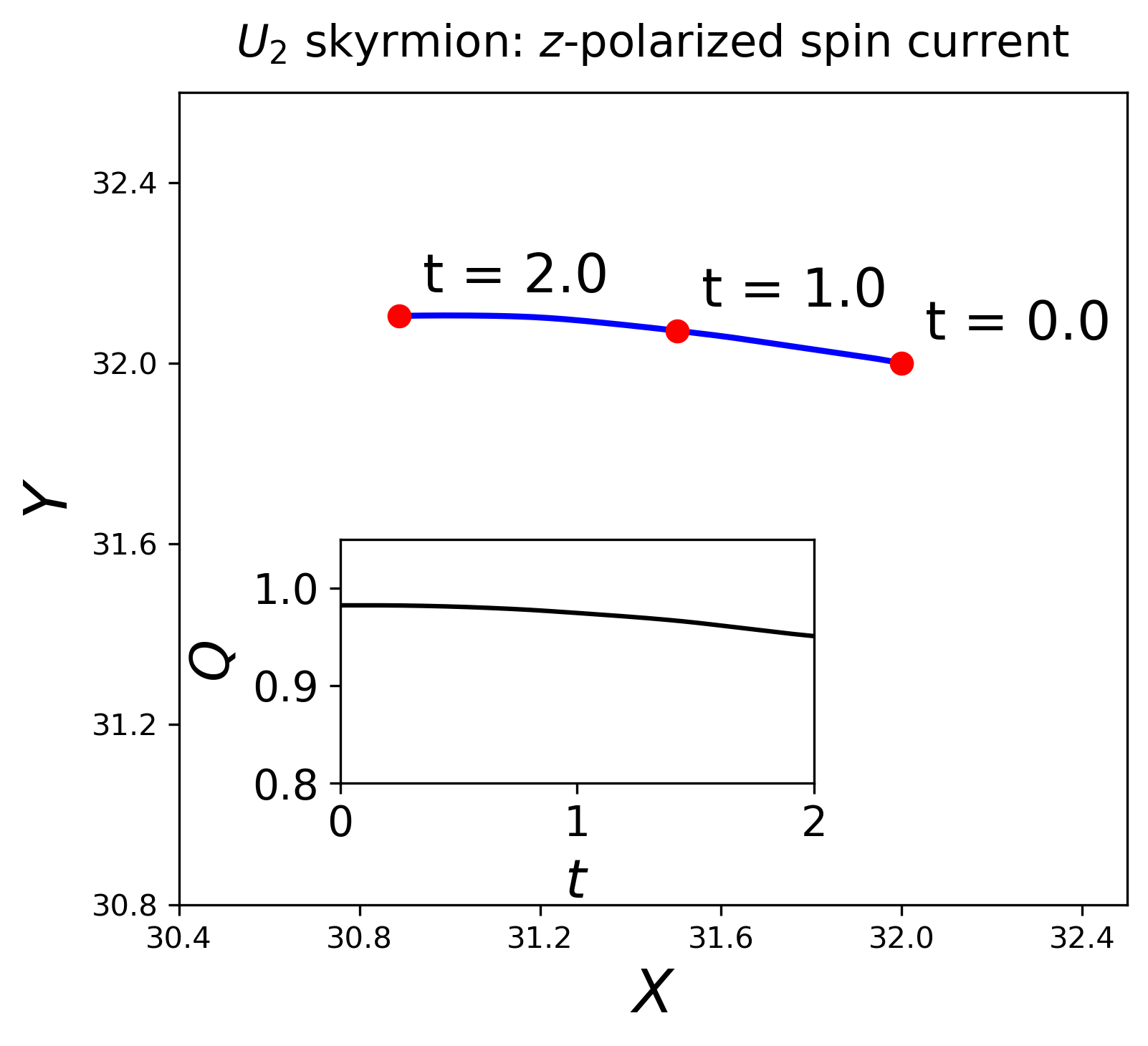}}
		\subfloat[\label{}]{
			\includegraphics[scale=0.4]{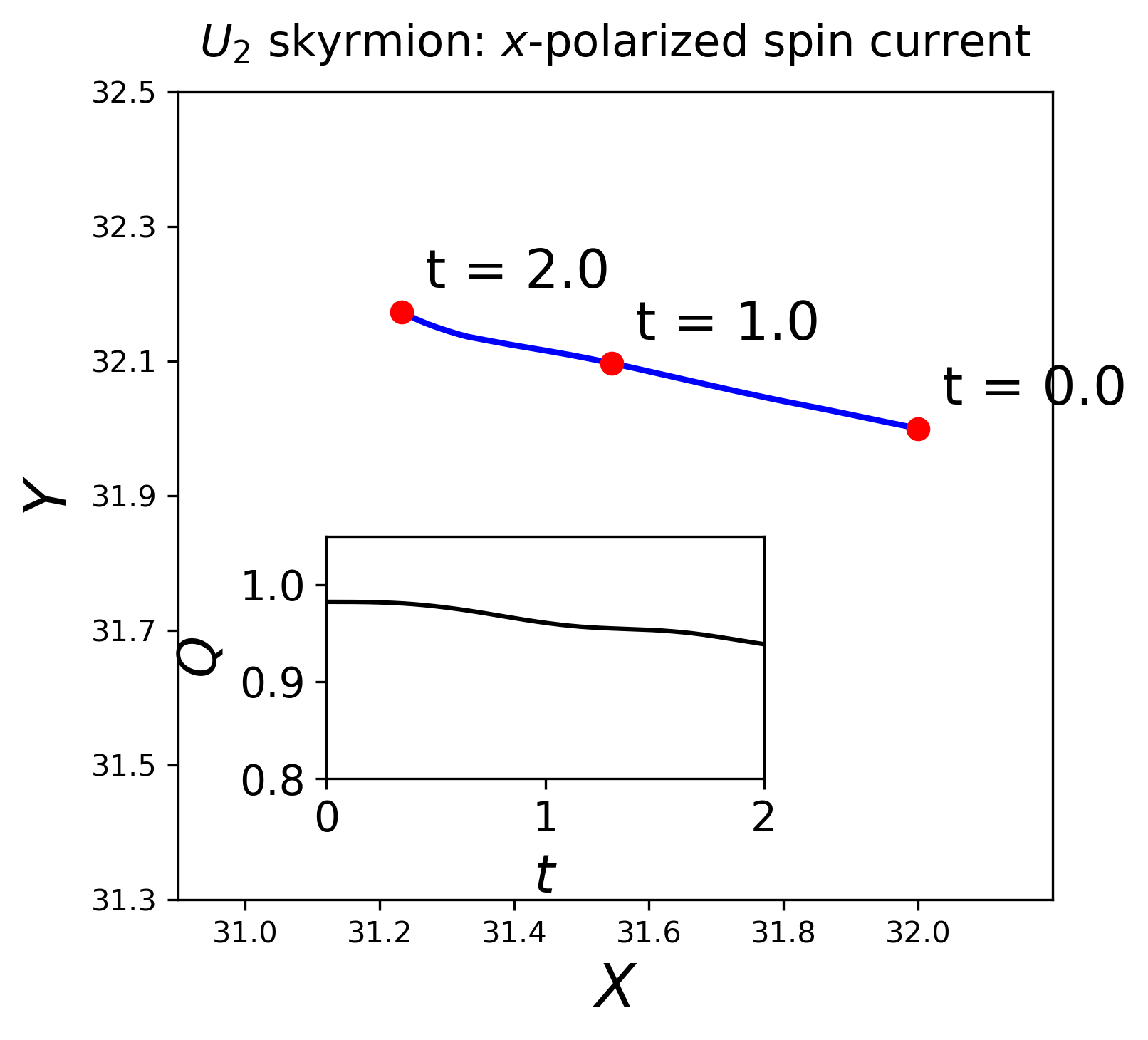}}
	\end{center}
\caption{Skyrmion trajectories obtained from numerical solutions of the LLG equation \eqref{eq:LLG_final} for a spin current flowing along the $x$ axis with a fixed current density $j_{\mathrm{lab},x}=1.8\,J_{ex}/a$. Panel (a) shows the trajectory of a conventional skyrmion driven by a $z$-polarized spin current, while panels (b) and (c) show the trajectories of a spin-flux skyrmion driven by $z$- and $x$-polarized spin currents, respectively. The coordinates $(X,Y)$ denote the position of the skyrmion center, with an initial position of $(32a,32a)$, and are plotted in units of the lattice spacing $a$. The trajectories are obtained up to $t=2t_0$, where $t_0$ is typically of the order of femtoseconds, depending on the material (see Table~\ref{tab:physical_parameters} in  Appendix \ref{appendix:physical_parameters}). The blue dots represent the skyrmion positions at successive time steps, while the red dots indicate positions at selected times. The insets show the time evolution of the skyrmion number $Q$~\cite{Bera2026}, which remains close to unity throughout the simulation. All other simulation parameters are listed in Table~\ref{tab:numerical_parameters}.}
\label{fig:trajectory}	
\end{figure*}

In addition to inducing deformation of the magnetization texture, the applied spin current also drives the translational motion of the skyrmion. To investigate this motion, we track the position of the skyrmion center as a function of time for each spin-current polarization, keeping the direction of spin-current flow along the $x$ axis with a  fixed current density $j_{\mathrm{lab},x}=1.8\,J_{ex}/a$. After obtaining the relaxed skyrmion configuration, we switch on the spin current, defining this instant as $t=0$, and integrate the LLG equation up to $t=2t_0$.
%=========
The blue curve in Fig.~\ref{fig:trajectory}a shows the trajectory of the conventional $U_1$ skyrmion under a $z$-polarized spin current, with the red dots indicating its position at selected time intervals. Starting from the initial position $(X,Y)=(32,32)$, the skyrmion moves predominantly along the $x$ direction with a small transverse displacement. The ratio of the transverse to longitudinal velocity obtained from the numerical trajectory is approximately $v_{y,\mathrm{sk}}/v_{x,\mathrm{sk}}\simeq0.2$, in agreement with the analytical result $v_{y,\mathrm{sk}}/v_{x,\mathrm{sk}}=\alpha$ derived in the section \ref{section:Thiele}, where $\alpha=0.2$ is the Gilbert damping constant used in our simulations. The final magnetization configuration at $t=2t_0$ is shown in Fig.~\ref{fig:STT_large}(a). Throughout the time evolution, the skyrmion number remains close to unity. In contrast, for $x$- and $y$-polarized spin currents, no appreciable transverse motion is observed, although the magnetization texture undergoes deformation, as discussed above.
%=================
For the spin-flux $U_2$ skyrmion, the skyrmion number also remains close to unity throughout the time evolution. Figure~\ref{fig:trajectory}(b) shows its trajectory under a $z$-polarized spin current. The transverse displacement, $\Delta Y=Y(2t_0)-Y(0)$, is considerably smaller than the longitudinal displacement, $\Delta X=X(2t_0)-X(0)$, indicating that the skyrmion moves predominantly along the $x$ direction. However, the ratio $\Delta Y/\Delta X$, which corresponds to the ratio of the time-averaged transverse and longitudinal velocities, differs from the Gilbert damping constant $\alpha$. Furthermore, under the same $z$-polarized spin current, the displacement of the spin-flux skyrmion is considerably smaller than that of the conventional skyrmion.
%======================
Unlike the conventional skyrmion, the spin-flux skyrmion also exhibits translational motion under an $x$-polarized spin current, as shown in Fig.~\ref{fig:trajectory}(c). In this case, the ratio of the time-averaged transverse and longitudinal velocities is approximately $0.2$, consistent with the value of $\alpha$ used in our simulations. No appreciable translational motion is observed under a $y$-polarized spin current.

\subsection{Thiele Collective Coordinate Framework}\label{section:Thiele}

Our numerical simulations in the low-current regime confirm that while the internal magnetization profile of the skyrmion remains essentially undeformed, its center undergoes steady translational motion over time under an applied spin current. Because internal distortions are negligible in this weak-driving limit, the skyrmion can be accurately treated as a rigid body, enabling an analytical calculation of its translational dynamics via the Thiele formalism~\cite{Thiele1973}. Within this rigid-texture limit, the time-dependent magnetization is parameterized by the instantaneous skyrmion core position $\bm{R}(t) = (X(t), Y(t))$ via $\bm{m}(\bm{r},t) = \bm{m}(\bm{r} - \bm{R}(t))$. Projecting the LLG equation~\eqref{eq:LLG_final}, including the current-induced STTs, onto the translational modes yields the Thiele equation of motion (see Appendix~\ref{appendix:velocity_rigidbody}). In component form, it reads~\cite{Liu,Iwasaki2013,Kim2023}
\begin{align}
	G_{ij}v_{i,\mathrm{sk}}^{(U_k)}+\alpha D_{ji}v_{i,\mathrm{sk}}^{(U_k)}=F_j^{(U_k)}, \label{eq:thiele_component}
\end{align}
where repeated spatial indices are summed over, with $i,j\in\{x,y\}$, $v_{i,\mathrm{sk}}^{(U_k)}$ denotes the $i$th component of the skyrmion drift velocity, and $F_j^{(U_k)}$ is the current-induced driving force for the $U_k$ texture, both expressed in units of $\mathrm{m/s}$. The dimensionless gyrotropic and dissipative tensors $G_{ij}$ and $D_{ij}$ are defined, respectively, as
$G_{ij}=\int d^2r\,\bm{m}\cdot\left(\partial_i\bm{m}\times\partial_j\bm{m}\right)$ and $D_{ij}=\int d^2r\,\partial_i\bm{m}\cdot\partial_j\bm{m}$,
which satisfy $G_{ij}=-G_{ji}$ and $D_{ij}=D_{ji}$. The explicit forms of the current-induced driving forces for the $U_1$ and $U_2$ skyrmions are given by (see Appendix~\ref{appendix:force}):
\begin{widetext}
\begin{align}
	F_i^{(U_1)} &= \epsilon_{ij}\frac{\gamma }{M_{s}} \int_{0}^{\infty} \!\! dr \int_{0}^{2\pi} \!\! d\zeta \left[ j_{\text{lab},j}^{z} + j_{\text{lab},j}^{x}\frac{\cos\theta\cos\zeta}{1+\cos\theta} + j_{\text{lab},j}^{y}\frac{\cos\theta\sin\zeta}{1+\cos\theta} \right] \sin\theta\frac{d\theta}{dr}, \label{eq:F_u1_explicit} \\[10pt]
	F_i^{(U_2)} &= \epsilon_{ij} \frac{\gamma }{M_{s}} \int_{0}^{\infty} \!\! dr \int_{0}^{2\pi} \!\! d\zeta \left[ j_{\text{lab},j}^{z}\cos\theta(1+\cos\zeta) + j_{\text{lab},j}^{x}\frac{\cos^2\theta\cos\zeta-\sin^2\theta}{\sin\theta} - j_{\text{lab},j}^{y}\cos\theta\sin\zeta \right] \sin\theta\frac{d\theta}{dr}, \label{eq:F_u2_explicit}
\end{align}
\end{widetext}
where $\epsilon_{ij}$ denotes the two-dimensional Levi-Civita antisymmetric tensor, and the spatial indices $i, j \in \{x, y\}$ denote the force and driving-current directions in the laboratory frame.

Equation~\eqref{eq:F_u1_explicit} shows that for the conventional $U_1$ skyrmion, only the out-of-plane $z$-polarized spin current produces a finite net driving force after azimuthal integration. Although local torque densities exist for all spin polarizations (see Fig.~\ref{fig:comprehensive_torque_profiles_u1}), the $x$- and $y$-polarized contributions carry $\cos\zeta$ and $\sin\zeta$ angular modulations that integrate to zero over $\zeta \in [0, 2\pi)$.
%==================
In contrast, the spin-flux $U_2$ skyrmion [Eq.~\eqref{eq:F_u2_explicit}] exhibits a  different polarization selectivity. The $y$-polarized  contribution vanishes identically upon azimuthal integration due to its  $\sin\zeta$ dependence. Although the $z$-polarized term survives the azimuthal integral via the $(1+\cos\zeta)$ factor, its radial integrand is proportional to $\sin 2\theta \, (d\theta/dr) = \frac{8\rho^2 r(\rho^2 - r^2)}{(r^2+\rho^2)^3}$. The integrand changes sign at the core radius $r=\rho$, and the inner and outer radial contributions cancel exactly upon integration over $r\in[0,\infty)$, resulting in a vanishing net driving force for a $z$-polarized spin current. This cancellation is independent of the particular radial profile, since $\int_0^\infty dr\,\sin 2\theta\,(d\theta/dr)=-\frac{1}{2}[\cos 2\theta]_0^\infty=0$ for a circularly symmetric skyrmion satisfying the appropriate boundary conditions~\cite{sandip2019,Hubert1994}.  However, the above result is obtained for an isolated, circularly symmetric skyrmion in the continuum limit within the rigid-texture approximation. As shown by our numerical LLG results in Sec.~\ref{sec:high_current}, a strong $z$-polarized spin current induces an asymmetric deformation of the spin-flux skyrmion, such that the magnetization angles $\theta(r,\zeta)$ and $\phi(r,\zeta)$ generally depend on both radial and azimuthal coordinates. The exact cancellation obtained for the circularly symmetric profile is therefore not necessarily preserved. This deformation, together with finite-size and lattice-discretization effects, may account for the small but finite translational motion observed in our numerical simulations under a $z$-polarized spin current.
%==================
Conversely, the longitudinally polarized ($x$-axis) spin current generates a robust, non-vanishing net force on the spin-flux skyrmion. In Eq.~\eqref{eq:F_u2_explicit}  the $x$-polarized radial integrand is proportional  to $(\cos^2\theta\cos\zeta - \sin^2\theta)\frac{d\theta}{dr}$. Upon azimuthal integration, the dipolar $\cos\zeta$ term vanishes while the isotropic $-\sin^2\theta$ term survives.
%==================
Physically, this finite longitudinal response originates from the chiral phase winding embedded in the $U_2$ gauge connection. As shown in Ref.~\cite{Bera2026}, the emergent magnetic field of a spin-flux skyrmion possesses a finite $\sigma^x$ spin component, which couples directly to the $x$-polarized spin current to drive the skyrmion. By contrast, the conventional $U_1$ skyrmion lacks a finite emergent magnetic field in the in-plane spin channels~\cite{Bera2026}, explaining why its net current-induced force vanishes for both $x$- and $y$-polarized currents and remains finite exclusively for out-of-plane $z$-polarized injection.

Evaluating these force integrals for a spatially homogeneous spin current, using the specific skyrmion form $\theta(r)=2\tan^{-1}(r/\rho)$, yields distinct steady-state drift velocities for the two textures. For the conventional $U_1$ skyrmion, the velocity vector simplifies to
\begin{align}
	\begin{pmatrix}
		v_{x,\mathrm{sk}}^{(U_1)} \\
		v_{y,\mathrm{sk}}^{(U_1)}
	\end{pmatrix}
	&= \frac{\gamma}{M_s(1+\alpha^2)} \begin{pmatrix}
		\alpha j_{\text{lab},y}^{z} - j_{\text{lab},x}^{z} \\
		- j_{\text{lab},y}^{z} - \alpha j_{\text{lab},x}^{z}
	\end{pmatrix}, \label{eq:velocity_u1_homogeneous}
\end{align}
whereas for the spin-flux $U_2$ configuration, it is given by
\begin{align}
	\begin{pmatrix}
		v_{x,\mathrm{sk}}^{(U_2)} \\
		v_{y,\mathrm{sk}}^{(U_2)}
	\end{pmatrix}
	&= \frac{\pi\gamma}{4M_s(1+\alpha^2)} \begin{pmatrix}
		-\alpha j_{\text{lab},y}^{x} + j_{\text{lab},x}^{x} \\
		j_{\text{lab},y}^{x} + \alpha j_{\text{lab},x}^{x}
	\end{pmatrix}. \label{eq:velocity_u2_homogeneous}
\end{align}
%================
Consistent with established skyrmion transport theory~\cite{Zhang2004,Shibata2006}, the conventional $U_1$ skyrmion couples exclusively to the out-of-plane spin-current component $j_{\mathrm{lab},i}^{z}$ ($\hat{\bm{s}} \parallel \hat{\bm{z}}$), drifting predominantly ( for $\alpha<<1$) along the current flow direction (antiparallel to the spin current) with a transverse deflection proportional to the Gilbert damping $\alpha$. In  contrast, within the single-skyrmion, undeformed, rigid-body limit, the spin-flux $U_2$ skyrmion is unaffected by out-of-plane spin currents and responds exclusively to the in-plane component $j_{\mathrm{lab},i}^{x}$ ($\hat{\bm{s}} \parallel \hat{\bm{x}}$), drifting predominantly parallel to the injected current flow with a reduced prefactor of $\pi/4$. Table~\ref{tab:skyrmion_velocities} summarizes the resulting Cartesian velocity components for all non-vanishing current and polarization channels, factored by the common prefactor $\gamma/[M_s(1+\alpha^2)]$.

For an external spin current flowing exclusively along the $x$-direction ($j_{\mathrm{lab},y}^{\alpha} = 0$), Eqs.~\eqref{eq:velocity_u1_homogeneous} and \eqref{eq:velocity_u2_homogeneous} yield the identical transverse-to-longitudinal velocity ratio $|v_{y,\mathrm{sk}} / v_{x,\mathrm{sk}}| = \alpha$ for both skyrmion textures. Accordingly, the magnitude of the skyrmion Hall angle is given by
\begin{align}
	\theta_{\mathrm{sk}} = \tan^{-1}\!\left(\left|\frac{v_{y,\mathrm{sk}}}{v_{x,\mathrm{sk}}}\right|\right) = \tan^{-1}(\alpha).
\end{align}
depends solely on the intrinsic Gilbert damping parameter $\alpha$. Since $\alpha \ll 1$ in typical magnetic materials, the transverse  angular deflection is small. This result agrees with established theoretical and experimental studies of the skyrmion Hall effect~\cite{Zeissler2020,Bera2020,Brearton2021}, demonstrating that in the homogeneous-current and rigid-texture limits, $\theta_{\mathrm{sk}}$ is independent of both the applied spin-current amplitude and the skyrmion core radius $\rho$.

\begin{table}[t]
	\centering
\caption{Finite skyrmion velocity responses for different spin-current flow and polarization directions. The longitudinal (long.) and transverse (trans.) velocity components are given in units of $\frac{\gamma j_{\mathrm{lab}}}{M_s(1+\alpha^2)}$ (which carries dimensions of $\mathrm{m/s}$) and only non-zero components are listed.}
	\label{tab:skyrmion_velocities}
	\begin{tabular}{|c|c|c|c|c|}
		\hline
		\textbf{Config.} & \textbf{Current} & \textbf{Spin }
		& \textbf{Long. } & \textbf{Trans. } \\
		 & \textbf{direction} & \textbf{ polarization}
		& \textbf{velocity} & \textbf{ velocity} \\
		\hline
		$U_1$ & $x$ & $z$ & $-1$ & $-\alpha$ \\
		\hline
		$U_1$ & $y$ & $z$ & $-1$ & $\alpha$ \\
		\hline
		$U_2$ & $x$ & $x$ & $\frac{\pi}{4}$ & $\frac{\pi}{4}\alpha$ \\
		\hline
		$U_2$ & $y$ & $x$ & $\frac{\pi}{4}$ & $-\frac{\pi}{4}\alpha$ \\
		\hline
	\end{tabular}
\end{table}

\section{Conclusion}\label{sec:conclusion}

We have investigated the current-driven dynamics of conventional and spin-flux skyrmions within the $s$-$d$ exchange model. Comparing the two textures, we find that the additional azimuthal $\mathrm{SU}(2)$ gauge connection associated with the spin-flux skyrmion modifies the spatial distribution of the spin-transfer torque. In the weak-current, rigid-body regime, our Thiele collective-coordinate analysis shows that the conventional skyrmion is driven exclusively by an out-of-plane ($z$-polarized) spin current, whereas the spin-flux skyrmion responds predominantly to a longitudinally polarized in-plane ($x$-polarized) spin current. For an isolated spin-flux skyrmion in an infinite ferromagnet, the net driving force from a $z$-polarized spin current vanishes in the continuum limit because the radial contributions change sign across the skyrmion core radius and cancel upon integration over $r\in[0,\infty)$. This cancellation need not be exact in finite-sized systems, lattice models, or deformed skyrmion textures, where a small residual contribution from the $z$-polarized spin current may arise.

In the strong-current regime, spin-flux skyrmions exhibit less deformation than conventional skyrmions. This difference is relevant to skyrmion-based memory devices~\cite{Fert2013,Tomasello2014,Romming2013,Gobel2019}, where binary information  is encoded by the presence ($1$) or absence ($0$) of a skyrmion. Although moderate deformation preserves the skyrmion number, sufficiently strong driving currents can lead to instabilities and eventual annihilation, resulting in information loss. The reduced deformation of spin-flux skyrmions therefore suggests that they may remain stable over a wider range of applied spin currents. However, their critical breakdown current remains to be determined.

Our analysis further shows that both textures exhibit the same skyrmion Hall angle, $\theta_{\mathrm{sk}}=\tan^{-1}(\alpha)$, independent of the applied current amplitude, skyrmion radius, and microscopic interaction parameters within the homogeneous-current and rigid-body approximations. The independence of the Hall angle from the skyrmion radius is consistent with some experimental observations~\cite{Zeissler2020,Bera2020,Brearton2021}. Our results also indicate that, within the present model, the Hall angle depends only on the Gilbert damping parameter $\alpha$, providing a basis for examining this behavior in different magnetic materials.

These findings are relevant to skyrmion-based racetrack memory devices \cite{Fert2013,Tomasello2014,Gobel2019,Nagaosa2013}, where transverse motion can drive skyrmions toward channel boundaries and lead to their annihilation. Since the Hall angle depends only on $\alpha$ within our model, materials with lower Gilbert damping can reduce transverse deflection during current-driven motion. Further investigations of the critical breakdown current, spatially nonuniform spin currents, and skyrmion lattices would help extend the present analysis toward more realistic magnetic systems.

\section*{Acknowledgment}
This work was supported by the Natural  Sciences and Engineering Research  Council of Canada.

\appendix
\section{Explicit Form of Gauge Connection $U^\dagger \partial_i U$}\label{appendix:gauge_connection}

In this appendix, we explicitly evaluate the gauge connection $U^\dagger \partial_i U$ in terms of the local magnetization texture coordinates.

\subsection{Conventional Skyrmion}

The unitary matrix $U_1$ for a conventional skyrmion, as introduced in the main manuscript text, can be compactly expressed as $U_1 = -i \bm{n} \cdot \bm{\sigma}$. Here, $\bm{n}$ is a unit vector defined by $	\bm{n} = \left(\sin\frac{\theta}{2}\cos\phi \, , \, \sin\frac{\theta}{2}\sin\phi \, , \, \cos\frac{\theta}{2}\right)$. 
The corresponding local magnetization vector is given by $\bm{m} \equiv (m_x, m_y, m_z) = (\sin\theta\cos\phi, \sin\theta\sin\phi, \cos\theta)$. Using standard trigonometric half-angle identities, the components of $\bm{m}$ can be mapped directly to $\bm{n}$ via:
\begin{align}
	\bm{m} &= (\sin\theta\cos\phi, \, \sin\theta\sin\phi, \, \cos\theta) \nonumber \\
	&= (2n_x n_z, \, 2n_y n_z, \, 2n_z^2 - 1).
\end{align}
This allows us to express $\bm{n}$ explicitly in terms of the magnetization vector components:
\begin{align}
	&n_x = \frac{m_x}{2n_z} = \frac{m_x}{\sqrt{2(1+m_z)}}, \nonumber\\&
	n_y = \frac{m_y}{2n_z} = \frac{m_y}{\sqrt{2(1+m_z)}}, 
	\nonumber\\&n_z = \sqrt{\frac{1+m_z}{2}}.
\end{align}
Thus, the  vector $\bm{n}$ can be written compactly as $
	\bm{n} = \frac{\bm{m} + \hat{z}}{\sqrt{2(1+m_z)}}$.
Next, we evaluate the spatial derivative term $U_1^\dagger \partial_i U_1$:
\begin{align}
	U_1^\dagger \partial_i U_1 = (\bm{n} \cdot \bm{\sigma})(\partial_i \bm{n} \cdot \bm{\sigma}).
\end{align}
Employing the standard Pauli matrix identity $(\bm{a}\cdot\bm{\sigma})(\bm{b}\cdot\bm{\sigma}) = (\bm{a}\cdot\bm{b})\sigma^0 + i(\bm{a}\times\bm{b})\cdot\bm{\sigma}$, and noting that $\bm{n}\cdot\partial_i\bm{n} = 0$ due to the unit length constraint $|\bm{n}|=1$, we obtain:
\begin{align}
	U_1^\dagger \partial_i U_1 = i(\bm{n} \times \partial_i \bm{n})\cdot \bm{\sigma}.
\end{align}
Differentiating our compact expression for $\bm{n}$ yields:
\begin{align}
	\partial_i \bm{n} = \frac{\partial_i \bm{m}}{\sqrt{2(1+m_z)}} - \frac{\bm{m}+\hat{z}}{(2(1+m_z))^{3/2}}\partial_i m_z.
\end{align}
Evaluating the cross product with $\bm{n}$ cancels the second term, giving:
\begin{align}
	\bm{n} \times \partial_i \bm{n} = \frac{(\bm{m}+\hat{z}) \times \partial_i \bm{m}}{2(1+m_z)}.
\end{align}
Therefore, the spin operator projection becomes:
\begin{align}
	(\bm{n} \times \partial_i \bm{n})\cdot\bm{\sigma} = \frac{(\bm{m}+\hat{z}) \times \partial_i \bm{m}}{2(1+m_z)} \cdot \bm{\sigma}.
\end{align}
Finally, the required explicit gauge connection expression evaluates to:
\begin{align}\label{eq:u1expression1}
	U_1^\dagger \partial_i U_1 &= i\left[\frac{(\bm{m}+\hat{z}) \times \partial_i \bm{m}}{2(1+m_z)}\right] \cdot \bm{\sigma} 
\end{align}

\subsection{Spin-Flux Skyrmion} \label{appendix:spin_flux_skyrmion}

For the spin-flux skyrmion configuration, the unitary operator $U_1$ is factorized using an alternate parameterization sequence:
\begin{align}
	U_1 &= -i\left(\sigma^x\sin\frac{\theta}{2}\cos\phi + \sigma^y\sin\frac{\theta}{2}\sin\phi + \sigma^z\cos\frac{\theta}{2}\right) \nonumber \\
	&= \exp\left(-i\frac{\sigma^z\phi}{2}\right) \exp\left(-i\frac{\sigma^y\theta}{2}\right) \exp\left(-i\sigma^z\frac{\pi-\phi}{2}\right) \nonumber \\
	&= U_2 \, U_c,
\end{align}
where the  unitary transformation matrix $	U_c \equiv \exp\left(-i\sigma^z\frac{\pi-\phi}{2}\right) = \sin\frac{\phi}{2}\sigma^0 - i\cos\frac{\phi}{2}\sigma^z$. By substituting the product expansion $U_1 = U_2 U_c$ into the derivative connection equation, we write:
\begin{align}
	U_1^\dagger \partial_i U_1 &= U_c^\dagger U_2^\dagger \partial_i (U_2 U_c) \nonumber \\
	&= U_c^\dagger \left[ U_2^\dagger(\partial_i U_2)U_c + \partial_i U_c \right].
\end{align}
Multiplying by $U_c$ from the left and $U_c^\dagger$ from the right leads to:
\begin{align}
	U_c U_1^\dagger (\partial_i U_1) U_c^\dagger = U_2^\dagger \partial_i U_2 + (\partial_i U_c)U_c^\dagger.
\end{align}
Solving for  $U_2^\dagger\partial_i U_2$  and using  Eq.~\eqref{eq:u1expression1}  we obtain:
\begin{align}\label{eq:u2expression1}
	U_2^\dagger\partial_i U_2 &= U_c \left[ i\left[\frac{(\bm{m}+\hat{z}) \times \partial_i \bm{m}}{2(1+m_z)}\right] \cdot \bm{\sigma}\right] U_c^\dagger - (\partial_iU_c)U_c^\dagger \nonumber \\ 
	&= i\left[\frac{(\bm{m}+\hat{z}) \times \partial_i \bm{m}}{2(1+m_z)}\right] \cdot \left( U_c \bm{\sigma} U_c^\dagger \right) - \frac{i\sigma^z}{2} \partial_i \phi 
\end{align}

\section{Analytical Derivation of Spin-Transfer Torques from the Local  Energy}\label{appendix:stt_derivation}

In this appendix, we first derive the local  energy density for both conventional and spin-flux skyrmions. These energy densities are subsequently used to obtain the effective magnetic fields and the corresponding spin-transfer torques through functional variation with respect to the local magnetization.

\subsection{ Local Energy Density}
The interaction Hamiltonian in the local spin frame is given by
\begin{equation}
	H_{\mathrm{stt}}
	=\frac{1}{2\mu}\left[
	2i\hbar(i\hbar U^\dagger\partial_i U)\partial_i
	\right]
	=-\frac{\hbar^2}{\mu}(U^\dagger\partial_i U)\partial_i\,,
	\label{eq:H_st_local}
\end{equation}
where summation over the repeated spatial index $i$ is implied. The expectation value of this Hamiltonian gives the interaction energy,
\begin{equation}
	E_{\mathrm{stt}}
	=\int d^2r\,(\psi')^\dagger H_{\mathrm{stt}}\psi'
	=\int d^2r\,\mathcal{E}_{\mathrm{stt}},
\end{equation}
where $\psi'=U^\dagger\psi$ is the electron spinor in the local spin frame and
\begin{equation}
	\mathcal{E}_{\mathrm{stt}}
	=(\psi')^\dagger H_{\mathrm{stt}}\psi'
\end{equation}
is the local  energy density. Since the transformation matrix $U$ depends on the local magnetization, the interaction energy density depends on the magnetization angles $\theta$ and $\phi$ and their spatial derivatives. To express the interaction energy density in terms of the electron velocity and spin, we introduce a velocity operator in the local spin frame, $	\hat{v}_{i}=-\frac{i\hbar}{\mu}\partial_i$. In the absence of spin-orbit coupling, we define the corresponding spin current density, representing the flow of spin angular  momentum, as~\cite{Tatara2008}
\begin{equation}
	j_{\mathrm{loc},i}^{a}
	=\frac{\hbar}{2}\psi'^\dagger\sigma^a\hat{v}_{i}\psi',
	\qquad a\in\{x,y,z\}.
\end{equation}
We now evaluate  energy densities separately for the two skyrmions.

\subsubsection{Conventional skyrmion ($U_1$)}

For the conventional skyrmion, substituting the transformation matrix $U_1$ into Eq.~\eqref{eq:H_st_local} yields
\begin{align}
	E_{\mathrm{stt}}^{(U_1)}
	&=-\frac{\hbar^2}{\mu}\int d^2r\,
	(\psi')^\dagger(U_1^\dagger\partial_i U_1)
	\partial_i\psi'\nonumber\\
	&=-\frac{i\hbar^2}{\mu}\int d^2r\,
	(\psi')^\dagger
	\left[
	\frac{(\bm{m}+\hat{z})\times\partial_i\bm{m}}
	{2(1+m_z)}
	\right]\cdot\bm{\sigma}\,\partial_i\psi'.
\end{align}
Expressing the magnetization in terms of the polar and azimuthal angles, we obtain
\begin{align}
	U_1^\dagger\partial_i U_1
	& =\frac{i}{2}\Big[-\sigma^x(\sin\phi\,\partial_i\theta	+m_x\partial_i\phi) +\sigma^z(1-m_z)\partial_i\phi\nonumber\\&+\sigma^y(\cos\phi\,\partial_i\theta-m_y\partial_i\phi)\Big].
	\label{u1expression1}
\end{align}
Substituting this expression into the  energy and using the definition of $j_{\mathrm{loc},i}^{a}$, we obtain $	E_{\mathrm{stt}}^{(U_1)}=\int d^2r	\mathcal{E}_{\mathrm{stt}}^{(U_1)}$, where the  local  energy density is  given by
%\begin{widetext}
\begin{align}
	\mathcal{E}_{\mathrm{stt}}^{(U_1)}
	=&-\Big[
j_{\mathrm{loc},i}^{x}
	(\sin\phi\,\partial_i\theta
	+\sin\theta\cos\phi\,\partial_i\phi) \nonumber\\& \quad-j_{\mathrm{loc},i}^{y}
	(\cos\phi\,\partial_i\theta
	-\sin\theta\sin\phi\,\partial_i\phi) \nonumber\\& \quad-j_{\mathrm{loc},i}^{z}(1-\cos\theta)\partial_i\phi
	\Big].
	\label{appendix:energy_density_u1}
\end{align}
	
%\end{widetext}
\subsection{Spin-flux skyrmion ($U_2$)}

Similarly, for the spin-flux skyrmion, the  energy is given by
\begin{align}
	E_{\mathrm{stt}}^{(U_2)}
	=-\frac{\hbar^2}{\mu}\int d^2r\,
	(\psi')^\dagger(U_2^\dagger\partial_i U_2)
	\partial_i\psi'.
\end{align}
Using the transformation matrix $U_2$, we obtain
\begin{align}
	U_2^\dagger\partial_i U_2
	&=i\left[
	\frac{(\bm{m}+\hat{z})\times\partial_i\bm{m}}
	{2(1+m_z)}
	\right]\cdot U_c\bm{\sigma}U_c^\dagger
	-\frac{i\sigma^z}{2}\partial_i\phi\nonumber\\
	&=-\frac{i}{2}\Big[
	(\cos\theta\,\sigma^z-\sin\theta\,\sigma^x)
	\partial_i\phi+\sigma^y\partial_i\theta
	\Big].
	\label{u2expression1}
\end{align}
Substituting this expression into the interaction energy, we obtain 
$	E_{\mathrm{stt}}^{(U_2)}
	=\int d^2r	\mathcal{E}_{\mathrm{stt}}^{(U_2)}$,  with the  local interaction energy density taking the form  
\begin{align}
	\mathcal{E}_{\mathrm{stt}}^{(U_2)}
	=	&(j_{\mathrm{loc},i}^{z}\cos\theta
	-j_{\mathrm{loc},i}^{x}\sin\theta)
	\partial_i\phi+j_{\mathrm{loc},i}^{y}\partial_i\theta.
	\label{appendix:energy_density_u2}
\end{align}

The interaction energy densities in Eqs.~\eqref{appendix:energy_density_u1} and \eqref{appendix:energy_density_u2} provide the starting point for deriving the effective magnetic fields and the corresponding spin-transfer torques in the following subsection.

\subsection{Effective Field and Torque}
\label{appendix:variational_formulation}

Following the standard Landau-Lifshitz approach, the effective magnetic field acting on a spatially varying magnetization is obtained from the negative functional derivative of the energy with respect to the local magnetization~\cite{Brown1963,Abert2019,Rohart2013},
\begin{equation}
	\mathbf{h}_{\mathrm{stt}}(\mathbf{r})
	=-\frac{\delta E_{\mathrm{stt}}}
	{\delta\bm{m}(\mathbf{r})}.
\end{equation}
In our system, the local orientation of the magnetization is described by the polar and azimuthal angles $\theta(\mathbf{r})$ and $\phi(\mathbf{r})$. The interaction energy is expressed as a functional of these angular fields and their spatial gradients,
\begin{equation}
	E_{\mathrm{stt}}[\theta,\phi]
	=\int_{\Omega}d^2r\,
	\mathcal{E}_{\mathrm{stt}}
	(\theta,\phi,\partial_i\theta,\partial_i\phi).
\end{equation}
Here, $\Omega$ denotes the two-dimensional spatial domain of the magnetic system, and $\partial_i\equiv\partial/\partial r_i$ with $i\in\{x,y\}$. Using the standard calculus of variations~\cite{Gelfand1963}, the first-order variation of the interaction energy under infinitesimal variations of the angular fields is given by
\begin{align}
	\delta E_{\mathrm{stt}}
	=\int_{\Omega}d^2r\sum_{q=\theta,\phi}
	\left[
	\frac{\partial\mathcal{E}_{\mathrm{stt}}}{\partial q}\delta q
	+\frac{\partial\mathcal{E}_{\mathrm{stt}}}
	{\partial(\partial_iq)}
	\partial_i(\delta q)
	\right].
\end{align}
Integrating the second term by parts over the spatial domain $\Omega$, we obtain
\begin{align}
	&\int_{\Omega}d^2r\,
	\frac{\partial\mathcal{E}_{\mathrm{stt}}}
	{\partial(\partial_iq)}
	\partial_i(\delta q)\nonumber\\
	&=\oint_{\partial\Omega}dl\,n_i
	\frac{\partial\mathcal{E}_{\mathrm{stt}}}
	{\partial(\partial_iq)}\delta q
	-\int_{\Omega}d^2r\,
	\partial_i\left(
	\frac{\partial\mathcal{E}_{\mathrm{stt}}}
	{\partial(\partial_iq)}
	\right)\delta q,
\end{align}
where $\partial\Omega$ denotes the spatial boundary of the magnetic system, $dl$ is the line element along the boundary, and $n_i$ is the $i$th component of the outward unit normal. The boundary integral follows from the two-dimensional divergence theorem~\cite{Gelfand1963}.  By choosing the region $\Omega$ sufficiently large so that the boundary $\partial\Omega$ is very  far from the core of the skyrmion, the surface integral vanishes. Using the definition of the functional derivative,
\begin{align}
	\delta E_{\mathrm{stt}}
	=\int_{\Omega}d^2r\sum_{q=\theta,\phi}
	\frac{\delta E_{\mathrm{stt}}}{\delta q}\delta q,
\end{align}
we obtain
\begin{align}
	\frac{\delta E_{\mathrm{stt}}}{\delta q}
	=\frac{\partial\mathcal{E}_{\mathrm{stt}}}{\partial q}
	-\partial_i\left(
	\frac{\partial\mathcal{E}_{\mathrm{stt}}}
	{\partial(\partial_iq)}
	\right),
	\qquad q\in\{\theta,\phi\}.
	\label{eq:EL_stt}
\end{align}
To express the effective field in terms of these functional derivatives, we consider an infinitesimal variation of the unit magnetization vector,
$\delta\bm{m}
=\hat{e}_{\theta}\delta\theta
+\sin\theta\,\hat{e}_{\phi}\delta\phi.$
The corresponding variation of the interaction energy is
\begin{align}
	\delta E_{\mathrm{stt}}
	&=-\int_{\Omega}d^2r\,
	\mathbf{h}_{\mathrm{stt}}\cdot\delta\bm{m}
	\nonumber\\
	&=\int_{\Omega}d^2r\left[
	\frac{\delta E_{\mathrm{stt}}}{\delta\theta}\delta\theta
	+\frac{\delta E_{\mathrm{stt}}}{\delta\phi}\delta\phi
	\right].
\end{align}
Comparing the coefficients of $\delta\theta$ and $\delta\phi$, we obtain the transverse component of the effective magnetic field,
\begin{align}
	\mathbf{h}_{\mathrm{stt}}
	=-\left[
	\frac{\delta E_{\mathrm{stt}}}{\delta\theta}
	\hat{e}_{\theta}
	+\frac{1}{\sin\theta}
	\frac{\delta E_{\mathrm{stt}}}{\delta\phi}
	\hat{e}_{\phi}
	\right].
	\label{eq:stt_effective_field_general}
\end{align}
Since only the field components perpendicular to $\bm{m}$ contribute to the torque, the corresponding spin-transfer torque is given by
\begin{align}
	\bm{\tau}_{\mathrm{stt}}
	&=-\frac{\gamma}{M_{\mathrm{s}}}
	\bm{m}\times\mathbf{h}_{\mathrm{stt}}\nonumber\\
	&=\frac{\gamma}{M_{\mathrm{s}}}
	\left[
	\frac{\delta E_{\mathrm{stt}}}{\delta\theta}
	\hat{e}_{\phi}
	-\frac{1}{\sin\theta}
	\frac{\delta E_{\mathrm{stt}}}{\delta\phi}
	\hat{e}_{\theta}
	\right].
	\label{eq:stt_torque_general}
\end{align}
We now evaluate the effective magnetic fields and the corresponding spin-transfer torques for the conventional and spin-flux skyrmions using their respective interaction energy densities given in Eqs.~\eqref{appendix:energy_density_u1} and \eqref{appendix:energy_density_u2}.

%================================================================%
\subsubsection{Conventional Skyrmion ($U_1$)}

We first apply the variational procedure described above to the conventional skyrmion. The local interaction energy density obtained in Eq.~\eqref{appendix:energy_density_u1} is

\begin{align}
	\mathcal{E}_{\mathrm{stt}}^{(U_1)}
=&-\Big[
j_{\mathrm{loc},i}^{x}
(\sin\phi\,\partial_i\theta
+\sin\theta\cos\phi\,\partial_i\phi)\nonumber\\& \quad-j_{\mathrm{loc},i}^{y}
(\cos\phi\,\partial_i\theta
-\sin\theta\sin\phi\,\partial_i\phi) \nonumber\\& \quad-j_{\mathrm{loc},i}^{z}(1-\cos\theta)\partial_i\phi
\Big]
	\label{appendix:e_stt_u1}
\end{align}
%\end{widetext}
We evaluate the partial derivatives of the energy density with respect to the angular variables and their spatial gradients. Treating $j^{a}_{\mathrm{loc},i}$ as fixed during the variation, we obtain
\begin{widetext}
\begin{align}
	\frac{\partial\mathcal{E}_{\mathrm{stt}}^{(U_1)}}{\partial\theta}
	&=-\Big[
	(j^{x}_{\mathrm{loc},i}\cos\phi
	+j^{y}_{\mathrm{loc},i}\sin\phi)\cos\theta
	-j^{z}_{\mathrm{loc},i}\sin\theta
	\Big]\partial_i\phi,
	\\
	\frac{\partial\mathcal{E}_{\mathrm{stt}}^{(U_1)}}{\partial\phi}
	&=-\Big[
	j^{x}_{\mathrm{loc},i}
	(\cos\phi\,\partial_i\theta
	-\sin\theta\sin\phi\,\partial_i\phi)+
	j^{y}_{\mathrm{loc},i}
	(\sin\phi\,\partial_i\theta
	+\sin\theta\cos\phi\,\partial_i\phi)
	\Big],
	\\
	\frac{\partial\mathcal{E}_{\mathrm{stt}}^{(U_1)}}
	{\partial(\partial_i\theta)}
	&=-
	\left[
	j^{x}_{\mathrm{loc},i}\sin\phi
	-j^{y}_{\mathrm{loc},i}\cos\phi
	\right],
	\\
	\frac{\partial\mathcal{E}_{\mathrm{stt}}^{(U_1)}}
	{\partial(\partial_i\phi)}
	&=-\Big[
	j^{x}_{\mathrm{loc},i}\sin\theta\cos\phi
	+j^{y}_{\mathrm{loc},i}\sin\theta\sin\phi-
	j^{z}_{\mathrm{loc},i}(1-\cos\theta)
	\Big].
\end{align}
%\end{widetext}
Assuming a uniform, steady-state spin current ($\partial_i j^{a}_{\mathrm{loc},i}=0$) and substituting the  above expressions into Eq.~\eqref{eq:EL_stt}, we obtain  the functional derivatives
%\begin{widetext}
\begin{align}
	\frac{\delta E_{\mathrm{stt}}^{(U_1)}}{\delta\theta}
	&=-\Big[
	(j^{x}_{\mathrm{loc},i}\cos\phi
	+j^{y}_{\mathrm{loc},i}\sin\phi)
	(\cos\theta-1)-
	j^{z}_{\mathrm{loc},i}\sin\theta
	\Big]\partial_i\phi,
	\\
	\frac{\delta E_{\mathrm{stt}}^{(U_1)}}{\delta\phi}
	&=-\Big[
	(j^{x}_{\mathrm{loc},i}\cos\phi
	+j^{y}_{\mathrm{loc},i}\sin\phi)
	(1-\cos\theta)+
	j^{z}_{\mathrm{loc},i}\sin\theta
	\Big]\partial_i\theta.
\end{align}
\end{widetext}
The transverse component of the effective current-induced magnetic field is obtained using Eq.~\eqref{eq:stt_effective_field_general},
\begin{align}
	\mathbf{h}_{\mathrm{stt}}^{(U_1)}
	=-\left[
	\frac{\delta E_{\mathrm{stt}}^{(U_1)}}{\delta\theta}
	\hat{e}_{\theta}
	+\frac{1}{\sin\theta}
	\frac{\delta E_{\mathrm{stt}}^{(U_1)}}{\delta\phi}
	\hat{e}_{\phi}
	\right].
\end{align}
Using the identity $
	\bm{m}\times\partial_i\bm{m}
	=-\sin\theta\,\partial_i\phi\,\hat{e}_{\theta}
	+\partial_i\theta\,\hat{e}_{\phi},
$ together with
$\frac{1-\cos\theta}{\sin\theta}
	=\frac{\sin\theta}{1+\cos\theta}$, the effective field can be expressed in terms of the Cartesian components of the magnetization as
\begin{equation}
	\mathbf{h}_{\mathrm{stt}}^{(U_1)}
	=
	\left[
	\frac{j^{x}_{\mathrm{loc},i}m_x
		+j^{y}_{\mathrm{loc},i}m_y}{1+m_z}
	+j^{z}_{\mathrm{loc},i}
	\right]
	(\bm{m}\times\partial_i\bm{m}).
	\label{appendix:field_stt_u1}
\end{equation}
The corresponding spin-transfer torque  $\bm{\tau}_{\mathrm{stt}}^{(U_1)}=-\frac{\gamma}{M_s}\bm{m}\times\mathbf{h}_{\mathrm{stt}}^{(U_1)}$ can be simplified using the identities 
$\bm{m}\cdot\bm{m}=1$ and $\bm{m}\cdot\partial_i\bm{m}=0$,  which imply that $\bm{m}\times(\bm{m}\times\partial_i\bm{m})=-\partial_i\bm{m}$. Thus, the spin-transfer torque for the conventional skyrmion takes the form
\begin{align}
		\bm{\tau}_{\mathrm{stt}}^{(U_1)}
		=\frac{\gamma}{M_s}
		\left[
		\frac{j^{x}_{\mathrm{loc},i}m_x
			+j^{y}_{\mathrm{loc},i}m_y}{1+m_z}
		+j^{z}_{\mathrm{loc},i}
		\right]\partial_i\bm{m}.
	\label{appendix:torque_stt_u1}
\end{align}

%================================================================%
\subsubsection{Spin-Flux Skyrmion ($U_2$)}

For the spin-flux skyrmion, the local interaction energy density obtained in Eq.~\eqref{appendix:energy_density_u2} is
\begin{align}
	\mathcal{E}_{\mathrm{stt}}^{(U_2)}
	=-\Big[
	&(j^{z}_{\mathrm{loc},i}\cos\theta
	-j^{x}_{\mathrm{loc},i}\sin\theta)\partial_i\phi+j^{y}_{\mathrm{loc},i}\partial_i\theta
	\Big].
	\label{appendix:e_stt_u2}
\end{align}
Following the same variational procedure as for the conventional skyrmion, we evaluate the partial derivatives of the energy density with respect to the angular variables and their spatial gradients. Treating $j^{a}_{\mathrm{loc},i}$ as fixed during the variation, we obtain
\begin{align}
	\frac{\partial\mathcal{E}_{\mathrm{stt}}^{(U_2)}}
	{\partial\theta}
	&=
	\left[
	j^{z}_{\mathrm{loc},i}\sin\theta
	+j^{x}_{\mathrm{loc},i}\cos\theta
	\right]\partial_i\phi,
	\\
	\frac{\partial\mathcal{E}_{\mathrm{stt}}^{(U_2)}}
	{\partial\phi}
	&=0,
	\\
	\frac{\partial\mathcal{E}_{\mathrm{stt}}^{(U_2)}}
	{\partial(\partial_i\theta)}
	&=-j^{y}_{\mathrm{loc},i},
	\\
	\frac{\partial\mathcal{E}_{\mathrm{stt}}^{(U_2)}}
	{\partial(\partial_i\phi)}
	&=-
	\left[
	j^{z}_{\mathrm{loc},i}\cos\theta
	-j^{x}_{\mathrm{loc},i}\sin\theta
	\right].
\end{align}
 For a uniform, steady-state, applied spin current $\partial_i j^{a}_{\mathrm{loc},i}=0$. Substituting the above expressions into Eq.~\eqref{eq:EL_stt}, we obtain the functional derivatives
\begin{align}
	\frac{\delta E_{\mathrm{stt}}^{(U_2)}}{\delta\theta}
	&=
	\left(
	j^{z}_{\mathrm{loc},i}\sin\theta
	+j^{x}_{\mathrm{loc},i}\cos\theta
	\right)\partial_i\phi,
	\\
	\frac{\delta E_{\mathrm{stt}}^{(U_2)}}{\delta\phi}
	&=-
	\left(
	j^{z}_{\mathrm{loc},i}\sin\theta
	+j^{x}_{\mathrm{loc},i}\cos\theta
	\right)\partial_i\theta.
\end{align}
Substituting these functional derivatives into Eq.~\eqref{eq:stt_effective_field_general}, the transverse component of the effective current-induced magnetic field becomes
\begin{align}
	\mathbf{h}_{\mathrm{stt}}^{(U_2)}
	&=
	\left(
	j^{z}_{\mathrm{loc},i}\sin\theta
	+j^{x}_{\mathrm{loc},i}\cos\theta
	\right)
	(
	-\partial_i\phi\,\hat{e}_{\theta}
	+\frac{1}{\sin\theta}\partial_i\theta\,\hat{e}_{\phi}
	).
\end{align}
Again using the identity $	\bm{m}\times\partial_i\bm{m}
	=-\sin\theta\,\partial_i\phi\,\hat{e}_{\theta}
	+\partial_i\theta\,\hat{e}_{\phi},$ the effective field reduces to
\begin{align}
	\mathbf{h}_{\mathrm{stt}}^{(U_2)}
	=
	\left(
	j^{z}_{\mathrm{loc},i}
	+j^{x}_{\mathrm{loc},i}\cot\theta
	\right)
	(\bm{m}\times\partial_i\bm{m}).
	\label{appendix:field_stt_u2}
\end{align}
The corresponding spin-transfer torque is given by
\begin{align}
	\bm{\tau}_{\mathrm{stt}}^{(U_2)}
	&=-\frac{\gamma}{M_s}
	\bm{m}\times\mathbf{h}_{\mathrm{stt}}^{(U_2)}
	\nonumber\\&
	=\frac{\gamma}{M_s}
	\left(
	j^{z}_{\mathrm{loc},i}
	+j^{x}_{\mathrm{loc},i}\cot\theta
	\right)\partial_i\bm{m}.
	\label{appendix:torque_stt_u2}
\end{align}

\subsection{Interaction Energies and Spin-Transfer Torques in the Laboratory Frame}
Having derived the interaction energies and spin-transfer torques  in the local spin frame, we now express these quantities in terms  of the laboratory-frame spin current density. The spin current  densities in the two frames are related by $	j_{\mathrm{loc},i}^{a}	=R^{a\alpha}j_{\mathrm{lab},i}^{\alpha},$ where the rotation matrix $R^{a\alpha}$ is explicitly evaluated  in  Appendix~\ref{appendix_rotationmatrix}. Substituting this relation into  Eqs.~\eqref{appendix:e_stt_u1} and \eqref{appendix:e_stt_u2}, we obtain 
%\begin{widetext}
\begin{align}
	E_{\mathrm{stt}}^{(U_1)}
	&=-\int d^2r\,\Big[
	(R^{x\alpha}\sin\phi
	-R^{y\alpha}\cos\phi)\partial_i\theta+(
	R^{x\alpha}m_x
\nonumber\\&\quad +R^{y\alpha}m_y
	-R^{z\alpha}(1-m_z)
	)\partial_i\phi
	\Big]j_{\mathrm{lab},i}^{\alpha},
	\\
	E_{\mathrm{stt}}^{(U_2)}
	&=-\int d^2r\,\Big[
	(R^{z\alpha}\cos\theta
	-R^{x\alpha}\sin\theta)\partial_i\phi
\nonumber\\&\qquad+R^{y\alpha}\partial_i\theta
	\Big]j_{\mathrm{lab},i}^{\alpha}.
\end{align}
%\end{widetext}
Applying the same transformation  to   Eqs.~\eqref{appendix:torque_stt_u1} and \eqref{appendix:torque_stt_u2}, the corresponding  spin-transfer torques take the form 
\begin{align}
	\bm{\tau}_{\mathrm{stt}}^{(U_1)}
	&=\frac{\gamma}{M_s}
	\left[
	R^{z\alpha}
	+\left(
	R^{x\alpha}\cos\phi
	+R^{y\alpha}\sin\phi
	\right)\tan\frac{\theta}{2}
	\right]	\nonumber\\&\qquad
	\times\left(\bm{j}_{\mathrm{lab}}^{\alpha}
	\cdot\bm{\nabla}\right)\bm{m},
	\label{eq:torque_u1}\\
	\bm{\tau}_{\mathrm{stt}}^{(U_2)}
	&=\frac{\gamma}{M_s}
	\left[
	R^{z\alpha}
	+R^{x\alpha}\cot\theta
	\right]
	(\bm{j}_{\mathrm{lab}}^{\alpha}
	\cdot\bm{\nabla})\bm{m}.
	\label{eq:torque_u2}
\end{align}
%\end{widetext}
Here, $\bm{j}_{\mathrm{lab}}^{\alpha}$ denotes the spatial spin current density vector with spin-polarization component $\alpha$ in the laboratory frame, and summation over the repeated indices is implied.

\section{Explicit Calculation of the Rotation Matrix}
\label{appendix_rotationmatrix}

The rotation matrix $R$ relating the spin components in the local and laboratory frames is defined through the relation
$
	U\sigma^a U^\dagger=R^{a\alpha}\sigma^\alpha.
$
Using the orthogonality relation of the Pauli matrices, $\mathrm{Tr}(\sigma^\alpha\sigma^\beta)=2\delta^{\alpha\beta}$, the matrix elements are obtained as $	R^{a\alpha}=\frac{1}{2}\mathrm{Tr}\left[\sigma^\alpha U\sigma^a U^\dagger\right].$ Using the explicit forms of the unitary matrices $U_1$ and $U_2$, we calculate the corresponding rotation matrix elements for the conventional and spin-flux skyrmions, respectively.

\subsection{Rotation Matrix Components for $U_1$}
For the conventional skyrmion transformation matrix $U_1 = \cos\frac{\theta}{2} - i \sin\frac{\theta}{2} \left( \sigma^x \cos\phi + \sigma^y \sin\phi \right)$, the elements of the orthogonal rotation matrix  are given by:
%	R^{xx} &= (1-\cos\theta)\cos^2\phi-1 -\cos^2\frac{\theta}{2}+ \sin^2\frac{\theta}{2}\cos2\phi
%R^{yy} &= -\cos^2\frac{\theta}{2} - \sin^2\frac{\theta}{2}\cos2\phi
\begin{widetext}
\begin{align}
	R^{xx} &= (1-\cos\theta)\cos^2\phi-1, & 
	R^{xy} &= \sin^2\frac{\theta}{2}\sin2\phi, & 
	R^{xz} &= \sin\theta \cos\phi, \nonumber \\[1pt]
	R^{yx} &= \sin^2\frac{\theta}{2}\sin2\phi, & 
	R^{yy} &= (1-\cos\theta)\sin^2\phi-1, & 
	R^{yz} &= \sin\theta \sin\phi, \nonumber \\[1pt]
	R^{zx} &= \sin\theta \cos\phi, & 
	R^{zy} &= \sin\theta \sin\phi, & 
	R^{zz} &= \cos\theta.
\end{align}
\end{widetext}

\subsection{Rotation Matrix Components for $U_2$}
For the factorized spin-flux skyrmion transformation sequence $U_2 = \exp\left(-i\sigma^z\phi/2\right) \exp\left(-i\sigma^y\theta/2\right)$, the resulting rotation matrix elements  reduce to:
\begin{align}
	R^{xx} &= \cos\theta \cos\phi, & 
	R^{xy} &= -\sin\phi, & 
	R^{xz} &= \sin\theta \cos\phi, \nonumber \\[3pt]
	R^{yx} &= \cos\theta \sin\phi, & 
	R^{yy} &= \cos\phi, & 
	R^{yz} &= \sin\theta \sin\phi, \nonumber \\[3pt]
	R^{zx} &= -\sin\theta, & 
	R^{zy} &= 0, & 
	R^{zz} &= \cos\theta.
\end{align}

\section{Effective field and magnetic torque from micromagnetic energy}\label{appendix:tau0}

The intrinsic magnetic energy of a two-dimensional   N\'eel-type skyrmion includes contributions from the exchange interaction, Dzyaloshinskii--Moriya interaction (DMI), external magnetic field, and magnetic anisotropy~\cite{sandip2019,Hubert1994}:

\begin{align}\label{eq:magnetic_energy}
	E_{\mathrm{mag}}& =\int d^2r\Big[
	\frac{J_{ex}}{2}(\nabla\bm{m})^2
	+\frac{D}{2}\left[
	(\bm{m}\cdot\bm{\nabla})m_z
	-m_z(\bm{\nabla}\cdot\bm{m})
	\right]
	\nonumber\\& \quad+B_{\mathrm{ex}}(1-m_z)
	+K_u(1-m_z^2)
	\Big].
\end{align}
Here, $J_{ex}$ is the exchange stiffness ($\mathrm{J}$), $D$ is the interfacial DMI constant ($\mathrm{J/m}$), $B_{\mathrm{ex}}=M_sB_{\mathrm{ext}}$ is the Zeeman energy coefficient ($\mathrm{J/m^2}$) associated with the external magnetic field $B_{\mathrm{ext}}$, and $K_u$ is the uniaxial magnetic anisotropy constant ($\mathrm{J/m^2}$), with $K_u>0$ corresponding to easy-axis anisotropy and $K_u<0$ to easy-plane anisotropy. To obtain the intrinsic effective field, we evaluate the functional derivative of $E_{\mathrm{mag}}$ with respect to the magnetization field $\bm{m}$. Denoting the integrand in Eq.~\eqref{eq:magnetic_energy} by $\mathcal{E}_{\mathrm{mag}}$ and assuming that the boundary contributions vanish, we obtain
\begin{align}
	\frac{\delta E_{\mathrm{mag}}}{\delta\bm{m}}
	=\frac{\partial\mathcal{E}_{\mathrm{mag}}}{\partial\bm{m}}
	-\partial_i\left[
	\frac{\partial\mathcal{E}_{\mathrm{mag}}}
	{\partial(\partial_i\bm{m})}
	\right],
\end{align}
where the repeated spatial index $i\in\{x,y\}$ is summed over. The functional derivatives of the individual energy contributions are obtained as follows. The exchange contribution yields
\begin{align}
	\frac{\delta}{\delta\bm{m}}
	\int d^2r\,\frac{J_{ex}}{2}(\nabla\bm{m})^2
	=-J_{ex}\nabla^2\bm{m}.
\end{align}

The Zeeman contribution gives
\begin{align}
	\frac{\delta}{\delta\bm{m}}
	\int d^2r\,B_{\mathrm{ex}}(1-m_z)
	=-B_{\mathrm{ex}}\hat{\bm{z}}.
\end{align}

The magnetic anisotropy contribution is
\begin{align}
	\frac{\delta}{\delta\bm{m}}
	\int d^2r\,K_u(1-m_z^2)
	=-2K_um_z\hat{\bm{z}}.
\end{align}

The functional derivative of the DMI energy is
\begin{align}
	\frac{\delta }{\delta\bm{m}} \frac{D}{2}\left[
	(\bm{m}\cdot\bm{\nabla})m_z
	-m_z(\bm{\nabla}\cdot\bm{m})
	\right]
	\nonumber\\ =D
	\begin{pmatrix}
		\partial_xm_z\\
		\partial_ym_z\\
		-\partial_xm_x-\partial_ym_y
	\end{pmatrix},\nonumber \\
	=D\left[
	\bm{\nabla}m_z
	-\hat{\bm{z}}(\bm{\nabla}\cdot\bm{m})
	\right].
\end{align}

Combining these contributions, the intrinsic effective magnetic field is given by
\begin{align}
	\bm{h}_0
	&=-\frac{\delta E_{\mathrm{mag}}}{\delta\bm{m}}\nonumber\\
	&=J_{ex}\nabla^2\bm{m}
	+D\left[
	\hat{\bm{z}}(\bm{\nabla}\cdot\bm{m})
	-\bm{\nabla}m_z
	\right]+B_{\mathrm{ex}}\hat{\bm{z}}
	 \nonumber \\ & \quad+2K_um_z\hat{\bm{z}}.\label{appendix:h0}
\end{align}
The corresponding intrinsic magnetic torque acting on the magnetization texture is
\begin{align}\label{tau0}
	\bm{\tau}_0=-\frac{\gamma}{M_s}\bm{m}\times\bm{h}_0,
\end{align}
where $\bm{h}_0$ and $\bm{\tau}_0$ have units of $\mathrm{J/m^2}$ and $\mathrm{s^{-1}}$, respectively.

\section{Explicit Derivation of Scalar Components of STT}\label{appendix:s_components}

In this section, we derive the explicit form of the spin-transfer torque (STT) for a spin current flowing along the $x$-direction. Using the explicit expressions for the STT given in Eqs.~\eqref{eq:torque_u1} and \eqref{eq:torque_u2}, together with the rotation matrix $R$ defined in the previous section, the STTs for the $U_1$ and $U_2$ skyrmions are given by
\begin{align}
	\bm{\tau}_{\text{stt}}^{(U_1)} 
	&= \frac{\gamma}{M_s} \left[ R^{z\alpha} + R^{x\alpha} \tan\frac{\theta}{2}\cos\phi + R^{y\alpha} \tan\frac{\theta}{2}\sin\phi \right] \nonumber \\& \qquad \times j_{\text{lab},x}^\alpha \partial_x\bm{m}, \\
	\bm{\tau}_{\text{stt}}^{(U_2)} 
	&= \frac{\gamma}{M_s} \Big[ R^{z\alpha} + R^{x\alpha} \cot\theta \Big] j_{\text{lab},x}^\alpha \partial_x\bm{m}.
\end{align}
The three orthogonal unit vectors in spherical coordinates are
\begin{align}
	\hat{\mathbf{e}}_\phi &= \{-\sin\phi, \cos\phi, 0\}, \nonumber\\
	\hat{\mathbf{e}}_\theta &= \{\cos\theta\cos\phi, \cos\theta\sin\phi, -\sin\theta\}, \nonumber\\
	\bm{m} &= \{\sin\theta\cos\phi, \sin\theta\sin\phi, \cos\theta\}.
\end{align}
The spatial derivative of the magnetization along the $x$-direction is given by
\begin{equation}
	\partial_x \bm{m} = \theta_r\cos\phi\,\hat{\mathbf{e}}_\theta - \frac{\sin\theta}{r}\sin\phi\,\hat{\mathbf{e}}_\phi,
\end{equation}
where $\theta_r \equiv \partial_r \theta$. Substituting this derivative into the torque expressions yields the general decomposition of the STT:
\begin{equation}
	\bm{\tau}_{\text{stt}}^{(U_k)} = \sum_{\alpha=x,y,z} \frac{\gamma j_{\text{lab},x}^\alpha}{M_s} \left[ S_{k,\theta}^\alpha \hat{\mathbf{e}}_\theta + S_{k,\phi}^\alpha \hat{\mathbf{e}}_\phi \right],
\end{equation}
where $k \in \{1, 2\}$. Below, we derive the explicit forms of the scalar components $S_{k,\theta}^\alpha$ and $S_{k,\phi}^\alpha$.

\subsubsection{Spin Polarization Along the $z$-Axis}
We first consider the configuration where  the spin polarization axis is aligned parallel to the $z$-axis ($\alpha = z$).

%\begin{widetext}	
For the  conventional $U_1$ skyrmion, the torque simplifies to
\begin{align}
	\bm{\tau}_{\text{stt}}^{(U_1)} 
	&= \frac{\gamma j_{\text{lab},x}^z}{M_s} \left[ R^{zz} + R^{xz} \tan\frac{\theta}{2}\cos\phi + R^{yz} \tan\frac{\theta}{2}\sin\phi \right]\nonumber \\
	&\qquad\quad \times\left[\theta_r\cos\phi\,\hat{\mathbf{e}}_\theta - \frac{\sin\theta}{r}\sin\phi\,\hat{\mathbf{e}}_\phi\right] \nonumber \\
	&= \frac{\gamma j_{\text{lab},x}^z}{M_s} \left[\theta_r\cos\phi\,\hat{\mathbf{e}}_\theta - \frac{\sin\theta}{r}\sin\phi\,\hat{\mathbf{e}}_\phi\right]. \label{eq:tau_u1_z_comp}
\end{align}
Similarly, for the spin-flux $U_2$ skyrmion, we obtain
\begin{align}
	\bm{\tau}_{\text{stt}}^{(U_2)} 
	&= \frac{\gamma j_{\text{lab},x}^z}{M_s} \Big[ R^{zz} + R^{xz} \cot\theta \Big]\nonumber \\
	&\quad \times \Big[\theta_r\cos\phi\,\hat{\mathbf{e}}_\theta - \frac{\sin\theta}{r}\sin\phi\,\hat{\mathbf{e}}_\phi\Big] \nonumber \\
	&= \frac{\gamma j_{\text{lab},x}^z}{M_s} \cos\theta(1+\cos\phi) \nonumber \\
	&\quad \times\Big[\theta_r\cos\phi\,\hat{\mathbf{e}}_\theta  - \frac{\sin\theta}{r}\sin\phi\,\hat{\mathbf{e}}_\phi\Big]. \label{eq:tau_u2_z_comp}
\end{align}
Substituting the explicit skyrmion profile given by the standard ansatz $\theta(r) = 2\tan^{-1}(r/\rho)$ and $\phi = \zeta$ into Eqs.~\eqref{eq:tau_u1_z_comp} and \eqref{eq:tau_u2_z_comp} yields the spatial forms of the torques:
\begin{align}
	\bm{\tau}_{\text{stt}}^{(U_1)} &= \frac{\gamma j_{\text{lab},x}^z}{M_s} \left[\frac{2\rho \cos\zeta}{r^2+\rho^2}\,\hat{\mathbf{e}}_\theta - \frac{2\rho \sin\zeta}{r^2+\rho^2}  \,\hat{\mathbf{e}}_\phi\right], \\
	\bm{\tau}_{\text{stt}}^{(U_2)} &= \frac{\gamma j_{\text{lab},x}^z}{M_s} \Big[2 \rho\frac{\rho^2-r^2}{(r^2+\rho^2)^2}\cos\zeta(1+\cos\zeta)\,\hat{\mathbf{e}}_\theta  \nonumber \\
	&-2 \rho\frac{\rho^2-r^2}{(r^2+\rho^2)^2}\sin\zeta(1+\cos\zeta)\,\hat{\mathbf{e}}_\phi\Big].
\end{align}
The resulting scalar torque components $ S_{k,\theta}^x$ and $ S_{k,\phi}^x$ for the  conventional $U_1$ and  spin-flux $U_2$ skyrmions are
\begin{align}
	S_{1,\theta}^z &= \frac{2\rho \cos\zeta}{r^2+\rho^2},\quad
	S_{1,\phi}^z  = -\frac{2\rho \sin\zeta}{r^2+\rho^2},\\[1pt] 
	S_{2,\theta}^z &= 2 \rho\frac{\rho^2-r^2}{(r^2+\rho^2)^2}\cos\zeta(1+\cos\zeta), \nonumber \\ 
	S_{2,\phi}^z &= - 2 \rho\frac{\rho^2-r^2}{(r^2+\rho^2)^2}\sin\zeta(1+\cos\zeta).
\end{align}
%\end{widetext}

\subsubsection{Spin Polarization Along the $x$-Axis}
We next consider the configuration where  the spin polarization axis is aligned parallel to the $x$-axis ($\alpha = x$).

%\begin{widetext}
For the  conventional $U_1$ skyrmion, the torque simplifies to
\begin{align}
	\bm{\tau}_{\text{stt}}^{(U_1)} 
	&= \frac{\gamma j_{\text{lab},x}^x}{M_s} \left[ R^{zx} + \tan\frac{\theta}{2}(R^{xx} \cos\phi + R^{yx} \sin\phi) \right]\nonumber \\
	&\qquad \qquad\times\left[\theta_r\cos\phi\,\hat{\mathbf{e}}_\theta - \frac{\sin\theta}{r}\sin\phi\,\hat{\mathbf{e}}_\phi\right] \nonumber \\
%	&= \frac{\gamma j_{\text{lab},x}^x}{M_s} \tan\frac{\theta}{2} \left[\theta_r\cos^2\phi\,\hat{\mathbf{e}}_\theta - \frac{\sin\theta}{r}\sin\phi\cos\phi\,\hat{\mathbf{e}}_\phi\right] \nonumber \\
	&= \frac{\gamma j_{\text{lab},x}^x}{M_s} \Big[\theta_r \tan\frac{\theta}{2} \cos^2\phi\,\hat{\mathbf{e}}_\theta \nonumber \\
	&\qquad\qquad -\frac{1-\cos\theta}{r} \sin\phi\cos\phi\,\hat{\mathbf{e}}_\phi\Big]. \label{eq:tau_u1_x_comp}
\end{align}

Similarly, for the spin-flux $U_2$ skyrmion, we obtain
\begin{align}
	\bm{\tau}_{\text{stt}}^{(U_2)} 
	&= \frac{\gamma j_{\text{lab},x}^x}{M_s} \Big[ R^{zx} + R^{xx} \cot\theta \Big]\nonumber \\
	&\qquad\quad \times\Big[\theta_r\cos\phi\,\hat{\mathbf{e}}_\theta - \frac{\sin\theta}{r}\sin\phi\,\hat{\mathbf{e}}_\phi\Big] \nonumber \\
	&= \frac{\gamma j_{\text{lab},x}^x}{M_s} \frac{\cos^2\theta\cos\phi-\sin^2\theta}{\sin\theta} \nonumber \\
	&\qquad \quad\times\Big[\theta_r\cos\phi\,\hat{\mathbf{e}}_\theta  - \frac{\sin\theta}{r}\sin\phi\,\hat{\mathbf{e}}_\phi\Big].  \label{eq:tau_u2_x_comp}
\end{align}
Substituting the explicit skyrmion profile given by the standard ansatz $\theta(r) = 2\tan^{-1}(r/\rho)$ and $\phi = \zeta$ into Eqs.~\eqref{eq:tau_u1_x_comp} and \eqref{eq:tau_u2_x_comp} yields the spatial forms of the torques:
\begin{align}
	\bm{\tau}_{\text{stt}}^{(U_1)} &= \frac{\gamma j_{\text{lab},x}^x}{M_s} \left[\frac{2r \cos^2\zeta}{r^2+\rho^2}\,\hat{\mathbf{e}}_\theta - \frac{r \sin 2\zeta}{r^2+\rho^2}\,\hat{\mathbf{e}}_\phi\right], \\
	\bm{\tau}_{\text{stt}}^{(U_2)} &= \frac{\gamma j_{\text{lab},x}^x}{M_s} \Big[\frac{(r^2-\rho^2)^2\cos\zeta - 4r^2\rho^2}{r(r^2+\rho^2)^2}\cos\zeta\,\hat{\mathbf{e}}_\theta \nonumber \\
	&\quad - \frac{(r^2-\rho^2)^2\cos\zeta - 4r^2\rho^2}{r(r^2+\rho^2)^2}\sin\zeta\,\hat{\mathbf{e}}_\phi\Big].
\end{align}
The resulting scalar torque components $ S_{k,\theta}^x$ and $ S_{k,\phi}^x$ for the  conventional $U_1$ and  spin-flux $U_2$ skyrmions are
\begin{align}
 S_{1,\theta}^x &=  \frac{2r \cos^2\zeta}{r^2+\rho^2}, \quad
S_{1,\phi}^x = - \frac{r \sin 2\zeta}{r^2+\rho^2}, \label{eq:T1_phi_ansatz}\\[1pt]
 S_{2,\theta}^x &=  \frac{(r^2-\rho^2)^2\cos\zeta - 4r^2\rho^2}{r(r^2+\rho^2)^2}\cos\zeta, \nonumber\\
	S_{2,\phi}^x &= - \frac{(r^2-\rho^2)^2\cos\zeta - 4r^2\rho^2}{r(r^2+\rho^2)^2}\sin\zeta. \label{eq:T2_phi_ansatz}
\end{align}
%\end{widetext}
\subsubsection{Spin Polarization Along the $y$-Axis}
We finally consider the configuration where  the spin polarization axis  is aligned parallel to the $y$-axis ($\alpha = y$).

%\begin{widetext}
For the  conventional $U_1$ skyrmion, the torque simplifies to
\begin{align}
	\bm{\tau}_{\text{stt}}^{(U_1)} 
	&= \frac{\gamma j_{\text{lab},x}^y}{M_s} \left[ R^{zy} + \tan\frac{\theta}{2}(R^{xy}\cos\phi + R^{yy} \sin\phi) \right]\nonumber \\
	&\qquad\quad \times \left[\theta_r\cos\phi\,\hat{\mathbf{e}}_\theta - \frac{\sin\theta}{r}\sin\phi\,\hat{\mathbf{e}}_\phi\right] \nonumber \\&= \frac{\gamma j_{\text{lab},x}^y}{M_s} \sin\phi\tan\frac{\theta}{2} \left[\theta_r\cos\phi\,\hat{\mathbf{e}}_\theta - \frac{\sin\theta}{r}\sin\phi\,\hat{\mathbf{e}}_\phi\right]. \label{eq:tau_u1_y_comp}
\end{align}
Similarly, for the  spin-flux $U_2$ skyrmion, we obtain
\begin{align}
	\bm{\tau}_{\text{stt}}^{(U_2)} 
	&= \frac{\gamma j_{\text{lab},x}^y}{M_s} \Big[ R^{zy} + R^{xy} \cot\theta \Big] \Big[\theta_r\cos\phi\,\hat{\mathbf{e}}_\theta \nonumber \\
	&\qquad- \frac{\sin\theta}{r}\sin\phi\,\hat{\mathbf{e}}_\phi\Big] \nonumber \\
	&= \frac{\gamma j_{\text{lab},x}^y}{M_s} \cos\theta\cos\phi \left[\theta_r\cos\phi\,\hat{\mathbf{e}}_\theta - \frac{\sin\theta}{r}\sin\phi\,\hat{\mathbf{e}}_\phi\right].  \label{eq:tau_u2_y_comp}
\end{align}
Substituting the explicit skyrmion profile given by the standard ansatz $\theta(r) = 2\tan^{-1}(r/\rho)$ and $\phi = \zeta$ into Eqs.~\eqref{eq:tau_u1_y_comp} and \eqref{eq:tau_u2_y_comp} yields the spatial forms of the torques:
\begin{align}
	\bm{\tau}_{\text{stt}}^{(U_1)} &= \frac{\gamma j_{\text{lab},x}^y}{M_s} \left[\frac{r \sin2\zeta}{r^2+\rho^2}\,\hat{\mathbf{e}}_\theta - \frac{2r \sin^2\zeta}{r^2+\rho^2}\,\hat{\mathbf{e}}_\phi\right], \\
	\bm{\tau}_{\text{stt}}^{(U_2)} &= \frac{\gamma j_{\text{lab},x}^y}{M_s} \Big[\frac{(r^2-\rho^2)\sin2\zeta }{2r(r^2+\rho^2)}\,\hat{\mathbf{e}}_\theta \nonumber\\& \qquad\qquad- \frac{(r^2-\rho^2)\cos^2\zeta }{r(r^2+\rho^2)}\,\hat{\mathbf{e}}_\phi\Big].
\end{align}
The resulting scalar torque components $ S_{k,\theta}^y$ and $ S_{k,\phi}^y$ for the  conventional $U_1$ and  spin-flux $U_2$ skyrmions are
\begin{align}
	S_{1,\theta}^y &=  \frac{r \sin2\zeta}{r^2+\rho^2}, &
	S_{1,\phi}^y &= - \frac{2\,r \sin^2\zeta}{r^2+\rho^2}, \\ 
	S_{2,\theta}^y &=  \frac{(r^2-\rho^2)\sin2\zeta}{2r(r^2+\rho^2)},& 
	S_{2,\phi}^y & = - \frac{(r^2-\rho^2)\sin^2\zeta }{r(r^2+\rho^2)}. 
\end{align}
%\end{widetext}

\section{Landau-Lifshitz-Gilbert Equation and theDamping Parameter}
\label{appendix:gilbert_damping}

In the absence of an applied spin current, the magnetization dynamics are governed by the Landau-Lifshitz-Gilbert (LLG) equation
~\cite{Gilbert1955,Gilbert2004,Landau1935},
\begin{align}
	\frac{\partial\bm{m}}{\partial t}
	&=-\frac{\gamma}{M_s}
	\bm{m}\times\bm{h}_0
	+\alpha\left(
	\bm{m}\times\frac{\partial\bm{m}}{\partial t}
	\right),
	\label{eq:LLG_intrinsic}
\end{align}
where $\gamma=g_{\mathrm{eff}}\mu_B/\hbar$ is the magnitude of the gyromagnetic ratio of the localized electron moments forming the skyrmion texture, defined as the ratio of their magnetic moment to  their angular momentum. Here, $\mu_B$ is the Bohr magneton and $g_{\mathrm{eff}}$ is the material-dependent effective spectroscopic $g$-factor. The gyromagnetic ratio $\gamma$ has units of $\mathrm{T^{-1}\,s^{-1}}$. The first term in Eq.~\eqref{eq:LLG_intrinsic} describes the precession of the magnetization about the intrinsic effective field $\bm{h}_0$, whereas the second term represents the dissipative damping torque that drives magnetic relaxation toward  $\bm{h}_0$.  Here  $\alpha$  is dimensionless Gilbert damping parameter,  originally introduced phenomenologically as a viscous-like proportionality constant balancing the dissipative torque against precessional motion.

In the presence of an applied spin current, the additional spin-transfer torque
$\bm{\tau}_{\mathrm{stt}}^{(U)}$ enters the right-hand side of Eq.~\eqref{eq:LLG_intrinsic}. The generalized LLG equation then takes the form
\begin{align}
	\frac{\partial\bm{m}}{\partial t}
	&=\bm{\tau}_0+\bm{\tau}_{\mathrm{stt}}^{(U)}
	+\alpha\left(
	\bm{m}\times\frac{\partial\bm{m}}{\partial t}
	\right),
	\label{appendix:LLG_final}
\end{align}
where $\bm{\tau}_0=-(\gamma/M_s)\bm{m}\times\bm{h}_0$ denotes the intrinsic magnetic torque.

\section{Estimates of Physical Parameters}
\label{appendix:physical_parameters}
The numerical calculations are performed using the dimensionless parameters listed in Table~\ref{tab:numerical_parameters}. To illustrate the corresponding physical scales, we consider representative parameters for Pd/Fe/Ir-based magnetic thin films supporting N\'eel-type skyrmions ~\cite{Sampaio2013,Hagemeister2015}. Assuming $g\simeq 2$, we take the gyromagnetic ratio to be $\gamma=g\mu_B/\hbar\simeq 1.76\times10^{11}\,\mathrm{T^{-1}\,s^{-1}}$.
\begin{table}[h!]
	\centering
	\caption{Representative physical values corresponding to the dimensionless parameters used in the numerical simulations.}
	\label{tab:physical_parameters}
	\begin{tabular}{|l|c|c|}
		\hline
		Parameter & Symbol & Physical value \\ \hline
		Lattice spacing & $a$ & $0.27\,\mathrm{nm}$ \\
		Exchange stiffness & $J_{ex}$ & $1.9\times10^{-21}\,\mathrm{J}$ \\
		Saturation moment density & $M_s$ & $4.4\times10^{-4}\,\mathrm{A}$ \\
		DMI constant & $D$ & $3.6\times10^{-13}\,\mathrm{J/m}$ \\
		Anisotropy constant & $K_u$ & $2.1\times10^{-4}\,\mathrm{J/m^2}$ \\
		Zeeman energy coefficient & $B_{\mathrm{ex}}$ & $2.7\times10^{-5}\,\mathrm{J/m^2}$ \\
		Weak spin current & $j_{\mathrm{lab},x}$ & $7.2\times10^{-13}\,\mathrm{J/m}$ \\
		Gyromagnetic ratio & $\gamma$ &
		$1.76\times10^{11}\,\mathrm{T^{-1}\,s^{-1}}$ \\
		Strong spin current & $j_{\mathrm{lab},x}$ & $1.3\times10^{-11}\,\mathrm{J/m}$ \\
		Characteristic time scale & $t_0$ & $96\,\mathrm{fs}$ \\
		\hline
	\end{tabular}
\end{table}

\section{Detailed Derivation of Skyrmion Velocity under Rigid-Body Dynamics}\label{appendix:velocity_rigidbody}

We consider the response of a magnetic skyrmion  to an  applied spin-current within the rigid-body approximation \cite{Thiele1973,Han:2017fyd}. This  assumes that the entire localized spin texture moves as a stable, collective soliton without experiencing shape deformations. The spatial distribution of the magnetization is described relative to its center-of-mass position vector $\bm{R}(t)$:
\begin{equation}
	\bm{m}(\bm{r},t) = \bm{m}\big(\bm{r} - \bm{R}(t)\big),
\end{equation}
where $\bm{r}$ denotes the laboratory-frame spatial coordinate. Taking the partial time derivative of the magnetization vector field yields:
\begin{equation}
	\frac{\partial \bm{m}}{\partial t} = -\dot{R}_i \, \partial_i \bm{m} = -(\bm{v}_{\text{sk}} \cdot \bm{\nabla})\bm{m},\label{appendix:central}
\end{equation}
where $\bm{v}_{\text{sk}} = \dot{\bm{R}}$ is the steady-state skyrmion velocity. Substituting this profile into the Landau-Lifshitz-Gilbert  Eq. \eqref{appendix:LLG_final} , we write:
\begin{equation}
	(\bm{v}_{\text{sk}} \cdot \bm{\nabla})\bm{m} = \frac{\gamma}{M_s} \bm{m} \times \bm{h}_{0} + \alpha\, \bm{m} \times [(\bm{v}_{\text{sk}} \cdot \bm{\nabla})\bm{m}] - \bm{\tau}_{\text{stt}}^{(U)}.\label{appendix:LLG_first_mul}
\end{equation}
Taking the cross product of Eq. \eqref{appendix:central} with $\bm{m}$  and using  Eq. \eqref{appendix:LLG_first_mul} leads to:
\begin{equation}
	\bm{m} \times \frac{\partial \bm{m}}{\partial t} = \bm{m} \times \Big[ -\frac{\gamma}{M_s} \bm{m} \times \bm{h}_{0} + \alpha \bm{m} \times \frac{\partial \bm{m}}{\partial t} + \bm{\tau}_{\text{stt}}^{(U)}\Big].
\end{equation}
Using standard vector triple product identities, we simplify the individual terms step-by-step:
\begin{align}
	- \bm{m} \times \left( \frac{\gamma}{M_s} \bm{m} \times \bm{h}_{0} \right) 
	&= -\frac{\gamma}{M_s} \Big[ (\bm{m} \cdot \bm{h}_{0}) \bm{m} - (\bm{m} \cdot \bm{m}) \bm{h}_{0} \Big] \nonumber \\ 
	&= -\frac{\gamma}{M_s} \Big[ (\bm{m} \cdot \bm{h}_{0}) \bm{m} - \bm{h}_{0} \Big],
\end{align}  
\begin{align}
	\bm{m} \times \left( \alpha \bm{m} \times \frac{\partial \bm{m}}{\partial t} \right)  
	&= \alpha \Big[ \Big( \bm{m} \cdot \frac{\partial \bm{m}}{\partial t} \Big) \bm{m} - (\bm{m} \cdot \bm{m}) \frac{\partial \bm{m}}{\partial t} \Big] \nonumber \\ 
	&= -\alpha \frac{\partial \bm{m}}{\partial t},
\end{align}        
where we have utilized the fixed-length constraint  $\bm{m} \cdot \bm{m} = 1$,  implying that  $\bm{m} \cdot \partial_t \bm{m} = 0$. Combining these expressions, we obtain:   
\begin{equation}
	\bm{m} \times \frac{\partial \bm{m}}{\partial t} = -\frac{\gamma}{M_s} \Big[ (\bm{m} \cdot \bm{h}_{0}) \bm{m} - \bm{h}_{0} \Big] - \alpha \frac{\partial \bm{m}}{\partial t} + \bm{m} \times \bm{\tau}_{\text{stt}}^{(U)}.
\end{equation}  
Substituting the rigid-body velocity relation $\partial_t \bm{m} = - (v_{i,\text{sk}} \partial_i)\bm{m}$ yields:
\begin{align}
	-\bm{m} \times ( v_{i,\text{sk}} \partial_i)\bm{m} =  &-\frac{\gamma}{M_s} \Big[ (\bm{m} \cdot \bm{h}_{0}) \bm{m} - \bm{h}_{0} \Big] \nonumber\\&+ \alpha ( v_{i,\text{sk}} \partial_i)\bm{m} + \bm{m} \times \bm{\tau}_{\text{stt}}^{(U)}.
\end{align}  
Taking the dot product  with  $\partial_j \bm{m}$:
%\begin{widetext}
\begin{align}\label{eq:dot_product_step}
	-\partial_j\bm{m} \nonumber&\cdot \Big[ \bm{m} \times (v_{i,\text{sk}} \partial_i)\bm{m} \Big] \\&= -\frac{\gamma}{M_s} \partial_j\bm{m} \cdot[ (\bm{m} \cdot \bm{h}_{0}) \bm{m} - \bm{h}_{0}] \nonumber \\
	&+ \alpha \partial_j\bm{m} \cdot ( v_{i,\text{sk}} \partial_i)\bm{m}  + \partial_j\bm{m} \cdot \Big[ \bm{m} \times \bm{\tau}_{\text{stt}}^{(U)} \Big].
\end{align}  
Utilizing  triple product permutation rules, the left-hand side becomes:
\begin{align}
	&-\partial_j\bm{m}\cdot
	\Big[\bm{m}\times
	(v_{i,\text{sk}}\partial_i)\bm{m}\Big]
 =
	-v_{i,\text{sk}}\bm{m}\cdot
	\left(\partial_i\bm{m}\times\partial_j\bm{m}\right).
\end{align}
Since $(\partial_j \bm{m}) \cdot \bm{m} = 0$,
\begin{align}
	-\frac{\gamma}{M_s} \partial_j\bm{m} \cdot \Big[ (\bm{m} \cdot \bm{h}_{0}) \bm{m} - \bm{h}_{0} \Big]    
	= \frac{\gamma}{M_s} \partial_j\bm{m} \cdot \bm h_{0}.
\end{align}       
It follow that:       
\begin{align}
	&-v_{i,\text{sk}}\bm{m}\cdot
	\left(\partial_i\bm{m}\times\partial_j\bm{m}\right)
	 =
	\frac{\gamma}{M_s}\partial_j\bm{m}\cdot\bm{h}_0
	\nonumber\\&\quad+\alpha v_{i,\text{sk}}
	\partial_j\bm{m}\cdot\partial_i\bm{m}
 +
	\partial_j\bm{m}\cdot
	\left(\bm{m}\times\bm{\tau}_{\text{stt}}^{(U)}\right).
	\label{eq:integrated_ready}
\end{align}
%\end{widetext}
The overall rigid soliton dynamics is obtain by  spatial integration over the two-dimensional  domain.  We  define two characteristic tracking tensors:
\begin{align}
	G_{ij} &= \int d^2 r \, \bm{m} \cdot \left(\partial_i \bm{m} \times \partial_j \bm{m} \right), \\
	D_{ij} &= \int d^2 r \, \left(\partial_i \bm{m} \cdot \partial_j \bm{m} \right),
\end{align}
where $G_{ij}$ is the antisymmetric gyrotropic tensor and $D_{ij}$ is the symmetric dissipative tensor.  Upon integrating Eq.~\eqref{eq:integrated_ready} yields:
\begin{align}
	- v_{i,\text{sk}} G_{ij} &= \frac{\gamma}{M_s} \int d^2 r \, \partial_j \bm{m} \cdot \bm{h}_{0} + \alpha v_{i,\text{sk}} D_{ji} \nonumber\\
	&\qquad+ \int d^2 r \, \partial_j \bm{m} \cdot \left(\bm{m} \times \bm{\tau}_{\text{stt}}^{(U)}\right).
\end{align}
Using the definition of the intrinsic effective magnetic field, $\bm{h}_0(\bm{r})=-\delta E_{\mathrm{mag}}/\delta\bm{m}(\bm{r})$
(see Appendix~\ref{appendix:tau0}), the contribution from the intrinsic magnetic torque can be expressed as~\cite{Tretiakov2008}
\begin{align}
	\int d^2r\,\partial_j\bm{m}\cdot\bm{h}_0
	&=-\int d^2r\,
	\frac{\delta E_{\mathrm{mag}}}{\delta\bm{m}}
	\cdot\partial_j\bm{m}
	\nonumber\\
	&=-\int d^2r\,\partial_j
	\mathcal{E}_{\mathrm{mag}},
\end{align}
where $\mathcal{E}_{\mathrm{mag}}$ is the magnetic energy density, with $E_{\mathrm{mag}}=\int d^2r\, \mathcal{E}_{\mathrm{mag}}$. The second equality follows from integration by parts and the vanishing of the surface contributions for an isolated skyrmion in an infinite, homogeneous ferromagnet. Within the rigid-body approximation, $\bm{m}(\bm{r},t)=\bm{m}_0(\bm{r}-\bm{R}(t))$, we have $\partial_j\mathcal{E}_{\mathrm{mag}} =-\partial\mathcal{E}_{\mathrm{mag}}/\partial R_j$.
Consequently,
\begin{align}
	\int d^2r\,\partial_j\bm{m}\cdot\bm{h}_0
	=\frac{\partial E_{\mathrm{mag}}}
	{\partial R_j}=0,
\end{align}
since the magnetic energy of an isolated skyrmion is independent of its position in a translationally invariant ferromagnetic background. In the presence of defects or spatial inhomogeneities, the magnetic energy can become position dependent, giving rise to a finite pinning force~\cite{Muller2015,Gruber2022,Koshibae2018}.

Combining the remaining terms, we obtain the Thiele equation of motion in matrix form,
\begin{equation}\label{eq:general_thiele_eq}
	\begin{pmatrix}
		G_{xx} + \alpha D_{xx} & G_{yx} + \alpha D_{yx} \\
		G_{xy} + \alpha D_{xy} & G_{yy} + \alpha D_{yy}
	\end{pmatrix}
	\begin{pmatrix}
		v_x^{\text{sk}} \\
		v_y^{\text{sk}}
	\end{pmatrix}
	=
	\begin{pmatrix}
		F_x \\
		F_y
	\end{pmatrix},
\end{equation}
where the generalized current-driven driving force vector components are isolated as:
\begin{equation}
	F_j = - \int d^2 r \, \partial_j \bm{m} \cdot \left(\bm{m} \times\bm{\tau}_{\text{stt}}^{(U)}\right).\label{eq:force}
\end{equation}

\subsection{N\'{e}el-type Skyrmion Tensor Solutions} 
The cylindrically symmetric N\'{e}el-type skyrmion configuration is described by  \cite{Sajeev1995Golubentsev}:
\begin{equation}
	\theta(r) = 2\arctan(r/\rho), \quad \phi = \zeta,
\end{equation}
where $(r, \zeta)$ are the real-space polar coordinates and $\rho$ represents the characteristic skyrmion radius parameter.
Evaluating the gyrotropic tensor components under this ansatz yields:
\begin{align}
	&G_{xx} = 0, \quad G_{yy} = 0, \nonumber\\
	&G_{xy}  (\equiv -G_{yx} )= \int d^2 r \, \sin\theta \left( \partial_x \theta \, \partial_y \phi - \partial_y \theta \, \partial_x \phi \right) \nonumber \\ &\qquad\qquad\qquad= \int d^2 r \, \frac{\sin\theta}{r} \frac{d\theta}{dr} \equiv 4\pi.\label{appendix:g}
\end{align}
Similarly, evaluating the symmetric dissipative tensor components under the same boundary conditions confirms that the off-diagonal items vanish, reducing the matrix parameters to:
\begin{align}
	D_{xy} = D_{yx} =& 0, \nonumber\\
	D_{xx}(\equiv D_{yy})= &\pi \int_{0}^{\infty} \left( r \left(\frac{d\theta}{dr}\right)^2 + \frac{\sin^2\theta}{r} \right) dr \nonumber\\=& 4\pi. \label{appendix:d}
\end{align}

\section{Explicit Derivation of Thiele Driving Forces}\label{appendix:force}
In this section, we present the step-by-step derivation of the effective current-induced driving force $F_j$ appearing in the Thiele equation for both conventional ($U_1$) and spin-flux ($U_2$) skyrmions.

\subsection{Conventional Skyrmion ($U_1$)}
Substituting the explicit form of the spin-transfer torque for the conventional skyrmion from Eq.~\eqref{eq:torque_u1} into the translational mode-projection force integral, Eq.~\eqref{eq:force}, yields
%\begin{widetext}
	\begin{align}
	F_j^{(U_1)} &= -\sum_{i=x,y} \frac{\gamma}{M_s} \int d^2 r \, j_{\text{lab},i}^{\alpha} \,\partial_j \bm{m} \cdot \Big(\bm{m} \times \Big[ R^{z\alpha}   \nonumber \\& +\Big( R^{x\alpha} \cos\phi + R^{y\alpha} \sin\phi \Big) \tan\frac{\theta}{2} \Big] \partial_i \bm{m}\Big).
\end{align}
%\end{widetext}
%====================
The spatial gradient of the unit magnetization field $\bm{m}$ can be expressed in the local spherical basis as
\begin{align}
	\partial_j \bm{m} = \partial_j \theta \, \hat{\mathbf{e}}_\theta + \sin\theta \, \partial_j \phi \, \hat{\mathbf{e}}_\phi.
\end{align}
Taking the cross product of two directional magnetization gradients gives the topological charge density vector aligned along $\bm{m}$:
\begin{align}
	\partial_i \bm{m} \times \partial_j \bm{m} = \sin\theta(\partial_i \theta \, \partial_j \phi - \partial_j \theta \, \partial_i \phi)\,\bm{m}.
\end{align}
Using the vector triple-product identity $\partial_j \bm{m} \cdot (\bm{m} \times \partial_i \bm{m}) = \bm{m} \cdot (\partial_i \bm{m} \times \partial_j \bm{m})$ and  the fact that $	j_{\mathrm{loc},i}^{\beta}
=R^{\beta\alpha}j_{\mathrm{lab},i}^{\alpha}$, the force integral simplifies to
%\begin{widetext}
\begin{align}
	F_j^{(U_1)} 
	&= -\sum_{i=x,y} \frac{\gamma}{M_s} \int d^2 r \, \Big[ j_{\text{lab},i}^z + \cos\phi\tan\frac{\theta}{2}\,j_{\text{lab},i}^x  \nonumber \\&+ \sin\phi\tan\frac{\theta}{2}\,j_{\text{lab},i}^y \Big] \sin\theta(\partial_i \theta \, \partial_j \phi - \partial_j \theta \, \partial_i \phi).
\end{align}
We split this expression into three separate contributions corresponding to the three spin-polarization channels, $F_j^{(U_1)} = F_j^{(1)} + F_j^{(2)} + F_j^{(3)}$, where
\begin{align}
	F_j^{(1)} &= -\sum_{i=x,y} \frac{\gamma}{M_s} \int d^2 r \, j_{\text{lab},i}^z \nonumber\\&\qquad\qquad \times\sin\theta (\partial_i \theta \, \partial_j \phi - \partial_j \theta \, \partial_i \phi), \\
	F_j^{(2)} &= -\sum_{i=x,y} \frac{\gamma}{M_s} \int d^2 r \, j_{\text{lab},i}^x \cos\phi\tan\frac{\theta}{2} \nonumber \\&\qquad\qquad \times\sin\theta (\partial_i \theta \, \partial_j \phi - \partial_j \theta \, \partial_i \phi), \\
	F_j^{(3)} &= -\sum_{i=x,y} \frac{\gamma}{M_s} \int d^2 r \, j_{\text{lab},i}^y \sin\phi\tan\frac{\theta}{2} \nonumber\\&\qquad\qquad \times \sin\theta (\partial_i \theta \, \partial_j \phi - \partial_j \theta \, \partial_i \phi).
\end{align}
For a spatially homogeneous spin current, $j_{\text{lab},i}^\alpha$ can be factored out of the spatial integrals. The first term  is directly  related to  the gyrotropic tensor $G_{ij} = \int d^2 r \, \sin\theta (\partial_i \theta \, \partial_j \phi - \partial_j \theta \, \partial_i \phi)$:
\begin{equation}
	F_j^{(1)} = -\frac{\gamma}{M_s} \sum_{i=x,y} j_{\text{lab},i}^z G_{ij}.
\end{equation}
%====
To evaluate the remaining two integrals explicitly, we substitute the Cartesian gradients for an axisymmetric N\'eel skyrmion profile, $\theta = \theta(r)$ and $\phi = \zeta$:
\begin{align}
& 	\partial_x \theta = \frac{d\theta}{dr}\cos\zeta, \quad \partial_y \theta = \frac{d\theta}{dr}\sin\zeta, \nonumber\\& \partial_x \phi = -\frac{\sin\zeta}{r}, \quad \partial_y \phi = \frac{\cos\zeta}{r}.
\end{align}
Evaluating the antisymmetrized gradient factor reveals that for $j=x$, only the $i=y$ term survives, giving $(\partial_y \theta \, \partial_x \phi - \partial_x \theta \, \partial_y \phi) = -\frac{1}{r}\frac{d\theta}{dr}$. Conversely, for $j=y$, only the $i=x$ term survives, giving $(\partial_x \theta \, \partial_y \phi - \partial_y \theta \, \partial_x \phi) = \frac{1}{r}\frac{d\theta}{dr}$. Using the trigonometric identity $\tan\frac{\theta}{2}\sin\theta = 2\sin^2\frac{\theta}{2}$, these components reduce to
\begin{align}
	F_x^{(2)} &= \frac{\gamma}{M_s} \int d^2 r \, j_{\text{lab},y}^x \cos\zeta \frac{2\sin^2\frac{\theta}{2}}{r}\frac{d\theta}{dr}=0, \\
	F_y^{(2)} &= -\frac{\gamma}{M_s} \int d^2 r \, j_{\text{lab},x}^x \cos\zeta \frac{2\sin^2\frac{\theta}{2}}{r}\frac{d\theta}{dr}=0, \\
	F_x^{(3)} &= \frac{\gamma}{M_s} \int d^2 r \, j_{\text{lab},y}^y \sin\zeta \frac{2\sin^2\frac{\theta}{2}}{r}\frac{d\theta}{dr}=0, \\
	F_y^{(3)} &= -\frac{\gamma}{M_s} \int d^2 r \, j_{\text{lab},x}^y \sin\zeta \frac{2\sin^2\frac{\theta}{2}}{r}\frac{d\theta}{dr}=0.
\end{align}
%\end{widetext}
Summing all three contributions ($F_j^{(U_1)} = F_j^{(1)} + F_j^{(2)} + F_j^{(3)}$) and using the fact that   $G_{xx} = G_{yy} = 0$ and $G_{xy} = -G_{yx} = 4\pi$ yields the Cartesian force components
\begin{align}
	F_x^{(U_1)} &= \frac{4\pi\gamma }{M_s} j_{\text{lab},y}^z, \quad
	F_y^{(U_1)} = -\frac{4\pi\gamma}{M_s} j_{\text{lab},x}^z . \label{eq:large_u1_fy}
\end{align}
Substituting these driving force components into the Thiele Eq.~\eqref{eq:general_thiele_eq} and using \eqref{appendix:g} and \eqref{appendix:d}, we obtain by matrix inversion the steady-state velocity components:
\begin{align}
	\begin{pmatrix}
		v_{x,\text{sk}}^{(U_1)} \\
		v_{y,\text{sk}}^{(U_1)}
	\end{pmatrix}
	&= \frac{1}{4\pi(1+\alpha^2)} \begin{pmatrix}
		\alpha & 1 \\
		-1 & \alpha 
	\end{pmatrix} \begin{pmatrix}
		F_{x}^{(U_1)} \\
		F_{y}^{(U_1)}
	\end{pmatrix}. \label{eq:thiele_large_general}
\end{align}

\subsection{Spin-Flux Skyrmion ($U_2$)}
Substituting the explicit form of the spin-transfer torque for the spin-flux skyrmion from Eq.~\eqref{eq:torque_u2} into the translational mode-projection force integral, Eq.~\eqref{eq:force}, yields
%\begin{widetext}
\begin{align}
	F_j^{(U_2)} &= -\sum_{i=x,y} \frac{\gamma}{M_s} \int d^2 r \, j_{\text{lab},i}^{\alpha} \,\partial_j \bm{m} \cdot \Big(\bm{m} \times \Big[ R^{z\alpha} \nonumber \\&\qquad\qquad+ R^{x\alpha} \cot\theta \Big] \partial_i \bm{m}\Big) \nonumber \\
	&= -\sum_{i=x,y} \frac{\gamma}{M_s} \int d^2 r \, j_{\text{lab},i}^{\alpha} \left[ R^{z\alpha} + R^{x\alpha} \cot\theta \right] \nonumber \\&\qquad\times \sin\theta(\partial_i \theta \, \partial_j \phi - \partial_j \theta \, \partial_i \phi) \nonumber \\
	&= -\sum_{i=x,y} \frac{\gamma}{M_s} \int d^2 r \, \Big[ \cos\theta(1+\cos\phi)j_{\text{lab},i}^z \nonumber \\&\quad+ \frac{\cos^2\theta\cos\phi-\sin^2\theta}{\sin\theta}j_{\text{lab},i}^x - \sin\phi\cot\theta j_{\text{lab},i}^y \Big] \nonumber \\&\quad \times\sin\theta(\partial_i \theta \, \partial_j \phi - \partial_j \theta \, \partial_i \phi).
\end{align}
%\end{widetext}
We split this expression into three separate contributions corresponding to the three spin-polarization channels, $F_j^{(U_2)} = F_j^{(1)} + F_j^{(2)} + F_j^{(3)}$. Using the  N\'eel skyrmion profile ($\theta = 2\tan^{-1}(r/\rho)$, $\phi = \zeta$) and evaluating the azimuthal integral over $\zeta \in [0, 2\pi)$ for a spatially homogeneous spin current, we obtain:
%\begin{widetext}
\begin{align}
	F_x^{(1)} &= \frac{\gamma}{M_s} \int d^2 r \, j_{\text{lab},y}^z \cos\theta(1+\cos\zeta) \frac{\sin\theta}{r}\frac{d\theta}{dr}\nonumber\\& = \frac{2\pi\gamma}{M_s} j_{\text{lab},y}^z I , \\
	F_y^{(1)} &= -\frac{\gamma}{M_s} \int d^2 r \, j_{\text{lab},x}^z \cos\theta(1+\cos\zeta) \frac{\sin\theta}{r}\frac{d\theta}{dr} \nonumber\\&= -\frac{2\pi\gamma}{M_s} j_{\text{lab},x}^z I ,
\end{align}
\begin{align}
	F_x^{(2)} &= \frac{\gamma}{M_s} \int d^2 r \, j_{\text{lab},y}^x \frac{\cos^2\theta\cos\zeta-\sin^2\theta}{r}\frac{d\theta}{dr} \nonumber\\&= -\frac{2\pi\gamma}{M_s} j_{\text{lab},y}^x \int_0^\infty r\,dr \, \frac{\sin^2\theta}{r}\frac{d\theta}{dr} \nonumber\\&= -\frac{\pi^2\gamma}{M_s} j_{\text{lab},y}^x, \\
	F_y^{(2)} &= -\frac{\gamma}{M_s} \int d^2 r \, j_{\text{lab},x}^x \frac{\cos^2\theta\cos\zeta-\sin^2\theta}{r}\frac{d\theta}{dr} \nonumber\\&= \frac{2\pi\gamma}{M_s} j_{\text{lab},x}^x \int_0^\infty r\,dr \, \frac{\sin^2\theta}{r}\frac{d\theta}{dr} \nonumber\\&= \frac{\pi^2\gamma}{M_s} j_{\text{lab},x}^x,
\end{align}
%\end{widetext}
where $I=\int_0^\infty\,dr \, \cos\theta \sin\theta\frac{d\theta}{dr}$ and
\begin{align}
	F_x^{(3)} &= -\frac{\gamma}{M_s}j_{\text{lab},y}^y \int d^2 r \,  \sin\zeta \frac{\cos\theta}{r}\frac{d\theta}{dr} = 0, \\
	F_y^{(3)} &= \frac{\gamma}{M_s}  j_{\text{lab},x}^y \int d^2 r \,\sin\zeta \frac{\cos\theta}{r}\frac{d\theta}{dr} = 0.
\end{align}
Summing all three contributions ($F_j^{(U_2)} = F_j^{(1)} + F_j^{(2)} + F_j^{(3)}$) yields the Cartesian force components
\begin{align}
	F_x^{(U_2)} &=\frac{2\pi\gamma}{M_s} j_{\text{lab},y}^z I -\frac{\pi^2\gamma}{M_s} j_{\text{lab},y}^x, \label{eq:large_u2_fx} \\
	F_y^{(U_2)} &= -\frac{2\pi\gamma}{M_s} j_{\text{lab},x}^z I +\frac{\pi^2\gamma}{M_s} j_{\text{lab},x}^x. \label{eq:large_u2_fy}
\end{align}
We retain the radial integrals, $I$, in Eqs.~\eqref{eq:large_u2_fx} and \eqref{eq:large_u2_fy} to emphasize that the contributions from the $z$-polarized spin current survive the azimuthal integration. For an isolated spin-flux skyrmion in an infinite ferromagnet within the rigid-body approximation, the radial integral  $I=\frac{1}{2}\left[\sin^2\theta (\infty) - \sin^2\theta (0)\right]=0$. Thus, the vanishing of the net driving force associated with the $z$-polarized spin current arises from the cancellation of radial contributions. However, our numerical solution of the LLG equation on a finite lattice yields a finite response to the $z$-polarized spin current. This residual response may arise from finite-size effects, or deformation of the skyrmion texture, as discussed in the main text.

\bibliographystyle{apsrev4-2}
\bibliography{ge_ref_corrected}
\end{document}